\documentclass[11pt,a4paper]{article}
\usepackage[margin=25mm]{geometry}
\usepackage{setspace}
\usepackage[T1]{fontenc}
\usepackage{lmodern}
\usepackage{amsmath,amssymb,amsthm,mathrsfs}
\usepackage{booktabs}
\usepackage{array}
\usepackage{placeins}
\usepackage{natbib}
\usepackage{graphicx}
\usepackage[dvipsnames]{xcolor}
\usepackage{fancyhdr}
\usepackage{microtype}
\usepackage{hyperref}
\hypersetup{
  colorlinks=true,
  linkcolor=BrickRed!85!black,
  citecolor=blue!70!black,
  urlcolor=blue!70!black
}
\usepackage{float}
\usepackage{pdflscape}
\usepackage{algorithm}
\usepackage{algpseudocode}
\usepackage{subcaption}
\usepackage{tikz}
\usetikzlibrary{arrows.meta}
\definecolor{figink}{HTML}{172D42}
\definecolor{figsea}{HTML}{006A68}
\definecolor{figclay}{HTML}{AD481D}
\definecolor{figslate}{HTML}{40566B}
\makeatletter
\renewcommand\paragraph{\@startsection{paragraph}{4}{\z@}%
  {\z@}%
  {-1em}%
  {\normalfont\normalsize\bfseries}}
\makeatother

\newcommand{\E}{\mathbb{E}}

\newcommand{\InputTableIfExists}[1]{%
  \IfFileExists{#1.tex}{\input{#1}}{%
    \fbox{\parbox{0.92\textwidth}{\centering\vspace{3mm}\small\texttt{\detokenize{#1.tex}} (copy \texttt{tables/} into workspace to render)\vspace{3mm}}}%
  }%
}
\newcommand{\IncludeFigIfExists}[2][\textwidth]{%
  \IfFileExists{#2}{\includegraphics[width=#1]{#2}}{%
    \fbox{\parbox{0.92\textwidth}{\centering\vspace{12mm}\small\texttt{\detokenize{#2}} (copy file into \texttt{figures/} to render)\vspace{12mm}}}%
  }%
}
\theoremstyle{plain}
\newtheorem{theorem}{Theorem}[section]
\newtheorem{proposition}[theorem]{Proposition}
\newtheorem{lemma}[theorem]{Lemma}

\theoremstyle{definition}
\newtheorem{definition}[theorem]{Definition}
\newtheorem{assumption}[theorem]{Assumption}
\theoremstyle{remark}

\title{\LARGE\bfseries Kritik der Neuronalen Vernunft\thanks{This article grew out of Simon Scheidegger's
  plenary lecture,
  ``\href{https://drive.google.com/file/d/1z0lCiYIJxCuu0ScdqCOKW0T4Ie53V_m9/view}{(Un)masking Neural Networks for Dynamic Economic Models},''
  at the 2026 International Conference on Computing in Economics and Finance (CEF) in Venice. We thank Marlon Azinovic-Yang,
  Johannes Brumm, Galo Nu\~no, Philipp Renner, Yucheng Yang, and Jan \v{Z}emli\v{c}ka, as well as CEF participants, for
  helpful comments and discussions. Simon Scheidegger wrote
  part of this article while visiting the Bank for International Settlements (BIS) and thanks Gianni Lombardo and the
  BIS for their hospitality. We used Antigravity and Gemini (Google) to help produce the numerical results and to
  improve the text.}\\[6pt]
  \normalsize\normalfont Pathologies and Remedies in Deep Learning for Dynamic Economic Models}
\author{%
  Simon Scheidegger\thanks{Department of Economics, University of Lausanne, and Grantham Research Institute, London School
    of Economics. Email: \texttt{simon.scheidegger@unil.ch}.}
  \and
  Oliver Surbek\thanks{Department of Economics, HEC Lausanne. Email: \texttt{oliver.surbek@unil.ch}.}
}
\date{\today}

\begin{document}
\setstretch{1.07}
\maketitle
\thispagestyle{plain}

\begin{abstract}
\noindent We show how to check and repair solutions of simulation-based, unsupervised deep learning solvers for dynamic
economic models beyond the reach of conventional methods. Because policies are defined only implicitly by equilibrium
conditions, small errors in them serve as the primary evidence of accuracy; we ask how small they should be for economic
conclusions to be reliable. Standard training on a model's first-order conditions can yield small Euler errors while
converging to suboptimal allocations, missing occasionally binding constraints, and misplacing long-run levels. When one
network solves a model across parameter values, it can also understate how outcomes respond to parameters: structural
estimates are then biased, and in a robustness analysis the least accurate estimate looks the most robust. To make these
solvers a robust tool, we build constraints directly into the network, train by nonlinear least squares, and apply one
Newton step to the policy that also estimates the error it removes. We prove when exact first-order conditions along
simulated paths suffice for optimality, show how persistent Euler errors shift long-run levels, and introduce
reference-free checks that separate numerical error from model uncertainty. We demonstrate each pathology, check, and
repair in a DSGE model with irreversible investment where errors can be measured against accurate benchmarks.


\end{abstract}
\clearpage

\noindent\hfill\begin{minipage}{0.66\textwidth}\raggedleft
\emph{What can I know?\\ What ought I to do?\\ What may I hope?}\\[-0.2ex]
\rule{0.3\linewidth}{0.4pt}\\[0.4ex]
{\small\textsc{Immanuel Kant}, \emph{Critique of Pure Reason} \citeyearpar[A805/B833]{kant1787Critique}}
\end{minipage}
\vspace{-4mm}

\section{Introduction}\label{sec:intro}\label{sec:introduction}

\paragraph{Motivation.}\label{sec:intro_motivation} Computing global solutions to quantitative models in macroeconomics,
finance, and climate economics is challenging because realistic environments jointly feature (a)~stochasticity, (b)~very
high-dimensional state spaces, (c)~strong nonlinearities or kinks induced by occasionally binding constraints, and
(d)~irregular geometries of the ergodic set of states \citep{azinovicDEEPEQUILIBRIUMNETS2022}. Classical global methods
such as value or time iteration on full Cartesian grids \citep[for a textbook treatment, see][]{judd1998Numerical}
succumb directly to the curse of dimensionality \citep{bellman1961Adaptive}. Smolyak and adaptive sparse grids
\citep{kruegerComputingEquilibriumOLG2004,judd2014Smolyak,brummUsingAdaptiveSparse2017} mitigate this exponential
scaling and resolve local kinks in moderate dimensions, yet they remain confined to a pre-specified hypercube and spend
most computation outside the thin, irregular ergodic set visited in equilibrium \citep{judd2011Numerically}.
Unsupervised, simulation-based deep learning solvers have taken off over the past few years precisely because they
overcome all four obstacles jointly \citep{azinovicDEEPEQUILIBRIUMNETS2022,maliarDeepLearningSolving2021}.\footnote{For a
recent review, see \citet{fernandez-villaverde2026Taming}; for a textbook treatment, see \citet{scheidegger2026Deep}.}
By parameterizing policy and pricing functions with a neural network and minimizing equilibrium-condition residuals
along trajectories simulated by the network itself, they require no grids, hypercubic bounds, or labeled target
solutions, concentrating approximation automatically on the ergodic set.\footnote{For textbook introductions to machine
learning, see \citet{bishop2006Pattern} and \citet{goodfellow2016Deep}. Unlike \emph{supervised} learning from known
input--output labels, \emph{unsupervised} equilibrium solvers use the model's equilibrium equations directly as the
training loss at simulated states.} Passing structural or policy parameters as additional network inputs further solves the model across an entire
parameter domain in a single run. Amortizing model solution upfront into a fast \emph{surrogate} cuts out the costly
inner solver loop normally nested inside an outer optimization or sampling loop, making it practical to estimate rich
dynamic models, perform global uncertainty quantification, or derive constrained Pareto-improving policies in
heterogeneous-agent models
\citep[see, e.g.,][]{scheideggerMachineLearningHighdimensional2019,friedl2023Deep,chen2026Deep,kase2026Estimating,kubler2026Using}.\footnote{A
surrogate, or surrogate model, is a fast approximation to an expensive mapping, here the equilibrium decision rule or
simulated moments across structural parameters; see, e.g., \citet{chen2026Deep} and references therein.}

To serve applied economists as a reliable off-the-shelf tool, on par with Dynare
\citep{juillard1996Dynare,adjemian2024Dynare} for local perturbation analysis, unsupervised neural-network solvers
must deliver trustworthy economic answers without case-by-case numerical tuning. In practice, silent failures stand in
the way. Without external targets, convergence is judged almost solely by one-period equation residuals, such as
consumption-equivalent Euler errors \citep{judd1992Projection}, evaluated only at states visited by the candidate policy
itself. When an inaccurate policy visits the wrong region of the state space, training can converge smoothly to tiny
Euler errors while locking into suboptimal allocations, missing occasionally binding constraints, and misplacing
long-run stock levels. Because amortized estimation relies on one trained network across parameters rather than
re-solving the model at each trial parameter vector, its empirical validity likewise hinges on global solution quality:
any defect in how the network responds to parameter changes propagates directly into structural estimates and robustness
checks.

\smallskip\paragraph{Contribution of this paper.}\label{sec:intro_contribution} In the \emph{Critique of Pure Reason},
the \emph{Kritik der reinen Vernunft}, \citet{kant1787Critique} asks what pure reason can establish from first
principles without an external empirical anchor. An unsupervised equilibrium solver faces an analogous epistemic limit,
motivating a \emph{critique of neural reason}: what can we \emph{know} about an economy's true equilibrium from local
residuals alone, how \emph{ought} we to design and train neural-network approximations so that residual minimization
recovers it, and what \emph{may we hope} to verify when no reference solution exists? In this article, we answer these
questions for both single-model solutions and global surrogates across parameters. We show that the numerical precision
required of one-period residuals is not a universal constant, such as the conventional one-tenth of one percent
Euler-error rule of thumb, but depends on the economic question asked, from binding constraints and
long-run stock levels to parameter responses in estimation. Our framework combines three off-the-shelf steps:
(1)~building inequality constraints directly into the network so complementary slackness holds automatically,
(2)~following initial gradient-based training with Levenberg--Marquardt nonlinear least squares on the network weights,
and (3)~taking one unsupervised Newton step on the equilibrium equation linearized around the trained decision rule.
Alongside formal optimality and sensitivity bounds, these steps yield simple checks that require no benchmark solution:
testing directly whether a candidate allocation wastes resources, using the Newton step to estimate and bound errors in
long-run stock levels, and separating numerical error from model uncertainty in structural estimation.

\smallskip\paragraph{Silent pathologies in unsupervised equilibrium training.}\label{sec:intro_pathologies} To audit
true economic errors transparently against independent endogenous-grid and polynomial-projection benchmarks, we conduct
our experiments in a controlled laboratory: a stochastic growth model with persistent productivity and preference
shocks, irreversible investment, and slow capital depreciation \citep{christiano2000Algorithms}, in
which the unsupervised neural networks are trained without steady-state information or external targets.\footnote{To
isolate solver error from numerical integration error, all neural networks, benchmarks, and reported residuals evaluate
conditional expectations under a common four-node Gaussian quadrature rule. Our results on equilibrium
selection under finite-support shocks, the abstract bounds behind the long-run level errors, and the main steps that
apply them to the model are machine-verified in Lean~4; Appendices~\ref{app:selection} and~\ref{app:level} state which
steps are proved by hand.} Even in this canonical setting, judging convergence by equation
residuals along simulated paths can select the wrong economy. Consider two saving rules obtained by training neural
networks at the same parameterization and simulating them under identical shocks. Under the first rule, the planner
consumes roughly nine-tenths of output in a typical period and stops investing in roughly one-fifth of all periods,
matching an independent endogenous-grid benchmark \citep{carroll2006Method,hintermaier2010Method}. Under the second,
investment never stops, median consumption falls below one-quarter of output, and the economy accumulates ten to
thirteen times as much capital; even the lowest capital stock visited under the second rule exceeds the highest visited
under the first. Yet across every random seed, the second rule achieves an average Euler residual along its own
simulated path up to twenty times smaller than that of the optimal policy.

Economists have long known that allocations with small equilibrium errors can lie far from any exact equilibrium
\citep{kubler2005Approximate,kubler2011Verifying}. In unsupervised deep learning solvers, four distinct problems
arise even when training converges smoothly. First, period-by-period losses omit the infinite-horizon transversality
condition that rules out wasteful accumulation. Second, imposing inequality constraints through loss penalties allows
multiplier errors to act like wedges inside Euler equations. Third, small one-period Euler errors that share a
persistent sign accumulate into large shifts in slow-moving stocks. Fourth, standard gradient training across parameters
mutes comparative statics in global surrogates. Below, we pair each problem with a theoretical characterization, an
off-the-shelf remedy, and a reference-free check.

\smallskip\paragraph{Spurious regimes and optimality on simulated domains.}\label{sec:intro_results} First, we
characterize when exact first-order conditions on simulated domains imply global optimality and introduce a direct
consumption check that detects wasteful accumulation. For concave dynamic optimization problems, we prove that if a
feasible decision rule satisfies all first-order conditions exactly at every state reachable under its own
simulations, and if endogenous stocks and nonnegative shadow values remain bounded there, transversality holds
automatically and the policy is uniquely optimal.\footnote{Under unbounded continuous shock distributions, an expected
transversality limit replaces uniform boundedness on the reachable set (Theorem~\ref{thm:selection_general}); in
decentralized economies, applying the same conditions to each household and firm alongside market clearing guarantees a
competitive equilibrium, though not uniqueness (Proposition~\ref{prop:equilibrium}).} This result
provides a formal equilibrium-selection guarantee tailored to the self-simulated domains of unsupervised
deep learning solvers. In practice, however, trained networks achieve small nonzero residuals rather than exact
zeros. When a network predicts investment and the constraint multiplier as separate outputs, sharpening a smooth output
transformation to capture the kink can drive the gradient on the multiplier to zero
\citep[cf.][Appendix~A.7.1]{azinovicDEEPEQUILIBRIUMNETS2022}. Once the multiplier collapses to zero, any positive level
of investment satisfies complementary slackness, trapping the solver in the excessive-saving regime above. A researcher
can detect such waste without a benchmark or an Euler equation simply by raising consumption at one date along a
simulated path, keeping later consumption unchanged under the same shocks, and tracking capital through the resource
constraint. Under the spurious rule this higher-consumption plan remains feasible to the end of a long simulation,
whereas under the optimal rule it quickly violates investment irreversibility.

\smallskip\paragraph{Occasionally binding constraints.} Second, we show why standard penalty methods miss occasionally
binding constraints and how building constraints directly into the network fixes the problem (Step~1). Most
neural-network implementations predict choices and Lagrange multipliers as separate outputs and add a penalty to
the training loss to enforce complementary slackness \citep{fischer1992Special,maliarDeepLearningSolving2021}. Because a
single Euler equation links the choice variable and the multiplier, however, an inaccurate positive multiplier acts like
a wedge that the network offsets by distorting investment. As a result, a simple product penalty can achieve the
smallest Euler error among all tested specifications while producing the largest allocation errors and never letting the
constraint bind. We eliminate this trade-off by enforcing feasibility and complementary slackness \emph{by
construction}: the network predicts a single smooth quantity, such as desired consumption, and actual consumption is set
to the smaller of desired consumption and current output \citep{hintermaier2010Method}. When several constraints
interact, splitting one output per constraint into its positive and negative parts achieves the same guarantee
\citep{garcia1981Pathways}. Both designs remove penalty tuning and capture binding episodes accurately at every
computational budget.

\smallskip\paragraph{Long-run levels and policy-space Newton refinement.} Third, we derive a sharp first-order bound on
how Euler errors shift long-run stock levels and pair Levenberg--Marquardt training (Step~2) with one unsupervised
Newton step on the decision rule (Step~3) that both removes and estimates level errors. Although a one-tenth of one
percent Euler error represents a one-period mistake of one dollar per thousand consumed \citep{judd1992Projection},
persistent errors accumulate in slow-moving stocks. Consider the optimal saving rule of a slightly more patient planner:
evaluated in the original economy, it makes the same small Euler error in every state, yet when capital depreciates
slowly that slight extra patience translates into a much larger long-run capital stock. We prove that, to first order
under regularity conditions, the error in log risky steady-state capital \citep{coeurdacier2011Risky} is a nonnegatively
weighted average of signed Euler errors whose weights sum to relative risk aversion times the discount-factor elasticity
of steady-state capital. A constant error of one sign attains this bound, so no summary measure of unsigned Euler errors
can certify long-run levels more tightly. When slow depreciation pushes this amplification factor above three hundred,
standard gradient-based training with Adam \citep{kingma2015Adam} drives Euler errors well below conventional thresholds
and then stalls, leaving long-run capital drifting across runs. Pairing
this sharp patience-elasticity bound with an unsupervised Newton step on the decision rule both drives residuals to
floating-point precision limits and estimates long-run level errors along simulated paths. In Step~2, refining the
network weights with Levenberg--Marquardt nonlinear least squares \citep{levenberg1944Method,marquardt1963Algorithm}
cuts Euler errors by one to two orders of magnitude at a cost governed by the number of network weights rather than the
number of state variables. In Step~3, we hold the trained network fixed, linearize the Euler equation around its
decision rule, and fit a second network to the resulting linear equation. This Newton correction drives equation errors
to the limit of standard floating-point precision and matches benchmark steady-state capital within a third of a basis
point, while the resulting change in steady-state capital estimates and bounds the original level error without a
benchmark.

\smallskip\paragraph{Lazy learning, estimation bias, and spurious robustness.} Fourth, we study how solution quality
affects structural estimation and sensitivity analysis when a single network solves a model across parameter values.
Eliminating the repeated inner solver loop makes estimation fast, but it also means that empirical inference depends
directly on how accurately the surrogate captures responses to parameter changes. Under standard Adam training,
neural-network surrogates pass conventional Euler-error checks across most of the parameter space yet systematically
mute comparative statics, a phenomenon known as \emph{lazy learning} \citep{chizat2019Lazy,friedl2023Deep}: in our
model, the surrogate captures less than one-third of the true doubling of steady-state capital as preference shocks
become more persistent. To the best of our knowledge, we are the first to show that such muted parameter responses not
only bias structural estimates, but also corrupt sensitivity diagnostics so that the least accurate estimate appears the
most robust to modeling assumptions. When we estimate the capital share and productivity-shock persistence by matching
the average consumption share and output volatility (holding preference-shock persistence fixed), the Adam surrogate
understates preference-driven volatility and compensates by inflating productivity persistence, implying that half
rather than one-fifth of a shock remains after two periods. When we then vary the calibrated preference parameter across
a plausible misspecification neighborhood \citep{hansen2008Robustness,hansen2022Central} or evaluate local sensitivity
measures \citep{andrews2017Measuring,jorgensen2023Sensitivity}, the biased estimate barely moves, spanning less than
one-tenth of the benchmark sensitivity range. Even shifting the surrogate's simulated moments to match the targets at
the benchmark estimate leaves most of this false robustness intact, and training ten times longer with Adam still
recovers less than one-third of the benchmark sensitivity range. Applying Steps~1 to~3 across the parameter domain
eliminates lazy learning without precomputed solutions, recovering both the benchmark estimate and its full sensitivity
to assumptions. Learning nonlinear departures around a fast Dynare perturbation baseline achieves comparable accuracy.
Finally, in high-dimensional applications where re-solving the model across many parameter values is prohibitive,
computing standalone solutions at just two points (the reported estimate and a re-estimate under a perturbed assumption)
suffices to check both moment fit and parameter responses, separating numerical error from genuine model uncertainty.

\smallskip\paragraph{Related literature.}\label{sec:intro_literature} Our paper relates to four strands of research.
First, we contribute to research on numerical accuracy in dynamic economics
\citep{denhaan1994Accuracy,santos2000Accuracy,denhaan2010Comparison,kubler2011Verifying,judd2017Lower,kogan2025Near},
bringing verification, validation, and uncertainty quantification (VVUQ) from scientific computing
\citep{oberkampf2010Verification,renner2026Machine} to unsupervised deep learning solvers. Following \citet{kubler2005Approximate}, we interpret an approximate decision
rule as the exact solution of a slightly perturbed economy, which yields our sharp patience-elasticity bound on long-run
stock errors. We also extend classical optimality conditions for concave dynamic programs
\citep{stokeyRecursiveMethods1989} to the set of states reachable under simulation, complementing studies of how neural
networks extrapolate beyond fixed training grids \citep{kahouSpooky}. Second, we contribute to simulation-based deep
learning solvers for dynamic economies
\citep{maliarDeepLearningSolving2021,azinovicDEEPEQUILIBRIUMNETS2022,judd2026Deep}, which combine projection principles
\citep{judd1992Projection} with ergodic simulation
\citep{marcet1988Solution,denhaan1990Solving,duffy2001Approximating,judd2011Numerically}.\footnote{These solvers have
been deployed across heterogeneous-agent macroeconomics and monetary-fiscal policy
\citep[see, e.g.,][]{kahou2021Exploiting,fernandez-villaverde2023Financial,gu2024Global,kase2025Generative,nuno2025Monetary,druedahl2026Fiscal,han2026DeepHAM,sun2026Continuation},
life-cycle and labor markets
\citep[see, e.g.,][]{azinovicDEEPEQUILIBRIUMNETS2022,maliar2022Classification,payne2025Deep,reiter2025Neural,achdou2026Mastering,druedahl2026Deep},
international macroeconomics and production networks
\citep[see, e.g.,][]{bretscherRicardianBusinessCycles2022,stankovic2026Export,carvalho2026Planning}, climate policy and conflict
\citep[see, e.g.,][]{folini2025Climate,sun2025Distributional,kubler2026Using,nuno2026Defense}, and asset pricing
\citep[see, e.g.,][]{valaitis2024Machine}; for related global and sequence-space alternatives using sparse grids, tensor trains, or
higher-order perturbations, see, e.g., \citet{kruegerComputingEquilibriumOLG2004},
\citet{reiterSolvingHeterogeneousagentModels2009}, \citet{judd2014Smolyak}, \citet{brummUsingAdaptiveSparse2017},
\citet{boppart2018Exploiting}, \citet{auclert2021Using,auclert2026Higher}, and \citet{brumm2025Tensor}.} Recent work in
this literature addresses complementary challenges of simulation-based training. \citet{azinovic-yang2025Deep} cast
neural-network solvers in sequence space by conditioning on shock histories so that the input distribution stays
fixed as the policy updates, and \citet{yang2025Structural} use structural reinforcement learning. \citet{schaab2026Equilibrium} adapt world models from artificial intelligence to visit
off-path crisis and transition states, decouple continuation values from current price updates, and summarize
wealth distributions via a hierarchical joint-embedding predictive architecture \citep[H-JEPA;][]{lecun2022Path,maes2026LeWorldModel}, solving non-convex
heterogeneous-agent models with aggregate shocks such as a general-equilibrium extension of \citet{kaplan2014Model}. Whereas those papers expand state coverage, training stability, and model scope,
we diagnose and remove silent approximation errors that persist even when training converges smoothly to small residuals
along simulated paths. Third, we contribute to methods for handling occasionally binding constraints and refining approximate decision rules in dynamic models \citep{garcia1981Pathways,judd1998Numerical,christiano2000Algorithms,carroll2006Method,hintermaier2010Method,BrummGrill2014,azinovic2023Economics,valaitis2024Machine,carvalho2026Planning}.
We show why enforcing complementary slackness directly in the network architecture avoids the silent Euler-equation
wedges created by penalty losses, and how a grid-free Newton step on the decision rule both sharpens precision and
estimates long-run level errors. Fourth, we connect surrogate modeling in economics
\citep{ranjan2008Sequential,rasmussenGaussianProcessesMachine2008,norets2012Estimation,scheideggerMachineLearningHighdimensional2019,friedl2023Deep,chen2026Deep,duarte2026AI,kase2026Estimating,kubler2026Using,mlikota2026Sequential}
with the literatures on approximation bias in structural estimation
\citep{fernandez-villaverde2006Convergence,kristensen2017Higher,kim2026When} and sensitivity or robustness analysis
\citep{hansen2008Robustness,andrews2017Measuring,armstrong2021Sensitivity,hansen2022Central,catherine2022Robustness,christensen2023Counterfactual,jorgensen2023Sensitivity},
showing how unsupervised policy refinement eliminates lazy learning without precomputed benchmarks and prevents
numerical error from masquerading as robustness.

\paragraph{Organization of the paper.}\label{sec:intro_organization} Section~\ref{sec:model} introduces the solver framework, two-stage Levenberg--Marquardt training, and the benchmark economy.
Section~\ref{sec:failures} analyzes three single-model failures and their remedies: Section~\ref{sec:transversality}
establishes optimality on simulated sets and the dominating-plan check, Section~\ref{sec:kkt} compares constraint
architectures, and Section~\ref{sec:level} develops the level bound and policy-space Newton step.
Section~\ref{sec:surrogate} studies surrogates in estimation and sensitivity analysis, and Section~\ref{sec:conclusion}
concludes (Appendices~\ref{app:selection}--\ref{app:recipe} give proofs and details).

\section{Unsupervised Equilibrium Solvers and Benchmark Economy}\label{sec:model}

This section sets up the solver framework and maps our benchmark economy into it. Section~\ref{sec:framework} formulates recursive equilibria as functional equations, defines simulation-based, unsupervised deep learning solvers, and states what their training criterion leaves open. Section~\ref{sec:lm} introduces our two-stage weight-optimization procedure, which follows initial first-order Adam steps with Levenberg--Marquardt nonlinear least-squares updates on compact networks. Section~\ref{sec:planner} presents the benchmark economy, a stochastic growth model with irreversible investment, and derives its recursive optimality conditions from the planner's Lagrangian. Section~\ref{sec:solver_model} maps this economy into the framework of Sections~\ref{sec:framework}--\ref{sec:lm} and defines the network inputs, output maps, transition law, and unit-free training loss.

\subsection{Simulation-Based, Unsupervised Deep Learning Solvers}\label{sec:framework}\label{sec:nnpolicy}\label{sec:loss}

\paragraph{Equilibrium as a functional equation.}
Many discrete-time dynamic stochastic models can be written recursively as a functional equation for an unknown policy function \citep[for a textbook treatment, see][]{ljungqvist2018Recursive}. Let $x_t \in \mathcal{X} \subset \mathbb{R}^{n_x}$ collect the predetermined endogenous state variables and exogenous Markov states at date $t$, and let $\epsilon_{t+1}$ denote the vector of next-period innovations drawn from a known distribution. A recursive equilibrium, or optimal plan, is a policy function $y : \mathcal{X} \to \mathbb{R}^{n_y}$ mapping the current state into controls, prices, and Lagrange multipliers such that
\begin{equation}
  \E_t\Big[G\big(x_t, x_{t+1}, y(x_t), y(x_{t+1})\big)\Big] = 0,
  \qquad
  x_{t+1} = \Gamma\big(x_t, y(x_t), \epsilon_{t+1}\big),
  \label{eq:func_eq}
\end{equation}
holds at every state $x_t \in \mathcal{X}$, together with transversality conditions that rule out non-optimal or explosive paths. Here $\Gamma$ denotes the state transition law, into which accounting identities such as resource constraints are substituted so that they hold by construction. The operator $G$ stacks the remaining period-by-period equilibrium conditions: Euler equations, intratemporal optimality conditions, market-clearing conditions, and complementary slackness conditions for inequality constraints.

Structural estimation, uncertainty quantification, and policy design require solving \eqref{eq:func_eq} across a
compact domain of structural or policy parameters $\vartheta \in \Theta \subset \mathbb{R}^{n_\vartheta}$. Treating
parameters as time-invariant pseudo-states ($\vartheta_{t+1} = \vartheta_t$) augments the state vector to
$\tilde{x}_t = (x_t, \vartheta) \in \mathcal{X} \times \Theta \subset \mathbb{R}^{n_x + n_\vartheta}$, on which a
single global surrogate $y(x, \vartheta)$ satisfies the same functional equation \eqref{eq:func_eq}
\citep[see, e.g.,][]{scheideggerMachineLearningHighdimensional2019,friedl2023Deep,chen2026Deep,kase2026Estimating,kubler2026Using,mlikota2026Sequential}.
All notation below written on $x \in \mathcal{X}$ therefore applies without change to $\tilde{x} = (x, \vartheta) \in
\mathcal{X} \times \Theta$ (Section~\ref{sec:surrogate}). Computing a global solution to \eqref{eq:func_eq} poses four
challenges:\footnote{As is standard, we call a solution \emph{global} when it approximates the equilibrium
across the relevant state space (and, for a surrogate, across the parameter domain $\Theta$), in contrast to a
\emph{local} perturbation approximation around a single deterministic steady state.} (a)~the conditional expectation
over $\epsilon_{t+1}$ must be integrated at every evaluated state; (b)~tensor-product grids grow exponentially with the
combined dimension $n_x + n_\vartheta$; (c)~occasionally binding inequality constraints introduce kinks into $y$; and
(d)~equilibrium paths visit only a thin, irregular subset of the state space.

\begin{figure}[t]\centering
\begin{tikzpicture}[
  font=\small,
  stepbox/.style={draw=figink, rounded corners=3pt, line width=0.7pt, fill=#1,
               text width=6.2cm, minimum height=1.45cm, align=center, inner sep=4pt},
  arr/.style={-{Stealth[length=2.8mm]}, line width=0.9pt, draw=figslate},
  open/.style={font=\footnotesize\itshape, text=figslate, align=center, inner sep=2pt},
  openline/.style={line width=0.5pt, draw=figslate, dash pattern=on 2pt off 1.5pt}
]
  \node[stepbox=figsea!10]  (sim) at (0,0)
    {\textbf{1. Simulate}\\[1pt]{\footnotesize $x_{t+1}=\Gamma\big(x_t,\,y(x_t;\rho),\,\epsilon_{t+1}\big)$\\ collect the visited states $\mathcal{D}$}};
  \node[stepbox=figsea!10]  (net) at (8.4,0)
    {\textbf{2. Evaluate the network}\\[1pt]{\footnotesize policy $y(x;\rho)$ at the states $x\in\mathcal{D}$\\ and at their successor states}};
  \node[stepbox=figclay!10] (res) at (8.4,-2.6)
    {\textbf{3. Compute the residuals}\\[1pt]{\footnotesize loss $\mathcal{L}(\rho;\mathcal{D})$: mean squared residual\\ of the equilibrium conditions}};
  \node[stepbox=figclay!10] (upd) at (0,-2.6)
    {\textbf{4. Update the weights}\\[1pt]{\footnotesize Adam step or Levenberg--Marquardt step\\ (Section~\ref{sec:lm})}};
  \draw[arr] (sim) -- (net);
  \draw[arr] (net) -- (res);
  \draw[arr] (res) -- (upd);
  \draw[arr] (upd) -- (sim);
  \node[font=\footnotesize, text=figink, align=center] at (4.2,-1.3) {no known solution\\ and no grid};
  \node[open, anchor=south] (o1) at (0,1.1)    {only the states that the\\ candidate itself visits (Section~\ref{sec:transversality})};
  \node[open, anchor=south] (o2) at (8.4,1.1)  {constraints in the output map $h$,\\ or as a penalty in the loss? (Section~\ref{sec:kkt})};
  \node[open, anchor=north] (o3) at (8.4,-3.7) {one-period conditions only,\\ no transversality condition (Section~\ref{sec:transversality})};
  \node[open, anchor=north] (o4) at (0,-3.7)   {how small must the errors be for long-run levels\\ and for responses to parameters? (Sections~\ref{sec:level} and~\ref{sec:surrogate})};
  \draw[openline] (sim.north) -- (o1.south);
  \draw[openline] (net.north) -- (o2.south);
  \draw[openline] (res.south) -- (o3.north);
  \draw[openline] (upd.south) -- (o4.north);
\end{tikzpicture}
\caption{The training loop of a simulation-based, unsupervised deep learning solver. The network is trained on the
equilibrium conditions of the model at states that it simulates itself (Algorithm~\ref{alg:baseline} and
Section~\ref{sec:lm}). The notes in italics state what the training criterion leaves open and where each issue is
analyzed.}\label{fig:loop}
\end{figure}
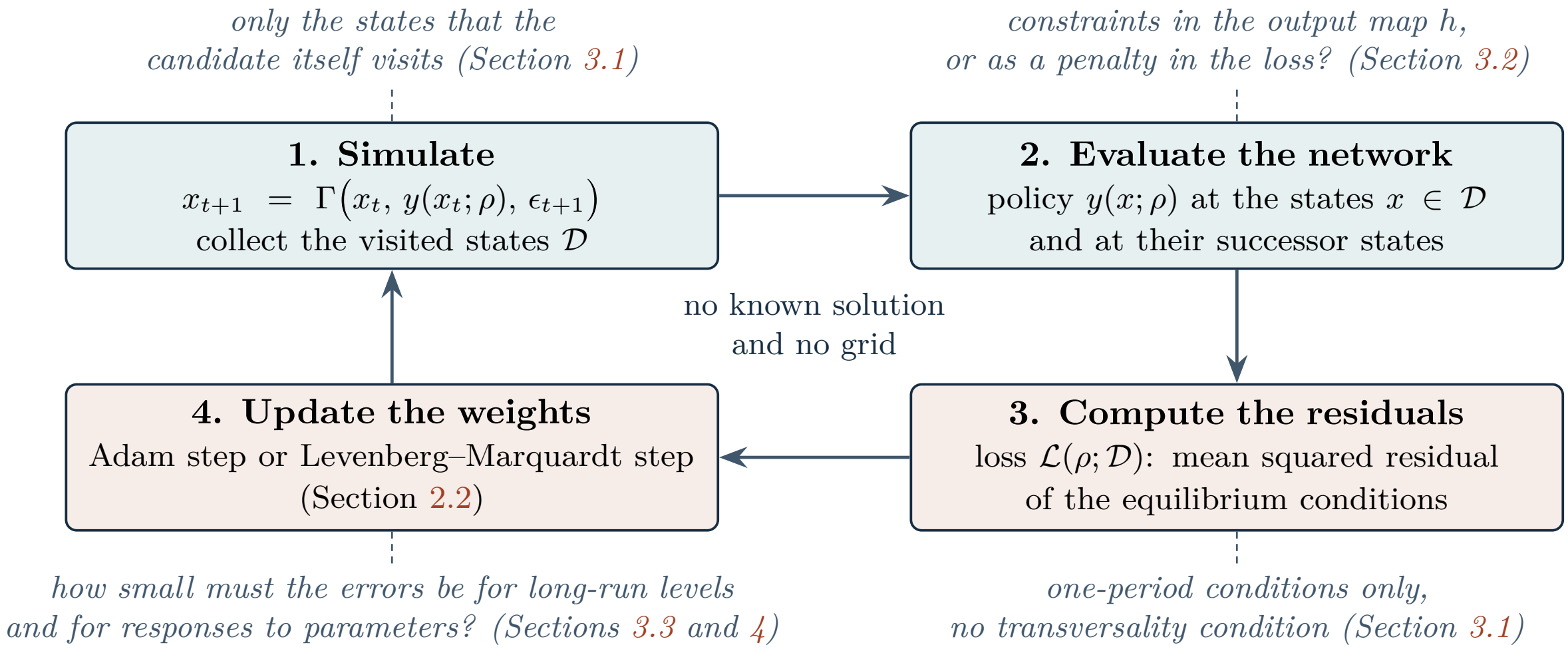

\paragraph{Learning without a known solution.}
Simulation-based, unsupervised deep learning solvers address all four challenges within the Deep Equilibrium Nets (DEQN)
framework of \citet{azinovicDEEPEQUILIBRIUMNETS2022} \citep[see also][]{maliarDeepLearningSolving2021}. Unlike
supervised learning and classical grid iterations, which fit an approximator to target values $y^*$ computed by solving
nonlinear equations or optimization problems point by point, an unsupervised DEQN uses no target labels. Instead, it
minimizes the residuals of the equilibrium conditions across a finite set of states $\mathcal{D}$ simulated under the
candidate policy itself:
\begin{equation}
  \underbrace{\frac{1}{|\mathcal{D}|} \sum_{(x, y^*) \in \mathcal{D}} \big\|y^* - y(x; \rho)\big\|^2}_{\text{supervised (target labels)}}
  \quad\text{versus}\quad
  \underbrace{\frac{1}{|\mathcal{D}|} \sum_{x \in \mathcal{D}}
    \Big\|\E_{\epsilon'}\Big[G\big(x, x', y(x; \rho), y(x'; \rho)\big)\Big]\Big\|^2}_{\text{unsupervised DEQN (equilibrium conditions)}},
  \label{eq:sup_vs_deqn}
\end{equation}
where $x' = \Gamma\big(x, y(x; \rho), \epsilon'\big)$ is the next-period state induced by the candidate policy
$y(\cdot; \rho)$ under innovation $\epsilon'$. The solver combines four components
\citep[Section~4.2]{azinovicDEEPEQUILIBRIUMNETS2022}: (i)~a neural-network approximator paired with an economic output
map, (ii)~a loss function formed from the equilibrium residuals, (iii)~an update rule for the network weights, and
(iv)~state sampling by forward simulation (Figure~\ref{fig:loop} and Algorithm~\ref{alg:baseline}).

\paragraph{Function approximator.}
A candidate policy parameterized by trainable network weights $\rho \in \mathbb{R}^{n_\rho}$ takes the form
\begin{equation}
  y(x; \rho) = h\big(x,\, \mathcal{N}(x; \rho)\big),
  \label{eq:policy}
\end{equation}
where $\mathcal{N} : \mathbb{R}^{n_{\mathrm{in}}} \to \mathbb{R}^{n_{\mathrm{out}}}$ is a neural network
($n_{\mathrm{in}} = n_x$, or $n_x + n_\vartheta$ on $\mathcal{X} \times \Theta$) and $h$ is a fixed output map with no
trainable weights that imposes economic admissibility restrictions, such as strictly positive consumption or
complementary slackness by construction (Section~\ref{sec:kkt}), so that every candidate policy is
feasible.\footnote{When a baseline policy $y_0(x) = h(x, a(x))$ is available, such as a frozen trained network
in the policy-space Newton step of Section~\ref{sec:level} or an analytical perturbation rule in
Section~\ref{sec:surrogate}, we pass $a(x) + \mathcal{N}(x; \rho)$ into $h$ and initialize the output layer at
$W_{H+1} = 0$ and $b_{H+1} = 0$. Training then starts at $y_0(x)$ while $h$ preserves feasibility.} While specialized
architectures can be substituted when model structure requires them, such as permutation-invariant networks for
symmetric agent populations \citep{kahou2021Exploiting} or distributional encoders for cross-sectional measures
\citep{schaab2026Equilibrium}, our experiments use densely connected feedforward networks. With $H$ hidden layers of
widths $m_1, \dots, m_H$, the network is the composition
\begin{equation}
  \mathcal{N}(z; \rho) = \big(\mathcal{T}_{H+1} \circ \sigma_H \circ \mathcal{T}_H \circ \dots \circ \sigma_1 \circ \mathcal{T}_1\big)(z),
  \qquad \mathcal{T}_l(u) = W_l u + b_l,
  \label{eq:mlp}
\end{equation}
of affine transformations $\mathcal{T}_l$ with weight matrices $W_l \in \mathbb{R}^{m_l \times m_{l-1}}$ and bias
vectors $b_l \in \mathbb{R}^{m_l}$ ($m_0 = n_{\mathrm{in}}$, $m_{H+1} = n_{\mathrm{out}}$), paired with smooth
elementwise activation functions $\sigma_l$ (such as $\tanh$); $\rho \in \mathbb{R}^{n_\rho}$ stacks
all entries of $\{W_l, b_l\}_{l=1}^{H+1}$. Feedforward networks approximate continuous functions on compact sets to
arbitrary accuracy \citep{hornik1989Multilayer}, and for smooth function classes the required parameter count grows
mildly with input dimension \citep{barron1993Universal}; these theorems guarantee that accurate network weights $\rho$
exist, but not that training finds them.

\paragraph{Loss function.}
To evaluate the conditional expectation over $\epsilon'$ in \eqref{eq:sup_vs_deqn}, we apply a deterministic quadrature
rule $\{(\epsilon_q, \omega_q)\}_{q=1}^{Q}$ with nodes $\epsilon_q$ and positive quadrature weights $\omega_q$
(Section~\ref{sec:solver_model}), with successor states $x'_q = \Gamma\big(x, y(x; \rho), \epsilon_q\big)$.
Writing each active equilibrium condition $m \in \mathcal{M}$ in $G$ in unit-free form, such as a
consumption-equivalent Euler error, defines the scalar residual $e^{m}(x; \rho)$ at state $x$. On a finite set of
simulated states $\mathcal{D}$, training minimizes the weighted mean squared residual
\begin{equation}
  \mathcal{L}(\rho; \mathcal{D}) = \frac{1}{|\mathcal{D}|} \sum_{x \in \mathcal{D}} \;\sum_{m \in \mathcal{M}}
    \omega_m \big(e^{m}(x; \rho)\big)^2,
  \label{eq:loss}
\end{equation}
with loss weights $\omega_m > 0$; once all residuals share a common unit-free scale, equal loss weights $\omega_m = 1$
suffice.

\paragraph{Weight updates.}
Within an episode, the visited states $x \in \mathcal{D}$ are held fixed; gradients are not propagated backward through
the simulation history that generated $\mathcal{D}$. At each state $x \in \mathcal{D}$, however, the network weights
$\rho$ enter $e^{m}(x; \rho)$ through three channels: current decisions $y(x; \rho)$, endogenous next-period states
$x'_q = \Gamma\big(x, y(x; \rho), \epsilon_q\big)$, and continuation decisions $y(x'_q; \rho)$. Automatic
differentiation differentiates through all three channels at once. Today's and tomorrow's decisions therefore update
together, rather than holding next period's policy fixed as in classical time iteration. Standard implementations update
$\rho$ by first-order stochastic gradient descent on minibatches $\mathcal{B} \subset \mathcal{D}$, typically via Adam
\citep{kingma2015Adam} (Algorithm~\ref{alg:baseline}); Section~\ref{sec:lm} introduces our second-stage
Levenberg--Marquardt updates.

\paragraph{Simulated state sampling.}
Rather than evaluating a fixed grid or sampling uniformly from an enclosing hypercube, the solver generates
$\mathcal{D}$ by simulating $N_{\mathrm{sim}}$ trajectories forward for $T$ periods under the current candidate policy
$y(\cdot; \rho)$ in episodes that alternate with weight updates (Figure~\ref{fig:loop} and
Algorithm~\ref{alg:baseline}). Carrying terminal states from each episode into the next causes $\mathcal{D}$ to track
the candidate policy's own visited ergodic set without prior domain bounds. On $\mathcal{X} \times \Theta$, each
trajectory holds its parameter vector $\vartheta \in \Theta$ constant within an episode, while a subset of parameter
draws is refreshed across episodes (Section~\ref{sec:surrogate}). Appendix~\ref{app:recipe} details the network
dimensions, sampling schedules, and optimizer settings used in our experiments.

\begin{algorithm}[ht]
\caption{Baseline first-order training of a simulation-based, unsupervised deep learning solver}\label{alg:baseline}
\begin{algorithmic}[1]
\Require initial network weights $\rho$, initial states $\{x_0^{(j)}\}_{j=1}^{N_{\mathrm{sim}}}$ (on $\mathcal{X} \times \Theta$ for a surrogate), integration rule $(\epsilon_q, \omega_q)_{q=1}^{Q}$ for the innovations
\For{episode $= 1, \dots, N_{\mathrm{episodes}}$}
  \State simulate $N_{\mathrm{sim}}$ paths forward for $T$ periods under $y(\cdot; \rho)$ via $\Gamma$ in \eqref{eq:func_eq} to collect visited states $\mathcal{D}$ ($|\mathcal{D}| = T N_{\mathrm{sim}}$), carrying terminal states forward to the next episode
  \For{epoch $= 1, \dots, N_{\mathrm{epochs}}$}
    \For{each minibatch $\mathcal{B} \subset \mathcal{D}$ of size $N_{\mathrm{mb}}$}
      \State update $\rho$ by one first-order gradient step (Adam) on $\mathcal{L}(\rho; \mathcal{B})$ in \eqref{eq:loss}
    \EndFor
  \EndFor
\EndFor
\State \Return trained policy $y(\cdot; \rho)$
\end{algorithmic}
\end{algorithm}

\paragraph{What the training criterion leaves open.}
Three properties of the objective \eqref{eq:loss} motivate our analysis below (Figure~\ref{fig:loop}). First,
\eqref{eq:loss} checks only one-period equilibrium conditions on states visited by the candidate policy and omits
infinite-horizon transversality conditions. It is therefore not obvious when small simulated residuals pick out the
optimal plan rather than a spurious stationary regime (Section~\ref{sec:transversality}). Second, when inequality constraints enter
\eqref{eq:loss} as additive penalties rather than through the output map $h$, a single Euler equation links decisions
and multipliers, so small complementarity errors act as wedges in consumption and investment (Section~\ref{sec:kkt}).
Third, \eqref{eq:loss} measures one-period errors, whereas economic applications depend on long-run levels and
comparative statics: slow stock adjustment amplifies small persistent Euler errors into large long-run level shifts
(Section~\ref{sec:level}), and first-order training across $\Theta$ mutes parameter responses, biasing structural
estimation and sensitivity analysis (Section~\ref{sec:surrogate}). All three failures occur when training converges
smoothly to small residuals; complementary work addresses the distinct problem of stabilizing divergent training
trajectories \citep{azinovic-yang2025Deep,sun2026Continuation,schaab2026Equilibrium}.

\subsection{Two-Stage Weight Optimization with Levenberg--Marquardt}\label{sec:lm}

Minimizing the empirical equilibrium loss \eqref{eq:loss} on a simulated state sample $\mathcal{D}$ is a nonlinear
least-squares problem. Stacking the weighted residuals $\sqrt{\omega_m}\,e^{m}(x; \rho)$ across all states
$x \in \mathcal{D}$ and active conditions $m \in \mathcal{M}$ into a column vector
$r(\rho) \in \mathbb{R}^{|\mathcal{M}||\mathcal{D}|}$ gives
$\mathcal{L}(\rho; \mathcal{D}) = |\mathcal{D}|^{-1} \|r(\rho)\|_2^2$, with Jacobian
$J = \partial r(\rho)/\partial \rho \in \mathbb{R}^{|\mathcal{M}||\mathcal{D}| \times n_\rho}$ and full-sample gradient
$\nabla_\rho \mathcal{L}(\rho; \mathcal{D}) = 2|\mathcal{D}|^{-1} J^\top r(\rho)$. Starting from random network weights,
first-order stochastic updates such as Adam (Algorithm~\ref{alg:baseline}) are inexpensive and effective: each step
evaluates the gradient on a small minibatch $\mathcal{B} \subset \mathcal{D}$ in $O(|\mathcal{M}||\mathcal{B}| n_\rho)$
operations without solving a linear system, and $\rho$ moves quickly toward the solution region. Near an
equilibrium, however, first-order training stalls for two reasons. Minibatch sampling adds gradient noise around
the minimum. At the same time, feedback between current decisions $y(x; \rho)$, endogenous transitions, and
continuation decisions $y(x'_q; \rho)$ across states makes the curvature matrix $J^\top J$ ill-conditioned: steep
directions shift average policy levels, while nearly flat directions control local slopes and long-run stock drift. Diagonal
preconditioners such as Adam scale weight coordinates individually and cannot untangle coupled directions.

The Levenberg--Marquardt (LM) algorithm \citep{levenberg1944Method,marquardt1963Algorithm} exploits the sum-of-squares
structure of $\mathcal{L}(\rho; \mathcal{D})$. Linearizing $r(\rho + \Delta\rho) \approx r(\rho) + J\,\Delta\rho$ around
the current weights and minimizing the penalized objective
$\|r(\rho) + J\,\Delta\rho\|_2^2 + \lambda_{\mathrm{LM}} \|\Delta\rho\|_2^2$ gives the damped Gauss--Newton update
\begin{equation}\label{eq:lm_step}
  \Delta\rho = -\big(J^\top J + \lambda_{\mathrm{LM}} I\big)^{-1} J^\top r(\rho),
\end{equation}
where each row of $J$ differentiates an equilibrium residual through current decisions, endogenous next-period
states, and continuation decisions. We scale the damping parameter by the per-residual trace of $J^\top J$ (the mean
squared residual-gradient norm), $\lambda_{\mathrm{LM}} = \mu\,\mathrm{tr}(J^\top J)/\allowbreak(|\mathcal{M}||\mathcal{D}|)$,
lowering $\mu > 0$ after accepted steps that reduce $\mathcal{L}(\rho; \mathcal{D})$ and raising $\mu$ after
rejected proposals (Appendix~\ref{app:recipe}). Whenever $J \neq 0$, $\lambda_{\mathrm{LM}} > 0$ makes
$J^\top J + \lambda_{\mathrm{LM}} I$ strictly positive definite. Large $\lambda_{\mathrm{LM}}$ produces short,
safeguarded gradient steps; small $\lambda_{\mathrm{LM}}$ approaches the pure Gauss--Newton step. Because the exact
Hessian of $\tfrac{1}{2}\|r(\rho)\|_2^2$ equals $J^\top J + \sum_i r_i(\rho) \nabla_\rho^2 r_i(\rho)$ and the second
term vanishes as equilibrium residuals approach zero, $J^\top J$ captures the full local curvature near an exact
solution using only first derivatives of the residuals. Forming $J^\top J$ and solving \eqref{eq:lm_step} by Cholesky
factorization requires $O\big(|\mathcal{M}||\mathcal{D}| n_\rho^2 + n_\rho^3\big)$ operations; the cubic linear-algebra
cost scales with the number of network weights $n_\rho$ rather than with the state-parameter dimension
$n_x + n_\vartheta$.

This cost remains modest whenever the policy network is compact. Once isolated constraint kinks are placed in the
weight-free output map $h$ rather than inside $\mathcal{N}$ (Section~\ref{sec:kkt}), the latent decision surface is
smooth and well approximated by a small network across multi-dimensional state-parameter domains. All baseline
single-output ($n_{\mathrm{out}} = 1$) networks below have $H = 2$ hidden layers of $32$ $\tanh$ units ($n_\rho = 1{,}217$
network weights at a single parameter point and $1{,}377$ weights on $\mathcal{X} \times \Theta$), so
each linear solve takes milliseconds on a CPU. Results in function approximation and scientific machine learning support
pairing compact networks with Gauss--Newton optimization. On small and moderate feedforward networks, LM achieves
orders-of-magnitude lower errors than first-order methods (SGD, Adam) and quasi-Newton or approximate-curvature
optimizers (BFGS, L-BFGS, K-FAC), while Adam needs much wider networks to approach comparable precision
\citep{hagan1994Training,taylor2022Optimizing,pooladzandi2022Improving}. The advantage is largest when minimizing
squared functional-equation residuals without target labels, as in physics-informed neural networks: operators that
couple network evaluations across points create ill-conditioned Jacobians that stall first-order training, and
Gauss--Newton or LM updates cut residual losses by several orders of magnitude on compact networks of roughly
1,500 weights \citep{muller2023Achieving,bonfanti2024Challenges,shahab2026Shallow}.

We therefore train network weights in two stages: an initial minibatch Adam phase (Algorithm~\ref{alg:baseline}) moves
$\rho$ from random initialization into the basin of attraction, after which two full-sample LM steps \eqref{eq:lm_step}
per simulated episode replace the inner Adam updates, with $\mu$ carried across steps and episodes (Figure~\ref{fig:loop}
and Appendix~\ref{app:recipe}). In economics, LM has previously been used to fit shallow networks to supervised
regression targets inside parameterized-expectations loops \citep[e.g.,][]{valaitis2024Machine}, where precomputed
continuation targets are held fixed during each regression step so LM differentiates a static single-pass network map
inside a damped outer fixed-point iteration. By contrast, prior work in economics has not applied a
two-stage Adam and Levenberg--Marquardt procedure directly to the unsupervised equilibrium-residual loss of
simulation-based deep learning solvers, where derivatives pass through current decisions, endogenous state transitions,
and continuation decisions without target labels or an outer fixed-point loop, both at a fixed calibration and for
multi-dimensional parameter surrogates.\footnote{A companion practical guide by \citet{scheidegger2026Solving} adopts the
two-stage training recipe developed here for integrated assessment models.} At a comparable state-evaluation budget,
this second stage cuts mean path Euler errors by one to two orders of magnitude relative to Adam alone. On two CPU
threads without GPU acceleration, a run takes $4$--$22$ minutes at a single parameter point and $15$--$25$ minutes for
a global surrogate (Sections~\ref{sec:kkt}--\ref{sec:surrogate} and Appendix~\ref{app:recipe}), giving an accurate
starting policy for the policy-space Newton step of Section~\ref{sec:level}.

\subsection{Benchmark Economy: Stochastic Growth with Irreversible Investment}\label{sec:planner}

We evaluate our methods in a stochastic neoclassical growth model with irreversible investment and persistent
productivity and preference shocks, a classic benchmark for occasionally binding constraints
\citep{christiano2000Algorithms}.\footnote{We adopt the specification of \citet{mlikota2026Sequential}, who estimate
this model via sequential Monte Carlo approximate Bayesian computation using a DEQN parametric surrogate.} Because the
state consists of one endogenous capital stock and two exogenous Markov processes, the endogenous grid method
\citep{carroll2006Method,hintermaier2010Method} and Chebyshev polynomial projection provide accurate reference solutions
at fixed parameter points and across the parameter domain, so policy and moment errors can be measured ex post. Despite
its low state dimension, three features make the economy a demanding test for unsupervised residual minimization: (a)~an infinite horizon, under
which period-by-period first-order conditions admit non-optimal paths unless transversality holds
(Section~\ref{sec:transversality}); (b)~investment irreversibility \eqref{eq:irreversibility}, which creates a
state-dependent kink that binds in $0\,\%$ to more than $20\,\%$ of simulated periods across parameterizations
(Section~\ref{sec:kkt}); and (c)~slow capital depreciation ($\delta$ down to $0.01$) paired with persistent shocks
(autocorrelations $\rho_a, \rho_d$ up to $0.9$), which makes long-run capital sensitive to small persistent Euler errors
and generates steep nonlinear responses across parameters (Sections~\ref{sec:level} and~\ref{sec:surrogate}).

\paragraph{The planner's problem.}
A social planner chooses sequences $\{C_t, K_{t+1}\}_{t=0}^{\infty}$ to solve
\begin{equation}
  \max_{C_t, K_{t+1}} \E_0 \sum_{t=0}^{\infty} \beta^t b_t \frac{C_t^{1-\tau} - 1}{1-\tau},
  \label{eq:objective}
\end{equation}
subject to the resource constraint and the irreversibility constraint,
\begin{align}
  C_t &= A_t K_t^{\alpha} + (1-\delta) K_t - K_{t+1},
  \label{eq:resource} \\
  K_{t+1} - (1-\delta) K_t &\ge 0,
  \label{eq:irreversibility}
\end{align}
where period utility $u(C_t) := (C_t^{1-\tau} - 1)/(1-\tau)$ (equal to $\ln C_t$ for $\tau = 1$) has marginal utility
$u'(C_t) = C_t^{-\tau}$, $\beta \in (0, 1)$ is the discount factor, $\tau > 0$ is relative risk aversion,
$\alpha \in (0, 1)$ is the capital share, $\delta \in (0, 1)$ is the depreciation rate, $Y_t = A_t K_t^{\alpha}$ is
gross output, and $I_t = K_{t+1} - (1-\delta) K_t$ is gross investment. With $b_0 = 1$, total factor productivity $A_t$
and the preference growth factor $d_t := b_t / b_{t-1}$ ($t \ge 1$) follow independent AR(1) processes in logs,
\begin{align}
  \ln A_t &= (1-\rho_a) \ln A_* + \rho_a \ln A_{t-1} + \sigma_a \epsilon_{a,t},
  \label{eq:proc_a} \\
  \ln d_t &= \rho_d \ln d_{t-1} + \sigma_d \epsilon_{d,t},
  \label{eq:proc_d}
\end{align}
where $\epsilon_{a,t}, \epsilon_{d,t} \sim \mathcal{N}(0, 1)$ are independent standard normal innovations. Because
$b_t = \prod_{s=1}^{t} d_s$ ($t \ge 1$) accumulates the innovations to $d_t$, its expectation $\E_0[b_t]$ grows
asymptotically at the rate $\exp\big(\sigma_d^2 / [2(1-\rho_d)^2]\big)$. Lifetime utility \eqref{eq:objective} is finite
on feasible plans only if discounting dominates this growth,
\begin{equation}
  \beta \exp\Big(\frac{\sigma_d^2}{2(1-\rho_d)^2}\Big) < 1,
  \label{eq:wellposed}
\end{equation}
a restriction satisfied across our entire parameter domain below.

\paragraph{Lagrangian and recursive optimality conditions.}
With discounted multipliers $\beta^t b_t \mu_t$ on the resource constraint \eqref{eq:resource} and
$\beta^t b_t \lambda_t \ge 0$ on the irreversibility constraint \eqref{eq:irreversibility}, the planner's sequential
Lagrangian is
\begin{equation}
  \mathscr{L} = \E_0 \sum_{t=0}^{\infty} \beta^t b_t \Big\{
    \frac{C_t^{1-\tau} - 1}{1-\tau}
    + \mu_t\big[A_t K_t^{\alpha} + (1-\delta) K_t - C_t - K_{t+1}\big]
    + \lambda_t\big[K_{t+1} - (1-\delta) K_t\big]
  \Big\},
  \label{eq:lagrangian}
\end{equation}
where $\mathscr{L}$ denotes the Lagrangian (distinct from the training loss $\mathcal{L}$ in \eqref{eq:loss}). Each
multiplier is a shadow price in units of date-$t$ utility: $\mu_t$ values an additional unit of date-$t$ output, and
$\lambda_t$ values relaxing the zero-investment lower bound. Differentiating $\mathscr{L}$ with respect to $C_t$ gives
$\mu_t = u'(C_t) = C_t^{-\tau}$. Differentiating with respect to $K_{t+1}$, substituting $\mu_t = C_t^{-\tau}$, and
using $b_{t+1}/b_t = d_{t+1}$ gives the intertemporal Euler equation. Because $A_t$ and $d_t$ follow first-order Markov
processes and period payoffs scale proportionally with $b_t$, the economy's Markov state is
$x = (K, A, d) \in \mathbb{R}_{++}^3$, and the recursive Kuhn--Tucker system for consumption $C(x)$, next-period capital
$K'(x)$, and the multiplier $\lambda(x)$ is
\begin{align}
  0 &= -C(x)^{-\tau} + \lambda(x)
    + \beta \E_{x'|x} \Big[ d'\Big( C(x')^{-\tau} \big(\alpha A' K'(x)^{\alpha-1} + 1 - \delta\big)
      - \lambda(x') (1-\delta) \Big) \Big],
  \label{eq:euler_rec} \\
  0 &= \lambda(x) \big[K'(x) - (1-\delta) K\big],
  \label{eq:cs_rec} \\
  K'(x) &= A K^{\alpha} + (1-\delta) K - C(x),
  \label{eq:lom_rec}
\end{align}
together with $I(x) \ge 0$ and $\lambda(x) \ge 0$, where $x' = (K'(x), A', d')$ and gross investment and output are
\begin{equation}
  I(x) = K'(x) - (1-\delta) K, \qquad Y(x) = A K^{\alpha}.
  \label{eq:investment}
\end{equation}
In \eqref{eq:euler_rec}, the difference $C(x)^{-\tau} - \lambda(x)$ is the net shadow value of a unit of installed
capital carried into the next period.

\paragraph{Deterministic steady state and parameterization.}\label{sec:ss}\label{sec:param}
Without shocks ($\sigma_a = \sigma_d = 0$, $A = A_*$, $d = 1$), replacement investment $I_* = \delta K_*$ is strictly
positive, so \eqref{eq:irreversibility} is slack ($\lambda_* = 0$), and the Euler equation of the deterministic steady
state reduces to
\begin{equation}
  1 = \beta\big[\alpha A_* K_*^{\alpha-1} + 1 - \delta\big],
  \qquad
  K_* = \left[\frac{1}{\alpha A_*}\left(\frac{1}{\beta} - 1 + \delta\right)\right]^{\frac{1}{\alpha-1}}.
  \label{eq:ss_euler0}
\end{equation}
Because $A_*$ sets the scale of output and capital, it is convenient to normalize steady-state output
$Y_* = A_* K_*^{\alpha}$ and determine $A_*$ from
\begin{equation}
  A_* = Y_*^{1-\alpha} \left[\frac{1}{\alpha}\left(\frac{1}{\beta} - 1 + \delta\right)\right]^{\alpha}.
  \label{eq:ss_A}
\end{equation}
Throughout the paper we fix $\beta = 0.99$, $\sigma_a = \sigma_d = 0.01$, and $Y_* = 1$ ($\ln Y_* = 0$), and vary the
five structural parameters $\vartheta = (\alpha, \delta, \tau, \rho_a, \rho_d)$ over the box $\Theta$ in
Table~\ref{tab:box}. Sections~\ref{sec:transversality}--\ref{sec:level} solve the model at individual parameter points
$\vartheta \in \Theta$ with state $x = (K, A, d)$, while Section~\ref{sec:surrogate} solves it across $\Theta$ with
$(x, \vartheta)$ as network inputs. While $Y_* = 1$ fixes $A_*$ in \eqref{eq:ss_A} as a known primitive of the TFP
process \eqref{eq:proc_a}, our baseline two-stage solver uses no information about the endogenous steady state $K_*$
during initialization, input scaling, or training; $K_*$ serves only ex post as a reporting unit (and in the
perturbation-initialized variant of Section~\ref{sec:surrogate}). In the stochastic economy, we summarize a policy's
long-run capital stock by its \emph{risky steady state} $K_{ss}$ \citep{coeurdacier2011Risky}, defined as the fixed
point $K'(K_{ss}, A_*, 1) = K_{ss}$ at which the stochastic decision rule settles when shock innovations are held at
zero; precautionary saving and investment irreversibility separate $K_{ss}$ from $K_*$ (Section~\ref{sec:level}).

\begin{table}[ht]\centering\small
\begin{tabular}{lccccc}\toprule
 & $\alpha$ & $\delta$ & $\tau$ & $\rho_a$ & $\rho_d$ \\ \midrule
lower & 0.2 & 0.01 & 0.9 & 0.2 & 0.2 \\
upper & 0.7 & 0.10 & 4.0 & 0.9 & 0.9 \\ \bottomrule
\end{tabular}
\caption{The parameter box $\Theta$ for $\vartheta = (\alpha, \delta, \tau, \rho_a, \rho_d)$. Fixed parameters throughout: $\beta = 0.99$, $\sigma_a = \sigma_d = 0.01$, and $Y_* = 1$ ($\ln Y_* = 0$).}\label{tab:box}
\end{table}

\subsection{From the Planner's Problem to the DEQN Loss Function}\label{sec:solver_model}

Solving the economy of Section~\ref{sec:planner} within the DEQN framework requires specifying four model-dependent
objects from Section~\ref{sec:framework}: the state inputs entering the neural network, the policy outputs
$y(x_t; \rho) = h\big(x_t, \mathcal{N}(x_t; \rho)\big)$, the state transition law $\Gamma$, and the unit-free
equilibrium residuals entering \eqref{eq:loss}. Our exposition follows \citet{scheidegger2026Solving}.

\paragraph{State inputs and policy outputs.}
At a fixed parameterization (Section~\ref{sec:failures}), the state vector is $x_t = (K_t, A_t, d_t) \in \mathbb{R}_{++}^3$
($n_{\mathrm{in}} = 3$); for the global surrogate (Section~\ref{sec:surrogate}), appending the five time-invariant
parameters $\vartheta \in \Theta$ gives $\tilde{x}_t = (K_t, A_t, d_t, \vartheta)$ ($n_{\mathrm{in}} = 8$). Because the
three state variables are strictly positive, we pass standardized logarithmic coordinates
$\big(\ln K_t,\, (\ln A_t - \ln A_*)/s_a,\, \ln d_t / s_d\big)$ into $\mathcal{N}$, where
$s_a = \sigma_a/\sqrt{1-\rho_a^2}$ and $s_d = \sigma_d/\sqrt{1-\rho_d^2}$ are the stationary standard deviations of the
exogenous log processes, while $\ln K_t$ enters without centering at $\ln K_*$. For the surrogate, $\vartheta$ is scaled
affinely from $\Theta$ onto $[-1, 1]^5$ (Appendix~\ref{app:recipe}).

Given state $x_t$, the period allocation is determined once consumption $C(x_t; \rho)$ and the irreversibility
multiplier $\lambda(x_t; \rho)$ are specified, since output $Y(x_t) = A_t K_t^{\alpha}$, gross investment
$I(x_t; \rho) = Y(x_t) - C(x_t; \rho)$, and next-period capital $K'(x_t; \rho) = (1-\delta)K_t + I(x_t; \rho)$ follow
from \eqref{eq:lom_rec}--\eqref{eq:investment}. In every specification, the output map $h$ in \eqref{eq:policy}
restricts $0 < C(x_t; \rho) \le Y(x_t)$, guaranteeing $C(x_t; \rho) > 0$ and $K'(x_t; \rho) \ge (1-\delta)K_t > 0$ for
all network weights $\rho$ so that marginal utility and marginal products remain finite throughout training. How $h$
handles the Kuhn--Tucker complementarity conditions
\begin{equation}
  I(x) \ge 0, \qquad \lambda(x) \ge 0, \qquad \lambda(x)\, I(x) = 0
  \label{eq:kkt}
\end{equation}
determines both the dimension of the network output and which equations enter the loss:
\begin{enumerate}\setlength{\itemsep}{2pt}
\item \emph{Two-output multiplier formulations ($n_{\mathrm{out}} = 2$).} The network $\mathcal{N}$ returns two
  unconstrained scalars that $h$ maps into consumption $C(x_t; \rho) \in (0, Y(x_t))$ and a nonnegative multiplier,
  $y(x_t; \rho) = \big(C(x_t; \rho),\, \lambda(x_t; \rho)\big)$, leaving $\lambda(x_t)\,I(x_t) = 0$ to be penalized in
  the loss.
\item \emph{Single-output constraint-preserving formulations ($n_{\mathrm{out}} = 1$).} The network $\mathcal{N}$
  returns a single unconstrained scalar, from which $h$ constructs
  $y(x_t; \rho) = \big(C(x_t; \rho),\, \lambda(x_t; \rho)\big)$ and $I(x_t; \rho) = Y(x_t) - C(x_t; \rho)$ so that all
  three conditions in \eqref{eq:kkt} hold at every state and for every network weight vector $\rho$
  \citep{garcia1981Pathways,hintermaier2010Method}.
\end{enumerate}
Section~\ref{sec:kkt} specifies the exact maps $h$ within each family, and the equations below encompass both.

\paragraph{State transition law.}
With $C(x_t; \rho)$ determined by the network and innovations $\epsilon_{t+1} = (\epsilon_{a,t+1}, \epsilon_{d,t+1})^\top$,
combining the resource constraint \eqref{eq:lom_rec} for $K_{t+1}$ with the exogenous laws
\eqref{eq:proc_a}--\eqref{eq:proc_d} defines the transition map $\Gamma$ in \eqref{eq:func_eq}:
\begin{equation}
  x_{t+1} = \Gamma\big(x_t, y(x_t; \rho), \epsilon_{t+1}\big) =
  \begin{pmatrix}
    A_t K_t^{\alpha} + (1-\delta) K_t - C(x_t; \rho) \\[2pt]
    A_*^{1-\rho_a} A_t^{\rho_a} \exp(\sigma_a \epsilon_{a,t+1}) \\[2pt]
    d_t^{\rho_d} \exp(\sigma_d \epsilon_{d,t+1})
  \end{pmatrix},
  \label{eq:gamma_model}
\end{equation}
augmented by $\vartheta_{t+1} = \vartheta_t$ on $\mathcal{X} \times \Theta$. Training uses \eqref{eq:gamma_model} twice:
with continuous draws $\epsilon_{t+1} \sim \mathcal{N}(0, I_2)$ to simulate forward trajectories that form
$\mathcal{D}$, and with quadrature nodes $\epsilon_q$ to compute the successor states
$x'_q = \Gamma\big(x, y(x; \rho), \epsilon_q\big)$ at which continuation terms in the residuals are evaluated.

\paragraph{Quadrature and the Lagrangian residuals.}\label{sec:three_objects}
To evaluate the conditional expectation in \eqref{eq:euler_rec}, we replace $\E_{x'|x}$ inside the residual before
squaring, which avoids conditional-variance bias, by a deterministic $Q$-node quadrature rule over
$(\epsilon_{a,t+1}, \epsilon_{d,t+1})$,
\begin{equation}
  \E_{x'|x}\big[\,f(x')\,\big] \approx \sum_{q=1}^{Q} \omega_q\, f\big(x'_q\big),
  \qquad x'_q = \Gamma\big(x, y(x; \rho), \epsilon_q\big),
  \label{eq:quadrature}
\end{equation}
with nodes $\epsilon_q = (\epsilon_{a,q}, \epsilon_{d,q})^\top$ and positive quadrature weights $\omega_q$ summing to
one. Our experiments use a $Q = 4$ degree-3 Gaussian monomial rule (Appendix~\ref{app:recipe}). For any candidate
policy, let $r^{\E}(x)$ denote its Euler residual under the exact conditional expectation $\E_{x'|x}$ and $r^{Q}(x)$
the corresponding residual under \eqref{eq:quadrature} (whether in utility units as in \eqref{eq:res_ee} or in relative
consumption units as in \eqref{eq:res_ee_c} below). Then
\begin{equation}
  r^{\E}(x) = r^{Q}(x) + R_Q(x),
  \label{eq:rule_remainder}
\end{equation}
where $R_Q(x)$ is the quadrature remainder at state $x$. The selection theory of Section~\ref{sec:transversality} is
formulated for $\E_{x'|x}$ and applies equally to any fixed quadrature rule \eqref{eq:quadrature} with positive
quadrature weights. With $R_Q(x)$ separated in \eqref{eq:rule_remainder}, we evaluate all training losses, reported
Euler errors, Newton linearizations, and error bounds in Sections~\ref{sec:failures}--\ref{sec:surrogate} under the
discretized operator $r^{Q}$.

From the Lagrangian \eqref{eq:lagrangian} and recursive system \eqref{eq:euler_rec}--\eqref{eq:lom_rec}, the model's
three period-by-period equilibrium conditions at state $x$ under \eqref{eq:quadrature} take the unscaled residual form
(suppressing $\rho$)
\begin{align}
  \ell_1(x) &:=
    -C(x)^{-\tau} + \lambda(x)
    + \beta \sum_{q=1}^{Q} \omega_q\, d'_q \Big[
      C(x'_q)^{-\tau}\big(\alpha A'_q K'(x)^{\alpha-1} + 1 - \delta\big)
      - \lambda(x'_q)\,(1-\delta)
    \Big],
  \label{eq:res_ee} \\
  \ell_2(x) &:= A K^{\alpha} + (1-\delta) K - C(x) - K'(x),
  \label{eq:res_lom} \\
  \ell_3(x) &:= \lambda(x)\,\big[K'(x) - (1-\delta) K\big],
  \label{eq:res_cs_raw}
\end{align}
where $x'_q = \big(K'(x), A'_q, d'_q\big)^\top$ is the $q$-th quadrature successor from \eqref{eq:gamma_model} and
$e^{\mathrm{EE}}(x) \equiv \ell_1(x)$ denotes the unscaled Euler residual. Here $\ell_1$ is the quadrature-discretized
first-order condition of $\mathscr{L}$ with respect to $K_{t+1}$ in date-$t$ utility units (with $\mu_t = C_t^{-\tau}$
substituted), $\ell_2$ is the resource constraint, and $\ell_3$ is complementary slackness. Because the transition law
\eqref{eq:gamma_model} computes $K'(x)$ from the resource constraint, $\ell_2(x) = 0$ for all network weights $\rho$ and
never enters the loss. Under single-output constraint-preserving maps $h$, $\ell_3(x) = 0$ for all $\rho$ as well,
leaving $\ell_1$ as the sole equilibrium condition to be learned.

\paragraph{Unit-free residuals and training loss.}
Before forming the least-squares objective \eqref{eq:loss}, each active residual is expressed in unit-free economic
terms so that all equations carry comparable scale. Following \citet{judd1992Projection}, dividing
$\ell_1(x) = e^{\mathrm{EE}}(x)$ by marginal utility $C(x)^{-\tau}$ and inverting marginal utility converts the Euler
residual into a relative consumption error:
\begin{equation}
  \varepsilon^{\mathrm{EE}}(x) := \big(1 + C(x)^{\tau}\, e^{\mathrm{EE}}(x)\big)^{-1/\tau} - 1.
  \label{eq:res_ee_c}
\end{equation}
Equation \eqref{eq:res_ee_c} is independent of utility units and measures the fractional change in date-$t$ consumption
required to satisfy \eqref{eq:res_ee} with $\lambda(x)$ and continuation terms held fixed. For example,
$|\varepsilon^{\mathrm{EE}}(x)| = 10^{-4}$ (reported as $0.01\,\%$) represents a $0.01\,\%$ one-period consumption
error; every Euler error reported in our tables and figures is $|\varepsilon^{\mathrm{EE}}|$.\footnote{Under the
single-output desired-consumption formulation of equation~\eqref{eq:wish} in Section~\ref{sec:kkt},
$C(x)^{-\tau} - \lambda(x) = \tilde{C}(x)^{-\tau}$ holds on both regimes. Normalizing \eqref{eq:res_ee} by
$\tilde{C}(x)^{-\tau}$ yields the relative error in desired consumption (equation~\eqref{eq:wish_error} in
Appendix~\ref{app:level}) used in training and Newton linearization, which avoids the date-$t$
$\min(\tilde{C}(x), Y(x))$ kink, coincides with \eqref{eq:res_ee_c} whenever $I(x) > 0$, and shares the same
zeros on binding states.}

When a two-output architecture predicts $\lambda(x)$ separately, $\ell_3$ and the sign restrictions in \eqref{eq:kkt}
are normalized by dividing investment $I(x)$ by $K'(x)$ and the multiplier $\lambda(x)$ by marginal utility
$u'(C(x)) = C(x)^{-\tau}$. In the Fischer--Burmeister formulation \citep{fischer1992Special,maliarDeepLearningSolving2021},
this yields the unit-free complementarity residual
\begin{equation}
  e^{\mathrm{FB}}(x) := \Psi^{\mathrm{FB}}\big(a(x), b(x)\big),
  \qquad a(x) = \frac{I(x)}{K'(x)}, \qquad b(x) = \frac{\lambda(x)}{C(x)^{-\tau}},
  \label{eq:res_fb}
\end{equation}
where $\Psi^{\mathrm{FB}}(a, b) := a + b - \sqrt{a^2 + b^2}$ vanishes if and only if $a \ge 0$, $b \ge 0$, and $ab = 0$;
Section~\ref{sec:kkt} also compares the plain dimensionless product $e^{\mathrm{KKT}}(x) := a(x) b(x)$. Defining the
per-condition mean squared loss components on state sample $\mathcal{D}$ by
\begin{equation}
  \mathcal{L}_{\mathrm{EE}}(\rho; \mathcal{D}) := \frac{1}{|\mathcal{D}|} \sum_{x \in \mathcal{D}} \big(\varepsilon^{\mathrm{EE}}(x; \rho)\big)^2,
  \qquad
  \mathcal{L}_{\mathrm{FB}}(\rho; \mathcal{D}) := \frac{1}{|\mathcal{D}|} \sum_{x \in \mathcal{D}} \big(e^{\mathrm{FB}}(x; \rho)\big)^2,
  \label{eq:loss_components}
\end{equation}
and setting equal loss weights $\omega_m = 1$ in \eqref{eq:loss} gives the empirical training objective:
\begin{equation}
  \mathcal{L}(\rho; \mathcal{D}) =
  \begin{cases}
    \mathcal{L}_{\mathrm{EE}}(\rho; \mathcal{D}) + \mathcal{L}_{\mathrm{FB}}(\rho; \mathcal{D}), & \text{two-output Fischer--Burmeister } (\mathcal{M} = \{\mathrm{EE}, \mathrm{FB}\}), \\[3pt]
    \mathcal{L}_{\mathrm{EE}}(\rho; \mathcal{D}), & \text{single-output formulations } (\mathcal{M} = \{\mathrm{EE}\}),
  \end{cases}
  \label{eq:loss_model}
\end{equation}
with $\mathcal{L}_{\mathrm{KKT}}(\rho; \mathcal{D}) := |\mathcal{D}|^{-1} \sum_{x \in \mathcal{D}} \big(a(x; \rho)\,b(x; \rho)\big)^2$
replacing $\mathcal{L}_{\mathrm{FB}}$ under the two-output plain-KKT formulation of Section~\ref{sec:kkt}. Minimizing
\eqref{eq:loss_model} along self-simulated paths completes the solver for our benchmark economy.
Section~\ref{sec:failures} next examines when small values of \eqref{eq:loss_model} support valid economic conclusions
and when they mislead.

\section{Pathologies and Remedies}\label{sec:failures}

Minimizing the empirical objective \eqref{eq:loss} along self-generated paths checks only one-period
equilibrium conditions at the states a candidate policy happens to visit. In simulation-based, unsupervised deep
learning solvers, this local criterion permits three distinct pathologies even when optimization converges
smoothly to small residuals:
\begin{enumerate}\setlength{\itemsep}{2pt}
\item[(a)] \emph{Spurious equilibrium selection under omitted transversality} (Section~\ref{sec:transversality}).
  Because period-by-period losses omit infinite-horizon transversality conditions, small nonzero residuals do not by
  themselves pin down the optimal plan: collapsed multiplier gradients can trap training in a stationary, wasteful
  regime, which we detect without a benchmark by testing a dominating consumption plan.
\item[(b)] \emph{Complementarity wedges at occasionally binding constraints} (Section~\ref{sec:kkt}). When inequality
  constraints enter the loss as additive penalties, primal choices and approximate multipliers appear in the same Euler
  equation, turning small multiplier errors into investment wedges. Enforcing complementary slackness directly in the
  weight-free output map $h$ (Step~1) removes this trade-off.
\item[(c)] \emph{Weak identification of long-run stock levels} (Section~\ref{sec:level}). Slow stock adjustment
  amplifies small persistent Euler errors into large errors in long-run stock levels. Pairing Levenberg--Marquardt
  weight optimization (Step~2) with a policy-space Newton step (Step~3) removes this drift and provides a reference-free
  error band.
\end{enumerate}
We study pathologies~(a)--(c) first at fixed parameterizations of our benchmark economy, where endogenous-grid
solutions measure true allocation errors ex post, before Section~\ref{sec:surrogate} shows how all three interact with
lazy learning in parametric surrogates across $\Theta$.

\subsection{Transversality and Equilibrium Selection on Simulated Domains}\label{sec:transversality}

The first pathology stems from an omitted boundary condition: the training objective \eqref{eq:loss} penalizes
period-by-period first-order conditions while omitting the infinite-horizon transversality condition, without which the
Euler equation admits a continuum of solutions from every initial stock. Two features of simulation-based deep learning solvers nonetheless favor
economically valid solutions in practice. First, standard neural-network parameterizations exhibit an inductive bias
toward smooth, non-explosive functions \citep{kahouSpooky}. Second, continuous forward simulation evaluates the loss on
the candidate policy's own reachable domain, where boundedness of endogenous stocks and shadow values can be monitored
along simulated trajectories.

In this subsection, we prove that across concave dynamic optimization problems, an exact zero of the first-order
residuals on a policy's reachable domain selects the unique optimal plan whenever simulated stocks and shadow prices
satisfy appropriate boundedness conditions. We then show that when residuals are small rather than exact zeros, a
trained network can still converge to a stationary, suboptimal allocation whose Euler errors are smaller than those of
the true optimum, and we introduce a simple dominating-plan test that rules out such policies without a benchmark.

\paragraph{Bounded zeros are optimal.}\label{sec:tv_theory}
Consider a general infinite-horizon concave dynamic optimization problem with endogenous state vector
$k_t \in \mathbb{R}^n$ and exogenous Markov state $z_t$.

\begin{assumption}[Class of models]\label{ass:short}
An infinitely lived agent chooses the state sequence $\{k_{t+1}\}_{t=0}^{\infty}$ in $\mathbb{R}^n$ to solve
\begin{equation}\label{eq:gen_problem}
  \max\ \E_0 \sum_{t=0}^{\infty} \beta^t b_t\, F(k_t, k_{t+1}, z_t) \quad\text{s.t.}\quad g(k_t, k_{t+1}, z_t) \ge 0,
\end{equation}
with $z_t$ an exogenous Markov process and $b_t > 0$ a preference shifter satisfying $b_0 = 1$ and
$b_{t+1} = b_t\, d(z_{t+1})$.
\begin{enumerate}\setlength{\itemsep}{0pt}
\item[(A1)] $F$ and $g$ are concave in $(k_t, k_{t+1})$, and $F$ is strictly concave in $k_{t+1}$.
\item[(A2)] Discounting dominates preference growth: $\beta^T\, \E_0[b_T] \to 0$ as $T \to \infty$.
\item[(A3)] Endogenous stocks are bounded below componentwise, $k_t \ge \underline{k}$ (such as nonnegative physical
  capital or finite borrowing limits).
\end{enumerate}
\end{assumption}

\begin{proposition}[Bounded zeros are optimal]\label{prop:short}
Let Assumption~\ref{ass:short} and the regularity conditions of Appendix~\ref{app:selection} hold. Simulate a candidate
policy from $x_0$, and let $D$ denote the set of all states reachable along its simulated trajectories. Suppose that at
every state in $D$ (i)~the first-order conditions hold exactly, (ii)~the endogenous state $k$ is bounded above, and
(iii)~the shadow value $q$ of the state carried into the next period is nonnegative and bounded above. Then the
candidate policy is the unique optimal policy on $D$.
\end{proposition}

Appendix~\ref{app:selection} provides the proof. By concavity and the Euler equation, no feasible competitor plan
improves cumulative discounted payoffs up to horizon $T$ by more than
$\E_0[\beta^T b_T\, q_T \cdot (k_{T+1} - \underline{k})]$, and conditions (ii)--(iii) together with (A2) send this
upper bound to zero as $T \to \infty$. In our growth model $q = C^{-\tau} - \lambda$, so condition (iii) holds whenever
the irreversibility multiplier does not exceed marginal utility and consumption remains bounded away from zero.
Proposition~\ref{prop:short} adapts the classical sufficiency argument for concave dynamic programming
\citep{stokeyRecursiveMethods1989} to a candidate rule's self-generated reachable set $D$, and its finite-support
counterpart is machine-verified in Lean~4 (Appendix~\ref{app:selection}). Uniform bounds on $D$ apply when shocks have
bounded support, including the finite-node quadrature process \eqref{eq:quadrature} minimized during training; under
unbounded continuous shock distributions such as normal innovations, $D$ is unbounded and the expected transversality
condition \eqref{eq:tvc} replaces uniform bounds (Theorem~\ref{thm:selection_general}, Appendix~\ref{app:selection}).

\paragraph{Continuous simulation.} Carrying simulated trajectories forward across training episodes evaluates the
empirical loss on states drawn from $D$ without imposing an arbitrary spatial domain or restricting off-equilibrium
behavior elsewhere. Continuous simulation penalizes explosive paths automatically, because a non-stationary candidate
drives endogenous stocks or shadow values outside bounded regions along the trajectories on which the training objective
evaluates it. Ex post, stationarity of endogenous stocks and the sign and boundedness of $q$ can be checked
along a long simulation, although finite-path checks verify boundedness only on visited states rather than across all of
$D$.

\paragraph{Scope of Assumption~\ref{ass:short}.} Assumption~\ref{ass:short} encompasses multi-dimensional neoclassical
growth and real business cycle models (including endogenous labor supply, convex adjustment costs, or irreversible
investment) as well as income-fluctuation problems with borrowing limits. When $F$ is weakly rather than strictly
concave in $k_{t+1}$, as in multi-asset portfolio choice with perfect substitutes, any policy satisfying
Proposition~\ref{prop:short} remains optimal though not necessarily unique. In decentralized economies, applying
Proposition~\ref{prop:short} to each household and firm at given prices together with market clearing guarantees a
competitive equilibrium, although equilibrium multiplicity across price systems remains possible
(Proposition~\ref{prop:equilibrium}). Excluded are non-concave environments (such as fixed adjustment costs or
endogenous default), non-time-additive recursive preferences, and forward-looking incentive or implementability
constraints (such as Ramsey taxation or limited commitment).

\paragraph{A spurious high-capital regime.}\label{sec:tv_failure}
Proposition~\ref{prop:short} requires exact zeros of the first-order conditions, whereas trained networks achieve small
nonzero residuals. Consider the benchmark economy at $(\alpha, \delta, \tau, \rho_a, \rho_d) = (0.2, 0.01, 0.9, 0.9, 0.9)$,
where investment irreversibility binds in roughly one-fifth of simulated periods under the optimal plan. Suppose a
network predicts two outputs, investment and the multiplier, minimizing the sum of the squared Euler residual and the
squared Fischer--Burmeister residual \eqref{eq:res_fb} (evaluated at $a/\delta$ rather than $a$ to match the scale of
the Euler residual), using softplus transformations on both outputs to enforce positivity. Because the standard softplus
map is strictly positive, investment and the multiplier cannot reach zero together, leaving small
complementary-slackness violations near the kink (Section~\ref{sec:kkt}). A natural attempt to capture the kink is to
steepen the softplus transformation progressively during training,
$\mathrm{softplus}_\kappa(n) = \ln(1 + e^{\kappa n})/\kappa$ with $\kappa$ raised from $1$ to $64$, so that both
outputs can reach numerical zero. Under our two-stage training procedure from standard random weight initializations,
five of ten seeds converge to a stationary high-capital regime (Appendix~\ref{app:recipe}).

Table~\ref{tab:nonsolution} compares these five converged candidate policies against five optimal policies trained with
our baseline single-output procedure (Appendix~\ref{app:recipe}) along identical 50,000-period shock sequences.
Judged by residual magnitudes and the boundedness conditions of Proposition~\ref{prop:short}, the failed candidates
look better than the optimal solutions: in every seed their mean Euler error is smaller ($0.0001$--$0.0002\,\%$ versus
$0.0011$--$0.0013\,\%$, up to twenty times lower), capital is stationary across five consecutive 10,000-period
blocks, and consumption remains strictly positive throughout so that marginal utility stays bounded. Yet the implied
allocations are far from optimal: the candidates accumulate ten to thirteen times the optimal capital stock, consume
a median of $5$--$24\,\%$ of output instead of $89\,\%$, and invest in every period, whereas optimal
investment drops to zero in $22.7\,\%$ of periods. Across all five seeds, the multiplier output vanishes along the entire
simulated trajectory.

\begin{table}[ht]\centering\small
\begin{tabular}{lcc}\toprule
 & Failed candidates & True solutions \\ \midrule
Euler error, mean & 0.0001--0.0002\,\% & 0.0011--0.0013\,\% \\
Euler error, p99.9 & 0.0013--0.0062\,\% & 0.013--0.015\,\% \\
Euler error, largest & 0.011--0.31\,\% & 0.023--0.038\,\% \\
$K_t/K_*$, mean per block & 12.4--16.9 & 1.31--1.33 \\
$K_t/K_*$, range & 10.2--17.5 & 0.64--2.38 \\
Consumption / output, median & 5--24\,\% & 89\,\% \\
Consumption / output, smallest & 0.01--0.15\,\% & 45\,\% \\
Periods with zero investment & 0\,\% & 22.7\,\% \\
Multiplier / marginal utility, largest & 0 & 0.43 \\ \midrule
Better plan feasible, $c = 1\,\%$ & 45 of 45 & 0 of 45 \\
Better plan feasible, $c = 10\,\%$ & 45 of 45 & 0 of 45 \\
\bottomrule
\end{tabular}

\caption{Failed two-output candidates with steepened softplus versus optimal solutions, five seeds each, simulated for
50,000 periods on identical shocks (min--max ranges across seeds). Optimal solutions are trained with the baseline
procedure of Appendix~\ref{app:recipe}. Euler errors are in consumption units; capital is reported in units of $K_*$;
blocks denote five consecutive 10,000-period subsamples. \emph{Better plan feasible} reports the number of start
dates (spaced every 1,000 periods) from which the dominating consumption plan \eqref{eq:one_period_plan}, with
increment $c$ equal to $1\,\%$ or $10\,\%$ of median consumption, remains feasible to the end of the 50,000-period
path in every seed.}\label{tab:nonsolution}
\end{table}

\paragraph{Checking for wasted consumption.}
Because an optimal plan maximizes lifetime utility \eqref{eq:objective} over all feasible sequences, finding a
feasible plan that delivers at least as much period utility at every date and strictly more at one date proves that the
candidate is not optimal (Proposition~\ref{prop:better}). This dominance principle requires no concavity, differentiability, Euler
equation, reference benchmark, or knowledge of the steady state. Given a candidate policy's simulated path
$\{C_t, K_t\}$, consider a perturbed plan launched at date $s$ that raises consumption by $c > 0$ at date $s$ alone and
matches the candidate policy's realized consumption levels $\{C_t\}_{t > s}$ thereafter under identical shock
realizations:
\begin{equation}\label{eq:one_period_plan}
  \hat C_s = C_s + c, \qquad \hat C_t = C_t \ \ (t > s), \qquad \hat K_{t+1} = A_t \hat K_t^{\alpha} + (1 - \delta) \hat K_t - \hat C_t, \qquad \hat K_s = K_s .
\end{equation}
The candidate policy network is not re-evaluated along the perturbed capital trajectory $\{\hat K_t\}_{t > s}$:
consuming $c$ units more at date $s$ lowers subsequent capital $\hat K_t < K_t$ and output
$A_t \hat K_t^{\alpha} < A_t K_t^{\alpha}$, while $\hat C_t$ is held fixed at the original path values $C_t$ and
$\hat K_{t+1}$ is updated mechanically through the resource constraint \eqref{eq:resource}. Whenever gross investment
$A_t \hat K_t^{\alpha} - \hat C_t$ remains nonnegative for all $t \ge s$, the perturbed plan is feasible and strictly
dominates the candidate allocation at date $s$ while matching period utility at all later dates.\footnote{In a
decentralized economy, the same budget check applies agent by agent at fixed simulated equilibrium prices.}

Along each policy's 50,000-period simulation, we set $c$ equal to $1\,\%$ and $10\,\%$ of the policy's median
consumption and launch \eqref{eq:one_period_plan} from $45$ start dates $s$ spaced every 1,000 periods, tracking
$\hat K_{t+1}$ through period 50,000. Across all five failed candidates and both increment sizes, the dominating plan
remains feasible to the end of the simulation from all $45$ start dates (Table~\ref{tab:nonsolution}). Across all five
optimal policies, by contrast, the perturbed plan violates irreversibility ($A_t \hat K_t^{\alpha} < C_t$) from every
start date within at most $72$ periods: whenever the optimal planner reaches a binding zero-investment episode
($C_t = A_t K_t^{\alpha}$), a perturbed plan carrying strictly lower capital $\hat K_t < K_t$ cannot finance
$C_t$.\footnote{A single simulated path samples finitely many shock histories, whereas Proposition~\ref{prop:better}
requires feasibility across all continuation histories; sustained feasibility over tens of thousands of periods thus
provides strong evidence against optimality along realized paths rather than a formal proof across all continuation
histories.}

\paragraph{Why the multiplier collapses, and how to prevent it.}
For large $\kappa$, $\mathrm{softplus}_\kappa(n)$ approaches $\max(n, 0)$, whose derivative
$e^{\kappa n}/(1 + e^{\kappa n})$ underflows numerically for moderately negative arguments $n$. Across all five failed
seeds, the raw network output entering the multiplier transformation lies between $-7.7$ and $-5.7$ along the entire
simulated path; at $\kappa = 64$, its derivative underflows to zero in single-precision arithmetic. More generally,
whenever a separate multiplier branch saturates at zero in an unsupervised solver, complementary-slackness residuals
vanish for any interior primal choice, so the training loss reduces to the unconstrained Euler equation and
gradient updates cannot reactivate the constraint. Avoiding steepened output maps keeps multiplier derivatives nonzero.
Better still, the single-output architectures of Section~\ref{sec:kkt} drop the separate multiplier output altogether
and recover the optimal policy in all five seeds (Table~\ref{tab:kkt_adam}).\footnote{Imposing tighter upper bounds on endogenous state variables during training can
sometimes exclude excessive-saving regimes, although specifying valid state bounds a priori in high-dimensional models
is rarely straightforward.}

\subsection{Occasionally Binding Constraints and Complementary Slackness}\label{sec:kkt}

The second pathology arises when models feature occasionally binding inequality constraints, which introduce both an
additional equilibrium unknown, the Lagrange multiplier, and a state-dependent kink determined by complementary slackness. In simulation-based,
unsupervised deep learning solvers, standard implementations predict primal choices and multipliers as separate network
outputs and add a complementarity penalty to the training loss. In our benchmark economy, investment
irreversibility \eqref{eq:irreversibility} introduces the multiplier $\lambda(x)$ and the Kuhn--Tucker conditions
\eqref{eq:kkt}. We compare two penalty-based two-output formulations against two constraint-preserving single-output
architectures (Step~1) at $(\alpha, \delta, \tau, \rho_a, \rho_d) = (0.2, 0.01, 0.9, 0.9, 0.9)$, where irreversibility
binds in roughly one-fifth of simulated periods.

\paragraph{Four ways to impose the constraint.}
Write $a = I/K'$ and $b = \lambda/u'(C)$ for gross investment and the multiplier in dimensionless form, as in
\eqref{eq:res_fb}. The four representations differ in how the output map $h$ in \eqref{eq:policy} parameterizes
$(C, \lambda)$ and in whether complementary slackness enters the loss \eqref{eq:loss_model}:
\begin{enumerate}\setlength{\itemsep}{2pt}
\item \emph{Plain KKT.} The network returns two scalar outputs $(n_1, n_2)$, mapped to $I = Y\,\mathrm{sigmoid}(n_1)$
  and $b = \mathrm{softplus}(n_2)$, and the training loss adds the squared product $(ab)^2$ to the squared Euler
  residual.
\item \emph{Fischer--Burmeister.} Using the same two-output map, the training loss adds the squared Fischer--Burmeister
  residual $\Psi^{\mathrm{FB}}(a, b)^2$ in \eqref{eq:res_fb} to the squared Euler residual
  \citep[see, e.g.,][]{maliarDeepLearningSolving2021}.
\item \emph{Garcia--Zangwill.} The network returns a single scalar output $z$, split into its positive and negative
  parts \citep{garcia1981Pathways},
  \begin{equation}\label{eq:gz}
    I = \frac{Y}{\tau}\,\max(z, 0), \qquad b = \max(-z, 0).
  \end{equation}
  At $z = 0$, investment and the multiplier both vanish; $z > 0$ gives positive investment and $z < 0$ gives a binding
  constraint. Complementary slackness holds by construction, and the loss consists solely of the squared Euler residual.
  We scale investment by $-u'(Y)/u''(Y) = Y/\tau$: near $C = Y$, investing a small amount $I = Y - C$ raises marginal
  utility $u'(C) = C^{-\tau}$ proportionally by $-u''(Y)I/u'(Y) = \tau I/Y$ to first order, so $z > 0$ measures the
  proportional rise in marginal utility from investing whereas $z < 0$ measures the multiplier relative to marginal
  utility. Across both regimes, $z$ represents the smooth proportional gap between the shadow value of capital and
  marginal utility at zero investment. That scaling removes the kink from the latent function learned by $\mathcal{N}$
  at $z = 0$.\footnote{The general mapping is $I = s_I \max(z, 0)^p$ and $b = s_L \max(-z, 0)^p$ with scales $s_I, s_L > 0$
  and exponent $p \ge 1$. \citet{garcia1981Pathways} take $p \ge 2$, which makes the mapping differentiable at $z = 0$.
  We set $p = 1$; in preliminary runs with $p = 2$, or with investment scaled by its deterministic steady-state level,
  training did not recover the solution.}
\item \emph{Hintermaier--Koeniger (HK).} The network returns a single scalar output $N$ parameterizing desired
  consumption $\tilde C = Y e^{N}$, the unconstrained consumption level at which marginal utility $u'(\tilde C)$ equals
  the discounted expected shadow value of capital. Actual allocations and multipliers follow from
  \begin{equation}\label{eq:wish}
    C = \min(\tilde C, Y), \qquad I = Y - C, \qquad \lambda = u'(C) - u'(\tilde C).
  \end{equation}
  Feasibility, $\lambda \ge 0$, and complementary slackness hold by construction for every weight vector: when
  $\tilde C < Y$, $C = \tilde C$, $I > 0$, and $\lambda = 0$; when $\tilde C \ge Y$, $C = Y$, $I = 0$, and
  $\lambda = u'(Y) - u'(\tilde C) \ge 0$. Because $u'(C) - \lambda = u'(\tilde C)$ holds on both branches, the
  Kuhn--Tucker system collapses to a single Euler equation for the smooth function $\tilde C$. The $\min$ operator
  generates the allocation kink outside $\mathcal{N}$, adapting the endogenous-grid map of
  \citet{hintermaier2010Method} to policy networks.
\end{enumerate}
In all four specifications, next-period capital and consumption remain strictly positive (with consumption floored away
from zero during early random-weight episodes under \eqref{eq:gz}; Appendix~\ref{app:recipe}). We train each
specification across five random seeds at three computational budgets: 160 episodes of Adam, 800 episodes of Adam, and
our two-stage procedure of 160 episodes of Adam followed by 300 episodes of Levenberg--Marquardt (Step~2). The
800-episode Adam budget executes at least as many gradient or Jacobian passes over simulated states as the two-stage
schedule ($800$ versus $160 + 2 \times 300 = 760$). All policies are evaluated against an endogenous grid method (EGM)
benchmark based on the \citet{hintermaier2010Method} mapping.

\paragraph{Why penalty terms distort investment.}
We simulate each trained policy for 10,000 periods on identical shocks; Table~\ref{tab:kkt_adam} reports
consumption-equivalent Euler errors \eqref{eq:res_ee_c}, complementary-slackness diagnostics, and deviations from the
EGM benchmark, where consumption distance measures the mean absolute log consumption difference on benchmark-visited
states. Because smooth sigmoid and softplus outputs never attain exact zero, Table~\ref{tab:kkt_adam} tracks near-zero
investment via $a = I/K' < \varepsilon = 10^{-4}$, which occurs in $21.7\,\%$ of periods on this 10,000-period path
under the benchmark ($21.4\,\%$ with exact $I = 0$). After 160 episodes of Adam (first block), all four specifications
achieve small training losses: mean Euler errors lie between $0.014\,\%$ and $0.13\,\%$ (99.9th percentile at most
$0.65\,\%$), and mean complementarity residuals for the two-output forms are $0.03$--$0.08\,\%$. Against the benchmark,
however, only the two single-output architectures recover the equilibrium allocation: Garcia--Zangwill and HK reach
$a < \varepsilon$ in $21.7$--$22.1\,\%$ of periods, match risky steady-state capital $K_{ss}$ within $0.9\,\%$, and
have consumption distances of at most $0.31\,\%$. Both two-output penalty formulations fail along two dimensions:
their consumption distances reach $1.6$--$2.4\,\%$ ($K_{ss}$ shifted by $+1.9$ to $+3.7\,\%$ under plain KKT and
$-1.2$ to $-0.2\,\%$ under Fischer--Burmeister), and neither ever reduces $a$ below $\varepsilon$; both violate
complementary slackness at threshold $\varepsilon$ in every simulated period. Plain KKT has the smallest
Euler error among all four specifications and the largest allocation error. This trade-off arises whenever
additive penalties enforce inequality constraints whose multipliers enter primal Euler equations: because a
single Euler equation links the primal control and the multiplier, the network can offset an inaccurate positive
multiplier wedge by distorting investment while driving the Euler residual close to zero.

\begin{table}[ht]\centering\small
\resizebox{\textwidth}{!}{%
\begin{tabular}{lccccccc}\toprule
 & \multicolumn{2}{c}{Euler error (\%)} & KKT error & Zero & Compl. & Level & Consumption \\
Form & mean & p99.9 & mean (\%) & investment (\%) & violated (\%) & vs.\ ref.\ (\%) & distance (\%) \\ \midrule
\multicolumn{8}{l}{\emph{Adam only, 160 episodes}} \\
\quad Plain KKT & 0.014--0.018 & 0.098--0.186 & 0.030--0.038 & 0.0 & 100.0 & $+1.93$ to $+3.67$ & 2.0--2.3 \\
\quad Fischer--Burmeister & 0.083--0.128 & 0.42--0.65 & 0.071--0.078 & 0.0 & 100.0 & $-1.17$ to $-0.21$ & 1.6--2.4 \\
\quad Garcia--Zangwill & 0.028--0.048 & 0.24--0.31 & 0 & 21.7--22.1 & 0.0 & $-0.86$ to $+0.25$ & 0.17--0.31 \\
\quad HK (recipe) & 0.020--0.027 & 0.13--0.23 & 0 & 21.8--22.0 & 0.0 & $-0.59$ to $+0.20$ & 0.10--0.18 \\
\addlinespace
\multicolumn{8}{l}{\emph{Adam only, 800 episodes}} \\
\quad Plain KKT & 0.0023--0.0036 & 0.021--0.034 & 0.0052--0.0060 & 0.0 & 100.0 & $-0.28$ to $-0.06$ & 0.65--0.69 \\
\quad Fischer--Burmeister & 0.0041--0.0049 & 0.032--0.041 & 0.0069--0.0080 & 12.7--15.2 & 14.0--17.5 & $-0.14$ to $-0.07$ & 0.067--0.075 \\
\quad Garcia--Zangwill & 0.0060--0.0191 & 0.032--0.111 & 0 & 21.7--21.8 & 0.0 & $+0.02$ to $+0.28$ & 0.027--0.111 \\
\quad HK (recipe) & 0.010--0.013 & 0.063--0.094 & 0 & 21.8 & 0.0 & $-0.18$ to $+0.11$ & 0.015--0.061 \\
\addlinespace
\multicolumn{8}{l}{\emph{160 episodes of Adam and 300 of Levenberg--Marquardt}} \\
\quad Plain KKT & 0.00010--0.00015 & 0.00064--0.00126 & 0.00010--0.00012 & 16.1--16.4 & 20.8--27.8 & $-0.11$ to $-0.10$ & 0.077--0.085 \\
\quad Fischer--Burmeister & 0.00033--0.00039 & 0.0022--0.0038 & 0.000085--0.000095 & 21.6 & 0.3--0.4 & $-0.01$ & 0.0080--0.0083 \\
\quad Garcia--Zangwill & 0.00085--0.00134 & 0.010--0.015 & 0 & 21.7 & 0.0 & $-0.01$ & 0.0066--0.0083 \\
\quad HK (recipe) & 0.0011--0.0013 & 0.013--0.015 & 0 & 21.7 & 0.0 & $-0.01$ & 0.0068--0.0088 \\
\midrule
Reference (EGM) & 0.0026 & 0.013 & 0 & 21.7 & & & \\
\bottomrule
\end{tabular}
}
\caption{Comparison of four constraint representations across three training budgets at
$(\alpha, \delta, \tau, \rho_a, \rho_d) = (0.2, 0.01, 0.9, 0.9, 0.9)$, five seeds each (min--max ranges across seeds;
all entries in percent, so $0.01$ denotes $0.01\,\%$). Adam only runs the first-order phase of Appendix~\ref{app:recipe}
without Levenberg--Marquardt; $800$ Adam episodes execute at least as many gradient or Jacobian passes over simulated
states as the two-stage procedure ($160$ Adam + $300$ LM). Euler errors are evaluated over 10,000 periods of each
policy's own simulation in consumption units. \emph{KKT error} denotes the mean complementary-slackness residual
entering each specification's loss (zero by construction for Garcia--Zangwill, HK, and the EGM benchmark).
\emph{Zero investment} reports the share of periods with $a = I/K' < \varepsilon$, and \emph{Compl.\ violated} reports
the share of periods with $\min\{a, b\} > \varepsilon$ ($b = \lambda/u'(C)$), both at $\varepsilon = 10^{-4}$ under
common shocks (the benchmark sets $I = 0$ in $21.4\,\%$ of periods and $a < \varepsilon$ in $21.7\,\%$).
\emph{Level vs.\ ref.} reports risky steady-state capital $K_{ss}$ relative to the EGM benchmark, and
\emph{Consumption distance} reports the mean absolute log consumption error on benchmark-visited states.}\label{tab:kkt_adam}
\end{table}

\begin{figure}[ht]\centering
\IncludeFigIfExists{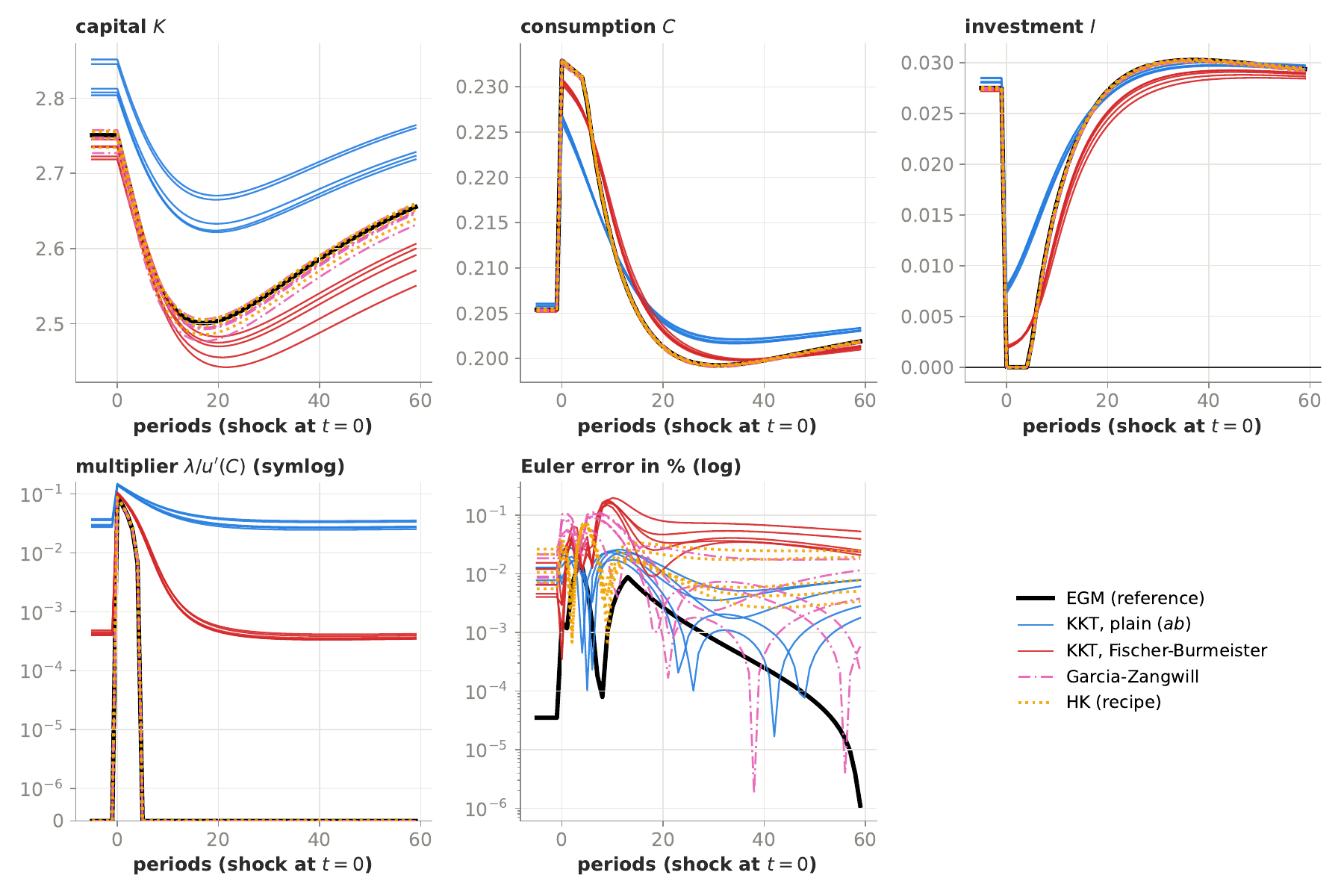}
\caption{Impulse responses after 160 episodes of Adam (first block of Table~\ref{tab:kkt_adam}) following a
$-3\sigma_d$ preference shock at $t = 0$ that drives the economy onto the irreversibility bound, initialized at each
policy's own risky steady-state capital $K_{ss}$. Thin colored curves show the five seeds of each specification; black
denotes the EGM benchmark. The bottom-left panel plots the normalized multiplier $\lambda/u'(C)$ on a symmetric log
scale (linear below $10^{-6}$), and the bottom-middle panel plots $|\varepsilon^{\mathrm{EE}}|$ in percent along each
path.}\label{fig:irf_kkt_adam16}
\end{figure}

\paragraph{Checking complementary slackness without a benchmark.}
Two reference-free checks expose penalty failures on simulated paths: tabulating joint positivity
$\min\{a, b\} > \varepsilon = 10^{-4}$ in Table~\ref{tab:kkt_adam} and tracing the impulse
response to a binding shock (Figure~\ref{fig:irf_kkt_adam16}). In Figure~\ref{fig:irf_kkt_adam16}, Garcia--Zangwill and
HK track the benchmark closely (investment remains at zero for five periods and the multiplier vanishes as soon as
investment resumes), whereas plain KKT reduces investment only to roughly one-quarter of its initial level while
maintaining $b > 10^{-2}$ throughout, and Fischer--Burmeister leaves residual investment near $7\,\%$ of its initial
level with $b \approx (3\text{--}5) \times 10^{-4}$ during unconstrained periods; path Euler errors (bottom-middle
panel) do not distinguish the four specifications. Violations escape the loss penalty because smooth sigmoid and
softplus maps keep $a$ and $b$ strictly positive while small investment-to-capital ratios under slow depreciation
($a \approx 0.01$) downweight $b$ inside the product $ab$. Under plain KKT, $b \approx 3 \times 10^{-2}$ after 160
episodes ($ab \approx 3 \times 10^{-4}$) and $b \approx 5 \times 10^{-3}$ after 800 episodes
(Appendix~\ref{app:kkt_adam}; $ab \approx 5 \times 10^{-5}$) match the magnitude of the Euler residual, yet $b$ enters
the Euler equation \eqref{eq:euler_rec} unweighted as an investment wedge that distorts consumption by $2.0$--$2.3\,\%$
after 160 episodes and $0.7\,\%$ after 800. Because a fixed threshold $\varepsilon$ misses positive multipliers below
$\varepsilon$, plotting $b = \lambda/u'(C)$ on a logarithmic scale along a binding impulse response provides the
sharpest reference-free check.

\begin{figure}[ht]\centering
\IncludeFigIfExists{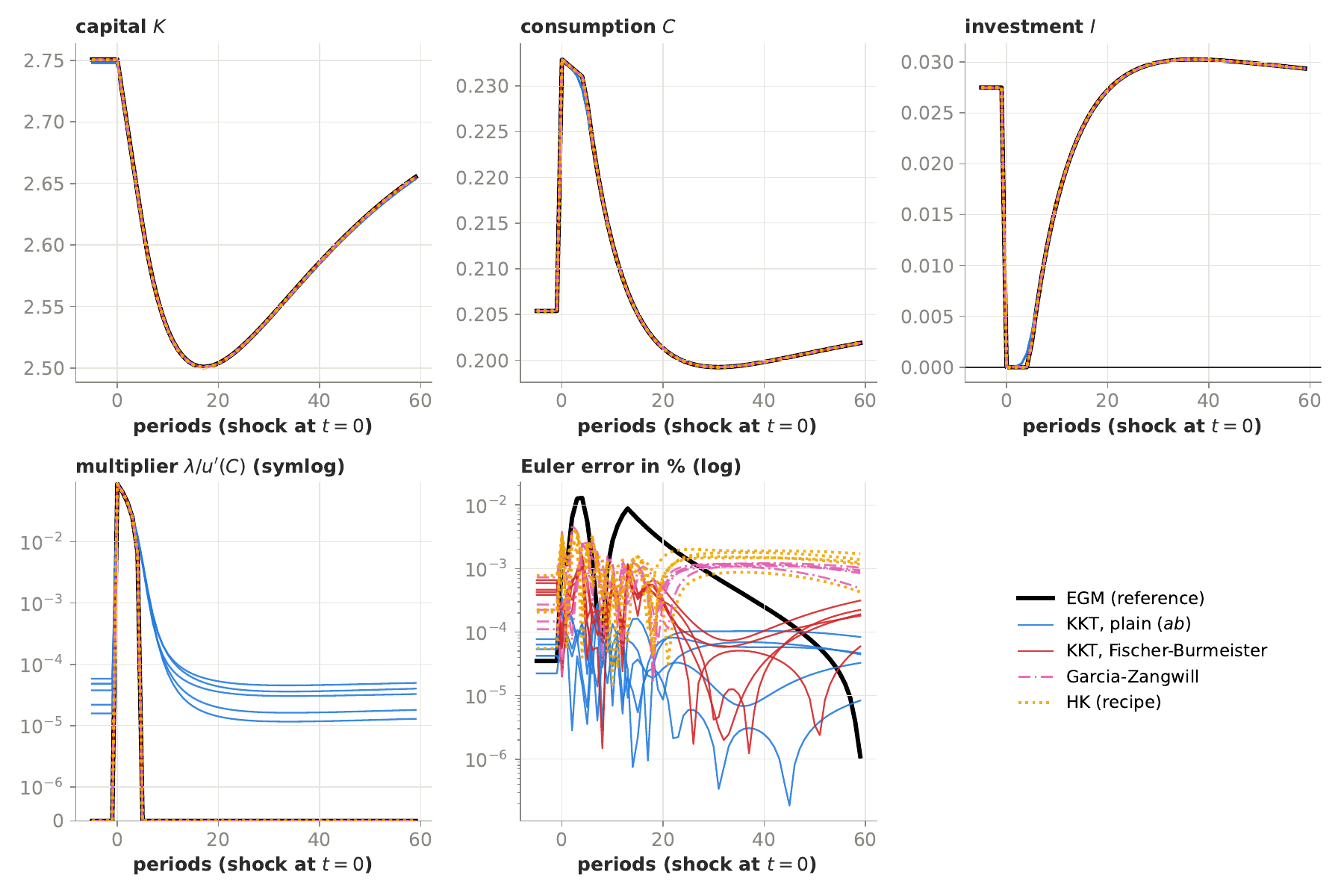}
\caption{Impulse responses after two-stage training (160 episodes of Adam followed by 300 episodes of
Levenberg--Marquardt; third block of Table~\ref{tab:kkt_adam}), under the shock and plotting conventions of
Figure~\ref{fig:irf_kkt_adam16}.}\label{fig:irf_kkt_lm}
\end{figure}

\paragraph{Two-stage training and architectural choice.}
Under our two-stage training procedure (160 Adam episodes followed by 300 Levenberg--Marquardt episodes; third block of
Table~\ref{tab:kkt_adam} and Figure~\ref{fig:irf_kkt_lm}), mean Euler errors fall to $0.0001$--$0.0013\,\%$, below the
EGM benchmark's $0.0026\,\%$. Fischer--Burmeister, Garcia--Zangwill, and HK all recover the benchmark allocation:
consumption distances fall to $0.007$--$0.009\,\%$, steady-state capital errors to $0.01\,\%$, and near-zero
investment shares to $21.6$--$21.7\,\%$ (benchmark: $21.7\,\%$). Only plain KKT still violates complementary slackness
at threshold $\varepsilon$ ($20.8$--$27.8\,\%$ of periods and $0.08\,\%$ consumption distance), even though it
has the smallest Euler error ($0.0001\,\%$). Under extended first-order training alone (800 Adam episodes;
Appendix~\ref{app:kkt_adam}), plain KKT remains distorted ($0.7\,\%$ consumption distance and $100\,\%$ violation rate),
while Fischer--Burmeister approaches the allocation ($0.07$--$0.08\,\%$ consumption distance) yet still understates
near-zero investment episodes ($12.7$--$15.2\,\%$) and violates complementary slackness at $\varepsilon$ in
$14.0$--$17.5\,\%$ of periods. Two-output multiplier penalties thus require much tighter optimization tolerances before
binding regimes are resolved. Across unsupervised equilibrium solvers, we therefore advise against plain product
penalties and favor enforcing complementary slackness in the output map $h$ (Step~1): HK and Garcia--Zangwill enforce complementary slackness by construction at every training budget without penalty-weight tuning. Fischer--Burmeister is viable at a
single parameter point when paired with second-order optimization and multiplier checks, although
Sections~\ref{sec:tv_failure} and~\ref{sec:surrogate} show that it remains vulnerable to multiplier collapse when output
maps are steepened or parameters vary across a domain. Between the two constraint-preserving designs, HK is simplest
whenever constrained controls admit a closed-form projection from unconstrained desired choices (here
$C = \min(\tilde C, Y)$) that collapses net shadow values to a smooth function; when multiple inequality constraints
interact without a closed-form projection, Garcia--Zangwill extends to general constraint systems via one latent scalar
per constraint scaled by local first-order curvature (here $-u'(Y)/u''(Y) = Y/\tau$).

\subsection{Long-Run Stock Levels and Policy-Space Newton Refinement}\label{sec:level}

The third pathology arises in dynamic models with slow-moving endogenous stocks: small one-period Euler residuals pin
down the local slope of a policy function while identifying the long-run level at which endogenous stocks settle only
weakly. In our benchmark economy, we summarize long-run capital accumulation by the risky steady-state capital stock
$K_{ss}$ \citep{coeurdacier2011Risky}. A candidate saving rule can satisfy conventional Euler-error thresholds by more
than an order of magnitude while misplacing $K_{ss}$ by several percent. Below, we document this drift under first-order
training, derive a sharp first-order sensitivity bound determined by the discount-factor elasticity of steady-state
capital, and pair second-order weight optimization (Step~2) with an unsupervised policy-space Newton step (Step~3) that
reaches single-precision arithmetic limits and gives a reference-free point estimate and error band for long-run
stock levels.

\paragraph{Steady-state drift under Adam.}
At $(\alpha, \delta, \tau, \rho_a, \rho_d) = (0.2, 0.01, 4, 0.9, 0.9)$, higher risk
aversion induces stronger precautionary saving so that irreversibility rarely binds (zero investment in $0.2\,\%$ of
periods). All networks use the single-output HK architecture \eqref{eq:wish} with two hidden layers of 32 $\tanh$ units
trained in single precision across five random seeds (Appendix~\ref{app:recipe}). We compare 800 episodes of Adam alone
(evaluated every 10th episode) against our two-stage schedule of 160 Adam episodes and 300 Levenberg--Marquardt
episodes. During optimization we report mean consumption-equivalent Euler errors on each episode's training paths; for
final policies we evaluate 10,000 simulated periods of each policy's own path. Recall from
Section~\ref{sec:ss} that a policy's risky steady-state capital $K_{ss}$ solves $K'(K_{ss}, A_*, 1) = K_{ss}$ with shock
innovations held at zero; writing $\ell = \log K_{ss}$ (and $\ell^*$ for the exact solution), $K_{ss}$ is an equilibrium
property of the stochastic decision rule and differs from the deterministic steady state $K_*$. True allocation errors
are measured against an EGM benchmark whose own mean Euler error is $0.00008\,\%$.

\begin{figure}[t!]\centering
\IncludeFigIfExists{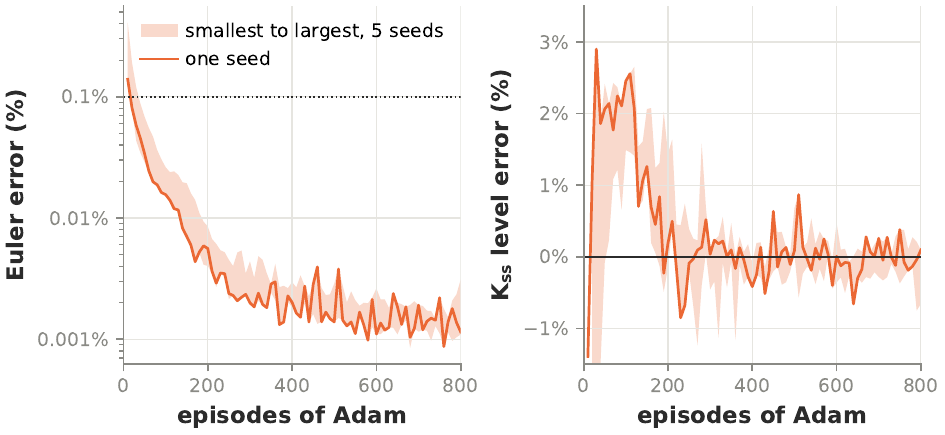}
\caption{Euler residuals and steady-state capital drift during 800 episodes of Adam training at $\tau = 4$, evaluated
every 10th episode across five seeds. The left panel plots the mean Euler error along each episode's simulated training
paths (dotted line: $0.1\,\%$ threshold); the right panel plots the percentage deviation of risky steady-state capital
$K_{ss}$ from the EGM benchmark (vertical axis truncated; during episodes 10--40, errors span $-17.7$ to $+2.9\,\%$).
Shaded bands report five-seed min--max ranges and solid curves trace seed~0.}\label{fig:level_adam_np}
\end{figure}

\begin{figure}[t!]\centering
\IncludeFigIfExists{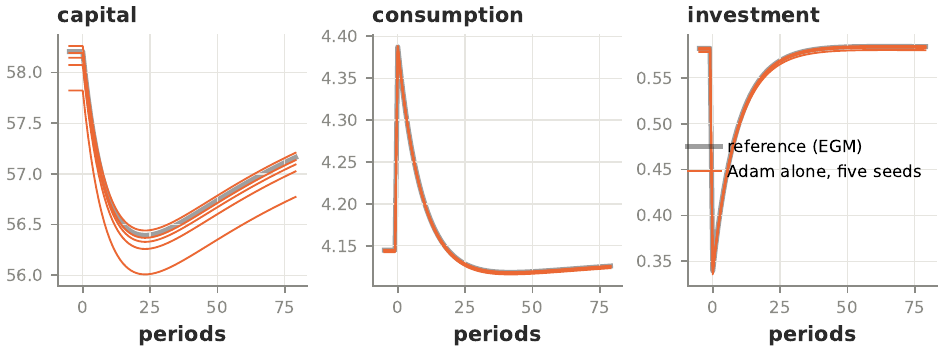}
\caption{Impulse responses of capital, consumption, and investment in levels following a $-3\sigma_d$ preference shock
at $t = 0$, initialized at each policy's own risky steady-state capital $K_{ss}$. The gray curve denotes the EGM
benchmark (mean Euler error $0.00008\,\%$); the orange curves show the five policies after 800 episodes of Adam
(Figure~\ref{fig:level_adam_np}), which achieve mean path Euler errors of $0.0011$--$0.0032\,\%$ while misplacing
$K_{ss}$ by $-0.66$ to $+0.09\,\%$.}\label{fig:level_irf_np}
\end{figure}

Figure~\ref{fig:level_adam_np} tracks first-order training of the policy network under Adam. Although the mean Euler
error falls below the conventional $0.1\,\%$ threshold between episodes 20 and 40 and plateaus at $0.001$--$0.004\,\%$
by episode 400 (left panel), risky steady-state capital $K_{ss}$ continues to drift (right panel). Across the final 200
episodes, $K_{ss}$ spans $-0.8$ to $+0.5\,\%$ relative to the EGM benchmark, shifts by a median of $0.17$--$0.31\,\%$
per seed every 10 episodes, and deviates from the benchmark by more than $0.1\,\%$ in 59 of 105 checkpoints; at episode
800, $K_{ss}$ errors range from $-0.66$ to $+0.09\,\%$. Policy slopes are pinned down much more tightly than levels:
over the final 200 episodes, the median consumption distance on benchmark-visited states is $0.03\,\%$ compared with a
$0.12\,\%$ median error in $K_{ss}$; impulse responses match the benchmark's shape but shift
vertically in capital (Figure~\ref{fig:level_irf_np}). Even without a benchmark, two observable patterns signal this
inaccuracy: within each seed, $K_{ss}$ continues to drift across checkpoints after mean Euler residuals plateau, and
converged policies settle at different steady-state capital stocks across random seeds.

\paragraph{Weak identification and the patience-elasticity bound.}
Steady-state capital drifts because one-period Euler equations identify slow-moving stock levels only weakly. Consider
first the deterministic version of the economy ($\sigma_a = \sigma_d = 0$). For a candidate policy that invests
positively at its steady state $x_{ss} = (K_{ss}, A_*, 1)$, the successor state satisfies $x' = x_{ss}$, so
\eqref{eq:euler_rec} yields
\begin{equation}\label{eq:level_det}
  \beta\big(\alpha A_* K_{ss}^{\alpha-1} + 1 - \delta\big) = \big(1 + s(x_{ss})\big)^{-\tau},
  \quad
  \log K_{ss} - \log K_* \approx \frac{\tau\, s(x_{ss})}{g_0}, \quad g_0 = (1-\alpha)\big(1 - \beta(1-\delta)\big),
\end{equation}
to first order in $s(x_{ss})$, where $s(x)$ denotes the policy's signed desired-consumption Euler residual
\eqref{eq:wish_error} and $K_*$ is the deterministic steady state \eqref{eq:ss_euler0}.\footnote{Under the HK mapping
\eqref{eq:wish}, the desired-consumption Euler residual $s(x)$ defined in \eqref{eq:wish_error} coincides with the
consumption-equivalent Euler residual \eqref{eq:res_ee_c} whenever the irreversibility constraint is slack ($I(x) > 0$)
and shares the same zeros when $I(x) = 0$.} At this parameterization $\tau/g_0 = 251$, so a $0.001\,\%$ Euler error at
the steady state shifts $K_{ss}$ by $0.25\,\%$, matching the drift in Figure~\ref{fig:level_adam_np}. Because
$\delta = 0.01$ makes the net marginal product of capital a small fraction of the gross return, large capital movements
are required to offset a slight change in the Euler residual. Appendix~\ref{app:level} generalizes $\tau/g_0$ to the
stochastic economy.

\begin{proposition}[Sensitivity of steady-state capital to the Euler error]\label{prop:wedge}
Let a policy of the form \eqref{eq:wish} have desired-consumption Euler residual $s(x)$ and log steady-state capital
$\ell$, and let $\eta_\beta = d\ell^*/d\log\beta$ denote the discount-factor elasticity of the true solution's
steady-state capital.
\begin{enumerate}
\item[(a)] For any small constant $c$, the exact optimal policy for perturbed discount factor $\beta(1+c)^{\tau}$
  exhibits constant residual $s(x) = c$ at every state of the original economy and satisfies
  $\ell - \ell^* = \tau\eta_\beta\, c$ to first order in $c$. Consequently, no unsigned norm or quantile of $|s|$
  (mean, 99.9th percentile, or supremum under any state distribution) bounds $|\ell - \ell^*|$ more tightly than
  $\tau\eta_\beta$ times that statistic.
\item[(b)] Under the regularity conditions of Assumption~\ref{ass:positive} (Appendix~\ref{app:level}),
  $\ell - \ell^* = \langle \psi, s \rangle$ to first order in the policy error, where the weighting measure
  $\psi \ge 0$ is computed at the policy itself and its sum tends to $\tau\eta_\beta$ as the policy approaches the
  solution. Hence $|\ell - \ell^*| \le \tau\eta_\beta \sup|s|$ to first order, attained with equality by a constant
  residual.
\end{enumerate}
\end{proposition}

Under Proposition~\ref{prop:wedge}(a), a constant Euler residual shifts log steady-state capital by $\tau\eta_\beta$
times that residual, and no unsigned summary statistic of residual magnitude can certify long-run capital with a smaller
multiplier. Residuals of constant sign represent the worst case, whereas residuals that change sign along simulated
trajectories partially cancel in $\langle \psi, s \rangle$ (part~b). Because least-squares training penalizes unsigned
squared residuals rather than the signed integral $\langle \psi, s \rangle$, minor shifts in the spatial sign pattern of
$s(x)$ across Adam updates cause $K_{ss}$ to drift continuously even after mean squared residuals plateau. Part~(a)
holds in any dynamic economy in which $\beta$ multiplies continuation values linearly across Euler equations while
remaining feasibility and intratemporal conditions do not depend on $\beta$; part~(b) additionally invokes
Assumption~\ref{ass:positive}, whose positivity and contraction conditions follow here partly from standard curvature
signs and are verified numerically along simulated chains, measuring the policy error by its level and its slope in log
capital (Appendix~\ref{app:level}).

At this stochastic calibration, finite differences in $\beta$ on the EGM benchmark give $\eta_\beta = 84$ and hence
$\tau\eta_\beta = 336$; every Adam and Levenberg--Marquardt checkpoint lies within the reference cone
$\pm\tau\eta_\beta$ times its mean Euler error in Figure~\ref{fig:level_fan_np}. Two operational lessons follow prior to
any benchmark comparison. First, because a constant residual of $0.0003\,\%$ shifts $K_{ss}$ by
$336 \times 0.0003\,\% \approx 0.1\,\%$, certifying steady-state capital to within $0.1\,\%$ from unsigned residual
magnitudes alone requires Euler errors at or below $0.1/336 \approx 0.0003\,\%$ (for which the closed-form deterministic
ratio $\tau/g_0 = 251$ already gives a pre-training guide of $0.0004\,\%$). Second, although part~(b) implies
$|\ell - \ell^*| \le \tau\eta_\beta \sup|s|$ to first order, combining each policy's own reference-free estimate of
$\tau\eta_\beta$ ($336$ for final policies and $398$--$494$ after Adam; Appendix~\ref{app:newton}) with the maximum
residual observed along a simulated path produces valid but very wide intervals ($51$--$139\,\%$ after Adam
versus actual errors of $0.19$--$2.06\,\%$, and $2.0$--$15.0\,\%$ for final policies versus at most $0.015\,\%$),
because worst-case tail residuals exceed path means by factors of $15$ to $578$ and rarely share a uniform sign.

\begin{figure}[t!]\centering
\IncludeFigIfExists[0.8\textwidth]{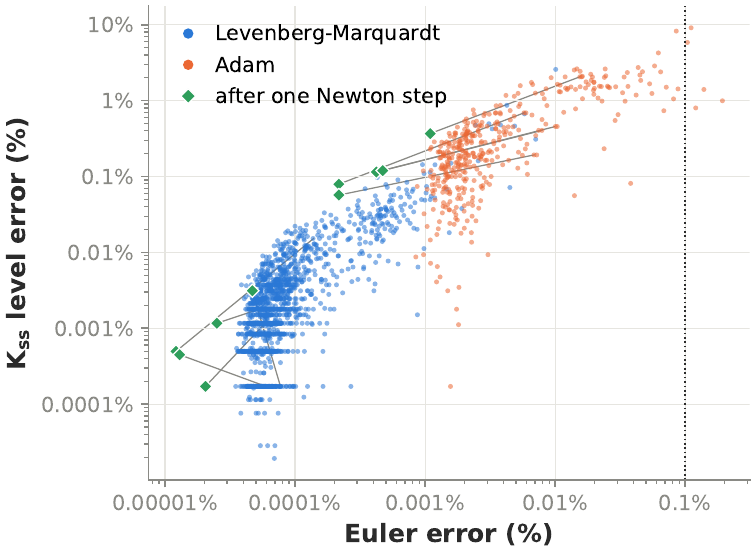}
\caption{Absolute percentage error in risky steady-state capital $K_{ss}$ (relative to the EGM benchmark) versus mean
path Euler error across training stages at $\tau = 4$ (five seeds; dotted vertical line: $0.1\,\%$ threshold). Orange
circles show Adam checkpoints every 10th episode (Figure~\ref{fig:level_adam_np}; five early checkpoints above $10\,\%$
omitted) together with the five 160-episode post-Adam policies; blue circles show all 300 subsequent
Levenberg--Marquardt episodes; and green diamonds show policies after one policy-space Newton step applied to the five
post-Adam and five two-stage policies, joined by thin lines to their pre-Newton policies.}\label{fig:level_scatter_np}
\end{figure}

\begin{figure}[ht]\centering
\begin{subfigure}[t]{0.49\textwidth}\centering
\IncludeFigIfExists{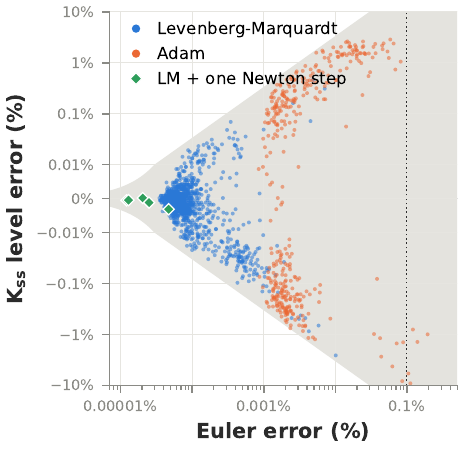}
\caption{Signed $K_{ss}$ level error against Euler error}\label{fig:level_fan_np}
\end{subfigure}\hfill
\begin{subfigure}[t]{0.49\textwidth}\centering
\IncludeFigIfExists{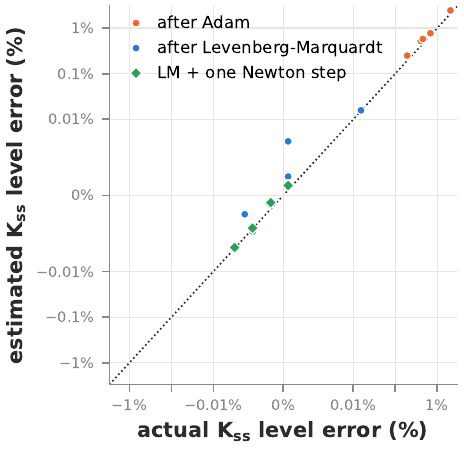}
\caption{Estimated versus actual $K_{ss}$ level error}\label{fig:bound_scatter_np}
\end{subfigure}
\caption{(a)~Signed percentage error in risky steady-state capital $K_{ss}$ versus mean path Euler error for the
policies in Figure~\ref{fig:level_scatter_np} (post-Newton values shown for two-stage policies only; vertical axis
linear within $\pm 0.01\,\%$ and logarithmic outside). The gray cone marks $\pm \tau\eta_\beta$ times the mean Euler
error ($\eta_\beta = 84$ from the EGM benchmark), the first-order shift induced by a constant residual of that size
(not a formal bound, which requires $\sup|s|$). (b)~Reference-free point estimate versus actual percentage error in
$K_{ss}$ across 15 policies: five post-Adam and five two-stage policies (estimated via the Newton shift
$\ell(\tilde C) - \ell(\tilde C_{\mathrm{new}})$), plus five Newton-refined two-stage policies (estimated from weighted
signed post-step residuals along the Markov chains of $B$). The dotted line marks equality (both axes linear within
$\pm 0.001\,\%$ and logarithmic outside); in all 15 cases, the true error lies within the estimated error
band.}\label{fig:level_diag_np}
\end{figure}

\paragraph{Levenberg--Marquardt and the policy-space Newton step.}
Eliminating steady-state drift therefore requires Euler residuals roughly two orders of magnitude smaller than
first-order Adam training attains. Stage~2 of our weight-optimization procedure, Levenberg--Marquardt, achieves most of
this reduction (Figure~\ref{fig:level_scatter_np}): across 300 episodes after the 160-episode Adam phase, mean path
Euler errors drop from $0.006$--$0.015\,\%$ to at most $0.00014\,\%$ (versus $0.00008\,\%$ for the EGM
benchmark). Steady-state capital $K_{ss}$ lands within $0.015\,\%$ of the benchmark, and all five seeds agree within
$0.017\,\%$.

To reach the precision limit of single-precision arithmetic and quantify any remaining level error, we apply one
unsupervised policy-space Newton step (Step~3) to the frozen trained policy (Algorithm~\ref{alg:newton}). Linearizing
the quadrature-discretized functional equation around a candidate decision rule \citep{judd1998Numerical} on
self-simulated domains applies to smooth or piecewise-smooth equilibrium systems across
multi-dimensional state and parameter spaces, and improves on continued weight-space optimization or classical time
iteration for two reasons. First, the base network $\log\tilde C$ has to represent order-one policy variations
in single-precision arithmetic, which limits weight-space resolution at the $10^{-5}$--$10^{-7}$ scale.
Freezing $\log\tilde C$ and training an additive companion network $d(x)$ scaled to the base
residual puts all 1,217 weights and the full floating-point mantissa to work on the policy
correction. Multi-stage and multi-level neural networks for differential equations rest on the same idea: each additional
network is rescaled and trained to correct the remaining error of the previous ones
\citep{wang2024Multi,aldirany2024Multi}. Second, in the linearized Euler equation
\[
  s(x) + A(x)\,d(x) + \sum_{q=1}^{Q} P_q(x)\,d(x'_q) = 0,
\]
the residual $s(x)$, Jacobian coefficients $A(x) = \partial s(x)/\partial\log\tilde C(x)$ (which incorporates the
endogenous effect of current consumption on next-period capital $K'(x)$) and
$P_q(x) = \partial s(x)/\partial\log\tilde C(x'_q)$, and quadrature successor states $x'_q$ are all evaluated at the
frozen base policy $\tilde C$, while the unknown correction $d$ enters jointly at $x$ and $x'_q$. Unlike a
time-iteration step, which holds continuation decisions fixed and contracts slowly at rate $\approx 0.99$ when
$\delta = 0.01$, solving this linear functional equation inverts multi-period error propagation in a single solve.
Fitting $d$ lowers the two-stage policies' mean Euler errors to $0.00001$--$0.00005\,\%$, reaching the resolution limit
of single-precision arithmetic ($2^{-23} \approx 0.000012\,\%$), and matches benchmark $K_{ss}$ within $0.003\,\%$.
Applied to post-Adam policies without Levenberg--Marquardt, one Newton step reduces mean Euler errors by factors of $14$
to $32$ while leaving level errors of $-0.06$ to $-0.37\,\%$ due to second-order remainder terms from larger pre-step
errors; Step~3 thus complements rather than replaces Step~2, and it also provides the reference-free level-error
estimate below (Appendix~\ref{app:newton}).

\begin{algorithm}[ht]
\caption{One policy-space Newton step on a frozen trained policy (here $N_{\mathrm{episodes}} = 500$,
$N_{\mathrm{sim}} = 400$, $T = 32$, $N_{\mathrm{epochs}} = 2$)}\label{alg:newton}
\begin{algorithmic}[1]
\Require frozen trained policy $\log\tilde C$ and its desired-consumption Euler residual $s$ \eqref{eq:wish_error}
\State initialize additive companion network $d$ ($2 \times 32$ $\tanh$, output layer zeroed, scaled by initial residual magnitude) and set $\log\tilde C_{\mathrm{new}} = \log\tilde C + d$
\For{episode $= 1, \dots, N_{\mathrm{episodes}}$}
  \State simulate $N_{\mathrm{sim}}$ paths of $T$ periods forward under $\tilde C_{\mathrm{new}}$ to collect visited states $\mathcal{D}$ ($|\mathcal{D}| = T N_{\mathrm{sim}}$)
  \State at each state $x \in \mathcal{D}$, evaluate at the frozen policy $\tilde C$ the residual $s(x)$, quadrature successors $x'_q$, and exact derivatives $A(x) = \partial s(x)/\partial \log\tilde C(x)$ and $P_q(x) = \partial s(x)/\partial \log\tilde C(x'_q)$ via automatic differentiation
  \For{epoch $= 1, \dots, N_{\mathrm{epochs}}$}
    \State update the weights of $d$ by one Levenberg--Marquardt step on $\frac{1}{|\mathcal{D}|}\sum_{x \in \mathcal{D}} \big(s(x) + A(x)\,d(x) + \sum_{q=1}^{Q} P_q(x)\,d(x'_q)\big)^2$
  \EndFor
\EndFor
\State \Return refined policy $\log\tilde C_{\mathrm{new}} = \log\tilde C + d$
\end{algorithmic}
\end{algorithm}

\paragraph{Estimating and bounding the level error.}
Letting $\tilde C_{\mathrm{new}}$ denote the Newton-refined policy, the pre-step error in log steady-state capital
decomposes as
\begin{equation}\label{eq:level_split}
  \ell(\tilde C) - \ell^* = \underbrace{\ell(\tilde C) - \ell(\tilde C_{\mathrm{new}})}_{\text{estimate (computed)}}
  + \underbrace{\ell(\tilde C_{\mathrm{new}}) - \ell^*}_{\text{error after the step}} .
\end{equation}
The first term is observed from the steady-state fixed points of $\tilde C$ and $\tilde C_{\mathrm{new}}$, while the
second term depends on the post-step residual of $\tilde C_{\mathrm{new}}$. Appendix~\ref{app:level} proves the
following result.

\begin{proposition}[Reference-free level-error estimate and bound]\label{prop:estimate}
Let $\tilde C$ be a trained policy of the form \eqref{eq:wish} and $\tilde C_{\mathrm{new}}$ the policy after a
candidate correction $d$, with $\log\tilde C_{\mathrm{new}} = \log\tilde C + d$.
\begin{enumerate}
\item[(a)] Under Assumption~\ref{ass:positive} evaluated at the trained policy $\tilde C$, if $d$ solves the linearized
  functional equation of Algorithm~\ref{alg:newton} exactly, then $-d(x)$ estimates the pre-step error of $\log\tilde C$
  at state $x$, and $\ell(\tilde C) - \ell(\tilde C_{\mathrm{new}})$ in \eqref{eq:level_split} estimates the pre-step
  error of $\log K_{ss}$. Both estimates are accurate to second order in the pre-step error of $\log\tilde C$ and the
  correction $d$, where the size of each includes its slope in log capital, with the pointwise estimate holding at every
  state from which simulated chains rarely approach the kink $\tilde C = Y$ (Appendix~\ref{app:level}).
\item[(b)] Under parts (i) and (ii) of Assumption~\ref{ass:positive} evaluated at the refined policy
  $\tilde C_{\mathrm{new}}$, for any candidate correction $d$ and to first order in the post-step policy error,
  \begin{equation}\label{eq:defect_level}
    \ell(\tilde C) - \ell^* \in \big[\ell(\tilde C) - \ell(\tilde C_{\mathrm{new}})\big] \pm |\gamma_c|\, B ,
  \end{equation}
  where $B$ denotes the expected weighted sum of the refined policy's absolute Euler residual and second-order
  linearization remainder along Markov chains initialized at its steady state \eqref{eq:defect}, and $\gamma_c$ denotes
  the derivative of $\log K_{ss}$ with respect to a uniform shift in $\log\tilde C_{\mathrm{new}}$.
\end{enumerate}
\end{proposition}

Proposition~\ref{prop:estimate} makes the policy-space Newton step a self-contained post-training check. The
correction $-d(x)$ estimates the policy error state by state, the observed shift
$\ell(\tilde C) - \ell(\tilde C_{\mathrm{new}})$ estimates the pre-step steady-state capital error to second order, and
the residual remaining after the step bounds what that point estimate misses without any external benchmark. Part~(b)
holds for any fitted network $d$: an imperfect fit in Algorithm~\ref{alg:newton} leaves a larger post-step residual and
widens $B$, so the band becomes more conservative rather than too narrow. Because the quantities entering
\eqref{eq:defect_level} are evaluated numerically ($B$ via Monte Carlo chains, operator positivity checked on visited
states, the nonlinear remainder via uniform-shift probes, and $\gamma_c$ via central differences), the resulting
interval serves as a practical post-training estimate of the first-order bound rather than a formal interval-arithmetic
certificate (Appendix~\ref{app:newton}).

Table~\ref{tab:newton_np} and Figure~\ref{fig:bound_scatter_np} report empirical coverage. Across the five post-Adam
policies, the reference-free estimate of the $K_{ss}$ error spans $+0.25$ to $+2.43\,\%$ against true errors of $+0.19$
to $+2.06\,\%$, with estimated error bands of $\pm 0.07$ to $\pm 0.38\,\%$. Across the five two-stage (Adam + LM)
policies, the estimate spans $-0.001$ to $+0.016\,\%$ against true errors of $-0.002$ to $+0.015\,\%$, with estimated
error bands of $\pm 0.009$ to $\pm 0.017\,\%$. For all $10$ policies in Table~\ref{tab:newton_np}, the true
steady-state capital error lies inside the estimated band. Figure~\ref{fig:bound_scatter_np} also evaluates the $5$
post-Newton policies: rather than training a second correction network, we reuse the
Markov chains simulated for $B$ and accumulate the signed post-step residuals $s_c$ in place of $|s_c|$ to get a
first-order estimate of the remaining error $\ell(\tilde C_{\mathrm{new}}) - \ell^*$ at no additional training cost
(Proposition~\ref{prop:wedge}(b); Appendix~\ref{app:newton}); all $5$ post-Newton errors fall inside their estimated
bands as well. This chain-only estimator does not replace the Newton step on less accurate policies: applied to the
post-Adam policies without a Newton step, the accompanying band widens from $\pm 0.07$--$0.38\,\%$ to
$\pm 1.8$--$7.3\,\%$, because $B$ then accumulates the much larger pre-step unsigned residuals. Beyond our benchmark
economy, this Markov-chain error band extends to scalar functionals whenever the quadrature rule has finitely many
successor nodes per state, the positivity and contraction conditions of Assumption~\ref{ass:positive} hold along
simulated chains, policy errors (including state slopes) are small, chains rarely visit a kink, and the target
functional varies smoothly with the local policy. Section~\ref{sec:surrogate} applies Algorithm~\ref{alg:newton} to the
eight-dimensional parametric surrogate.

\begin{table}[ht]\centering\small
\resizebox{\textwidth}{!}{%
\begin{tabular}{lccccccc}\toprule
 & & \multicolumn{2}{c}{Euler error, mean (\%)} & \multicolumn{3}{c}{$K_{ss}$ level error (\%)} & \\ \cmidrule(lr){3-4} \cmidrule(lr){5-7}
Run & Seeds & before Newton & after Newton & actual & estimate & error band $\pm$ & Inside \\ \midrule
Adam & 5 & 0.006--0.015 & 0.0002--0.0011 & $+0.19$ to $+2.06$ & $+0.25$ to $+2.43$ & 0.07--0.38 & 5 of 5 \\
Adam + LM & 5 & 0.00005--0.00014 & 0.00001--0.00005 & $-0.002$ to $+0.015$ & $-0.001$ to $+0.016$ & 0.009--0.017 & 5 of 5 \\
\bottomrule
\end{tabular}
}
\caption{Policy-space Newton step and reference-free steady-state error bands at $\tau = 4$, evaluated across five seeds
after Stage~1 (160 Adam episodes) and after Stage~2 (160 Adam + 300 Levenberg--Marquardt episodes). Euler errors are
10,000-period path means in percent (min--max ranges across seeds). \emph{Actual} $K_{ss}$ level error is measured
against the EGM benchmark (benchmark mean Euler error: $0.00008\,\%$); \emph{estimate} denotes
$\ell(\tilde C) - \ell(\tilde C_{\mathrm{new}})$ in \eqref{eq:level_split}; \emph{error band} denotes the estimated
bound $|\gamma_c| B$ in \eqref{eq:defect_level}; and \emph{Inside} counts seeds whose true error lies within
$\text{estimate} \pm (\text{error band} + 2\,\text{SE})$.}\label{tab:newton_np}
\end{table}

\FloatBarrier

\section{Parametric Surrogates: Estimation and Sensitivity Analysis}\label{sec:surrogate}

Many quantitative applications in macroeconomics, finance, and public policy require solving a nonlinear stochastic model across thousands of parameter configurations rather than at a single calibration. Nesting an inner equilibrium solver inside an outer optimization or sampling loop makes such exercises costly or intractable in high-dimensional settings. Treating structural or policy parameters $\vartheta \in \Theta$ as time-invariant pseudo-states ($\vartheta_{t+1} = \vartheta_t$) alongside the state vector $x_t$ removes this bottleneck: a single trained network $y(x, \vartheta; \rho)$ approximates equilibrium decision rules across the entire parameter domain $\Theta$, solving the model once upfront and cutting out the inner solver loop. Parametric surrogates have therefore become a central tool for structural estimation, global uncertainty and misspecification analysis, optimal policy and welfare evaluation, and comparative statics across structural regimes \citep{scheideggerMachineLearningHighdimensional2019,friedl2023Deep,chen2026Deep,kase2026Estimating,kubler2026Using,mlikota2026Sequential}.

Eliminating the inner solver loop also means that every moment evaluation, parameter estimate, and policy counterfactual inherits the approximation errors of a single network across $\Theta$. Whereas point estimation queries the levels of simulated moments across $\Theta$, econometric inference, sensitivity matrices, and misspecification checks query their derivatives with respect to parameters. A reliable surrogate must therefore recover both policy levels and parameter derivatives globally across $\Theta$. This is demanding because all three single-model pathologies of Section~\ref{sec:failures} show up across $\Theta$ alongside a fourth failure specific to parameter variation. Across $\Theta$, investment irreversibility binds frequently in some parameter regions and never in others, so penalty-based architectures face localized multiplier collapse and spurious over-saving regimes (pathologies~(a) and~(b)). Meanwhile, the amplification factor $\tau/g_0$ from one-period Euler residuals to long-run capital spans nearly two orders of magnitude, which rules out any single residual threshold (pathology~(c)). At the same time, first-order gradient training across $\Theta$ induces lazy learning \citep{chizat2019Lazy,friedl2023Deep}, muting how simulated outcomes respond to structural parameters even where Euler residuals satisfy conventional tolerances and cross-seed variance is tiny. Because muted parameter derivatives both push point estimates into stiffer regions of the parameter space and flatten local sensitivity slopes, surrogate errors are self-concealing rather than self-diagnosing: an inaccurate surrogate makes structural estimates appear artificially robust. Fixing all four problems requires combining architectural constraint enforcement (Step~1), Levenberg--Marquardt weight optimization (Step~2), and policy-space Newton refinement (Step~3). Section~\ref{sec:surrogate_policy} builds the policy surrogate step by step and checks each stage against $121$ standalone single-point benchmarks. Section~\ref{sec:surrogate_estimation} shows how lazy learning biases structural estimates and produces spurious robustness in calibrated-parameter sensitivity analysis, and how two standalone model solutions separate numerical approximation error from genuine model uncertainty.

\subsection{Policy Surrogates Across Parameters and Lazy Learning}\label{sec:surrogate_policy}

\paragraph{Setup and single-point benchmarks.} The surrogate takes the five structural parameters $\vartheta = (\alpha, \delta, \tau, \rho_a, \rho_d) \in \Theta$ (Table~\ref{tab:box}) as inputs together with the state $x = (K, A, d)$, parameterizing $y(x, \vartheta; \rho) = h\big(x, \vartheta, \mathcal{N}(x, \vartheta; \rho)\big)$ with the same $2 \times 32$ $\tanh$ hidden architecture (1,377 network weights for one output), optimizers, and single-precision arithmetic used at single parameter points. Each simulated trajectory holds one $\vartheta$ fixed; in every episode, one-quarter of non-vertex parameter draws are refreshed while trajectories continue for retained points (Appendix~\ref{app:recipe} details sampling schedules, training budgets, and runtimes).

We build the surrogate incrementally across five specifications corresponding to the upper rows of Table~\ref{tab:ladder_np}:
\begin{enumerate}\setlength{\itemsep}{0pt}
\item[0a.] \emph{Two outputs, uniform sampling, Adam.} The two-output Fischer--Burmeister penalty specification \eqref{eq:res_fb}, trained with Adam on parameter points drawn uniformly from $\Theta$.
\item[0b.] \emph{Boundary-enriched sampling.} Retains all $32$ vertices of $\Theta$ in every episode together with points on lower-dimensional faces ($1$--$4$ parameters at a bound) and interior uniform draws ($25\,\%$, $16\,\%$, and $59\,\%$ of training states, respectively).
\item[1.] \emph{Constraint built into the network.} Replaces the two-output penalty architecture with the single-output HK desired-consumption map \eqref{eq:wish}.
\item[2.] \emph{Levenberg--Marquardt.} Replaces extended first-order training with our two-stage schedule (160 Adam episodes followed by 300 Levenberg--Marquardt episodes) at a comparable state-evaluation budget.
\item[3.] \emph{Policy-space Newton step.} Applies Algorithm~\ref{alg:newton} to the frozen Step~2 surrogate using a $3 \times 64$ additive companion network (8,961 network weights).
\end{enumerate}
We also evaluate two variants: extending Step~1 to ten times the Adam budget, and \emph{residual learning} from prior analytical approximations (in the spirit of \citealp{silver2018Residual}; lower block of Table~\ref{tab:ladder_np}), where $\log \tilde C(x, \vartheta) = \log \tilde C_0(x, \vartheta) + \mathcal{N}(x, \vartheta; \rho)$ initializes the network output layer at zero around Dynare's first- or second-order unconstrained perturbation rule $\tilde C_0$ and optimizes with Levenberg--Marquardt.

Every specification is trained across five random seeds and checked point by point against $121$ standalone single-point solutions ($32$ vertices, $43$ face/edge points, and $46$ interior points, $89$ of which never enter the persistent vertex set; mean benchmark Euler error at most $0.0015\,\%$, Appendix~\ref{app:refs}). At each benchmark point we evaluate 10,000-period path Euler errors (mean and 99.9th percentile), mean absolute log consumption distance along benchmark-visited states, and relative steady-state capital error ($K_{ss}$ versus the single-point benchmark). For compactness, Table~\ref{tab:ladder_np} reports the median and maximum across the $121$ points for the worst of the five seeds; Table~\ref{tab:ladder_np_full} in Appendix~\ref{app:refs} reports full five-seed ranges and counts of points exceeding a $1\,\%$ error in $K_{ss}$, which we cite in the text below.

\paragraph{Steady-state errors across the parameter box.} Under first-order Adam optimization (Steps~0a--1), median path-mean Euler errors across the $121$ points are $0.06$--$0.09\,\%$ ($0.2$--$1.3\,\%$ at the worst point) and satisfy the conventional $0.1\,\%$ threshold at $66$--$96$ of the $121$ points (Tables~\ref{tab:ladder_np} and~\ref{tab:ladder_np_full}). Allocations and long-run stocks remain far from the benchmark: consumption distances reach $1.0$--$1.4\,\%$ at the median point ($13$--$56\,\%$ at the worst point), while $K_{ss}$ errs by $1.5$--$2.7\,\%$ at the median point, reaches $34$--$620\,\%$ at the worst point, and exceeds $1\,\%$ at $70$--$92$ of the $121$ points. Small residuals offer no protection. Even among parameter points with mean Euler error below $0.1\,\%$, $K_{ss}$ misses the benchmark by more than $1\,\%$ at $27$--$60$ points (up to $28$--$62\,\%$).

As established in Section~\ref{sec:level}, level errors concentrate where slow depreciation amplifies one-period wedges: median $K_{ss}$ errors reach $10$--$32\,\%$ across the $16$ vertices with $\delta = 0.01$, compared with $0.5$--$3.2\,\%$ at $\delta = 0.10$. Across the vertices of $\Theta$, the deterministic sensitivity multiplier $\tau / g_0$ in \eqref{eq:level_det} spans nearly two orders of magnitude, from $10$--$122$ at $\delta = 0.10$ to $57$--$670$ at $\delta = 0.01$: a $1\,\%$ error in $K_{ss}$ corresponds roughly to a $0.1\,\%$ Euler residual where $\tau/g_0 = 10$ but demands $0.0015\,\%$ where $\tau/g_0 = 670$. Consequently, no uniform residual threshold suffices across $\Theta$. Increasing the Adam budget tenfold lowers median Euler errors to $0.014$--$0.017\,\%$ (below $0.1\,\%$ at $120$--$121$ points), yet leaves $K_{ss}$ off by more than $1\,\%$ at $30$--$42$ points and by $9$--$13\,\%$ at the worst point.

\begin{table}[t!]\centering\small
\setlength{\tabcolsep}{4pt}
\resizebox{\textwidth}{!}{%
\begin{tabular}{lcccccccc}\toprule
 & \multicolumn{2}{c}{Euler error, mean (\%)} & \multicolumn{2}{c}{Euler error, p99.9 (\%)} & \multicolumn{2}{c}{Cons.\ distance, mean (\%)} & \multicolumn{2}{c}{$K_{ss}$ level error (\%)} \\
\cmidrule(lr){2-3} \cmidrule(lr){4-5} \cmidrule(lr){6-7} \cmidrule(lr){8-9}
Step & median & max & median & max & median & max & median & max \\ \midrule
0a: Two outputs, Adam & 0.086 & 1.2 & 0.40 & 7.5 & 1.2 & 16 & 2.5 & 51 \\
0b: + vertices, faces & 0.075 & 1.3 & 0.37 & 3.6 & 1.4 & 56 & 2.7 & 620 \\
1: + one output & 0.077 & 0.49 & 0.42 & 2.3 & 1.3 & 15 & 2.1 & 34 \\
\quad (10 $\times$ budget) & 0.017 & 0.069 & 0.098 & 0.50 & 0.19 & 4.4 & 0.48 & 13 \\
2: + LM & 0.0032 & 0.028 & 0.018 & 0.54 & 0.039 & 0.51 & 0.098 & 2.6 \\
3: + Newton step & 0.00071 & 0.0086 & 0.0043 & 0.24 & 0.0089 & 0.55 & 0.022 & 2.1 \\
\midrule
\multicolumn{9}{l}{\textbf{Residual learning}} \\
\multicolumn{9}{l}{\emph{Dynare, first order}} \\
Dynare alone & 0.011 & 0.45 & 0.019 & 1.7 & 0.33 & 34 & 0.97 & 57 \\
LM only & 0.0014 & 0.017 & 0.010 & 0.14 & 0.012 & 0.44 & 0.027 & 1.8 \\
\quad + Newton step & 0.00020 & 0.0076 & 0.0023 & 0.11 & 0.0020 & 0.25 & 0.0050 & 1.1 \\ \midrule
\multicolumn{9}{l}{\emph{Dynare, second order}} \\
Dynare alone & 0.00015 & 0.13 & 0.00060 & 1.2 & 0.0027 & 8.7 & 0.0085 & 22 \\
LM only & 0.0014 & 0.017 & 0.010 & 0.16 & 0.015 & 0.85 & 0.043 & 2.4 \\
\quad + Newton step & 0.00018 & 0.011 & 0.0013 & 0.36 & 0.0023 & 0.38 & 0.0059 & 1.6 \\
\bottomrule
\end{tabular}
}
\caption{Step-by-step accuracy of the policy surrogate across $121$ parameter points in $\Theta$, reporting the median and maximum across points for the worst of five seeds (ranked by median mean Euler error, column~1). Euler errors are evaluated over 10,000 periods of the surrogate's own trajectory at each point; \emph{Cons.\ distance, mean} reports the mean absolute log consumption difference on states visited by the single-point benchmark; and \emph{$K_{ss}$ level error} reports the percentage deviation in risky steady-state capital. Table~\ref{tab:ladder_np_full} (Appendix~\ref{app:refs}) reports full five-seed ranges, 99.9th-percentile consumption distances, and counts of points with $|K_{ss}\text{ error}| > 1\,\%$. Steps~0a--2 execute comparable state budgets; \emph{$10 \times$ budget} runs ten times as many Adam episodes; Step~3 adds $500$ Newton episodes; and \emph{Residual learning} trains $600$ Levenberg--Marquardt episodes without Adam from zeroed corrections around Dynare's unconstrained first- or second-order perturbation rules.}\label{tab:ladder_np}
\end{table}

\paragraph{Multiplier collapse on the parameter box.} Across the $121$ benchmark points, irreversibility binds in more than $1\,\%$ of simulated periods at only six points ($2.1$--$22.8\,\%$, all with $\delta = 0.01$, $\tau = 0.9$, and $\rho_d \ge 0.8$) and never at $110$.\footnote{Along a 10,000-period simulation, a period is classified as binding when $a < b$ in \eqref{eq:res_fb}, which reduces to exact zero investment ($I = 0$) under single-output architectures.} At the parameterization of Sections~\ref{sec:tv_failure}--\ref{sec:kkt} ($22.8\,\%$ benchmark binding frequency), two-output Fischer--Burmeister networks miss in both directions under Adam: uniform sampling (Step~0a) binds in $0$--$8\,\%$ of periods ($K_{ss}$ $11$--$23\,\%$ too high), while boundary sampling (Step~0b) binds in $45$--$50\,\%$ of periods in four seeds and $0\,\%$ in the fifth ($K_{ss}$ seven times too high).

Unlike at a single parameter point (Section~\ref{sec:kkt}), pairing the two-output penalty formulation with Levenberg--Marquardt fails on the parameter box $\Theta$. Although median Euler errors drop to $0.005$--$0.020\,\%$ (below $0.1\,\%$ at $102$--$116$ points), the boundary-sampled two-output network never binds in any of the five seeds at the Section~\ref{sec:kkt} vertex and accumulates $9$--$17$ times optimal $K_{ss}$ with zero binding across $9$--$17$ low-depreciation, high-persistence points ($\delta = 0.01$, $\rho_d \ge 0.8$). The spurious over-saving regime of Section~\ref{sec:tv_failure} thus re-emerges locally inside an otherwise accurate global surrogate and goes undetected by mean Euler residuals in $18$ of $69$ affected point-seed pairs (mean Euler error below $0.1\,\%$, although the 99.9th percentile exceeds $1\,\%$ in $53$). Enforcing complementary slackness by construction (Step~1) eliminates this failure mode: already under Adam, binding frequencies match the $22\,\%$ benchmarks at $20$--$23\,\%$ (and the $2$--$3\,\%$ benchmarks at $1$--$7\,\%$).

\begin{figure}[t!]\centering
\IncludeFigIfExists{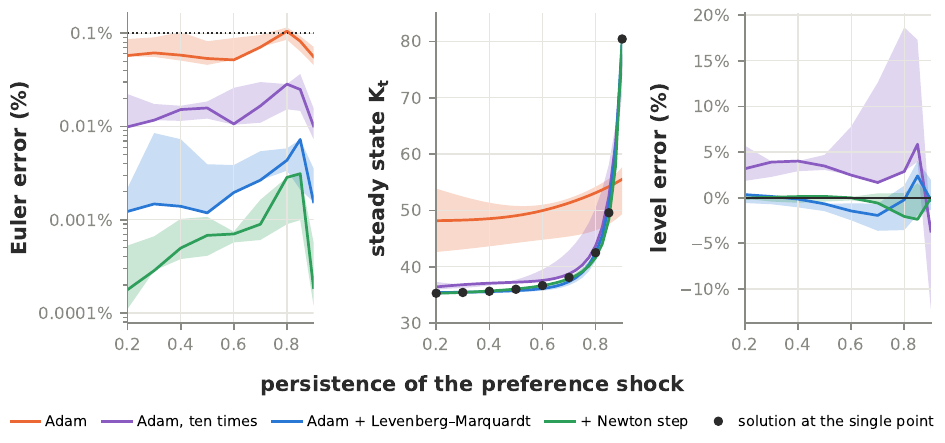}
\caption{Lazy learning along preference-shock persistence $\rho_d \in [0.2, 0.9]$ at $(\alpha, \delta, \tau, \rho_a) = (0.7, 0.01, 4, 0.9)$. The left panel plots the 10,000-period path-mean Euler error (the dotted line marks the $0.1\,\%$ threshold), the middle panel plots risky steady-state capital $K_{ss}$ against nine standalone single-point benchmark solutions (black dots, with mean Euler errors of $0.00003$--$0.00007\,\%$), and the right panel plots the percentage deviation of $K_{ss}$ from those single-point solutions (Step~1 Adam, spanning $-39$ to $+53\,\%$, is omitted to preserve the vertical scale). Shaded bands report five-seed min--max ranges and solid curves trace seed~0 for Step~1 (Adam, orange), Step~1 with ten times the Adam budget (purple), Step~2 (Adam and Levenberg--Marquardt, blue), and Step~3 (after one policy-space Newton step, green).}\label{fig:lazy_line_np}
\end{figure}

\paragraph{Lazy learning.} Under first-order training, the surrogate also remains overly flat along parameters over which the equilibrium varies steeply. Figure~\ref{fig:lazy_line_np} traces $\rho_d \in [0.2, 0.9]$ holding $(\alpha, \delta, \tau, \rho_a) = (0.7, 0.01, 4, 0.9)$ fixed against nine single-point benchmarks (mean Euler errors $0.00003$--$0.00007\,\%$). Benchmark $K_{ss}$ stays nearly flat through $\rho_d = 0.6$ ($35.3$ to $36.7$) before more than doubling to $80.4$ at $\rho_d = 0.9$ (middle panel, dots). After Adam (Step~1, orange), the surrogate overpredicts $K_{ss}$ by $21$--$53\,\%$ at $\rho_d = 0.2$ ($42.6$--$53.9$) and underpredicts it by $28$--$39\,\%$ at $\rho_d = 0.9$ ($49.3$--$57.7$), capturing only $8$--$30\,\%$ of the benchmark log change while keeping mean Euler errors at $0.046$--$0.115\,\%$ (below $0.1\,\%$ at both endpoints across all five seeds; left panel). Across all $16$ vertex pairs differing solely in $\rho_d$ (where benchmark $K_{ss}$ rises by $1.2$--$128\,\%$, median $17\,\%$), Step~1 captures only $52$--$73\,\%$ of the median log change, whereas for $\alpha$ and $\delta$ (which shift $K_{ss}$ by factors of $3.5$--$11$) it captures $97$--$102\,\%$.\footnote{Varying $\tau$ and $\rho_a$ changes $K_{ss}$ by only $0.5\,\%$ and $0.01\,\%$ at the median vertex pair.} As in Section~\ref{sec:level}, cross-seed dispersion flags inaccuracy here without a reference ($K_{ss}$ varies by up to $26\,\%$ across seeds at $\rho_d = 0.2$). Tenfold Adam training (purple) recovers $82$--$92\,\%$ of the $\log K_{ss}$ change along the line in Figure~\ref{fig:lazy_line_np} but still leaves level errors up to $19\,\%$.

\paragraph{Refinement and perturbation baselines.} Higher equation precision fixes all three problems together. Under Step~2 (Levenberg--Marquardt), median Euler errors drop to $0.0023$--$0.0032\,\%$ and median $K_{ss}$ errors to $0.07$--$0.11\,\%$ ($2.6$--$7.0\,\%$ at the worst point, with $3$--$10$ points exceeding $1\,\%$; Tables~\ref{tab:ladder_np} and~\ref{tab:ladder_np_full}). One policy-space Newton step (Step~3) lowers median Euler errors further to $0.0003$--$0.0007\,\%$ and median $K_{ss}$ errors to $0.009$--$0.022\,\%$. The worst-point error across $\Theta$ drops to $0.6$--$2.1\,\%$, with at most one of the $121$ points above $1\,\%$. At the Section~\ref{sec:kkt} binding vertex, Steps~2 and~3 bind in $22.6$--$23.0\,\%$ of periods (benchmark: $22.8\,\%$). Along the steep $\rho_d$ slice in Figure~\ref{fig:lazy_line_np}, Step~2 captures $99$--$103\,\%$ of the benchmark $\log K_{ss}$ change, and Step~3 reduces endpoint level errors below $0.2\,\%$ (leaving at most $-2.4$ to $+1.6\,\%$ around the sharpest curvature near $\rho_d = 0.85$).

When a fast analytical approximation is available, residual learning around Dynare's unconstrained first- or second-order perturbation rules (lower block of Table~\ref{tab:ladder_np}) reaches median Euler errors of $0.0008$--$0.0014\,\%$ and $0.0002$--$0.0014\,\%$ using Levenberg--Marquardt alone without an initial Adam phase (Appendix~\ref{app:recipe} compares runtimes), although boundary kinks and nonlinearities leave worst-point $K_{ss}$ errors of $0.9$--$3.4\,\%$ (up to $9$ points above $1\,\%$). Adding the Newton step gives the highest accuracy in Table~\ref{tab:ladder_np} ($0.00004$--$0.0002\,\%$ median Euler error and $0.002$--$0.006\,\%$ median $K_{ss}$ error). To preserve a prior-free baseline, we use the standalone surrogates of Steps~1--3 below.

\subsection{Estimation Bias, Spurious Robustness, and Verification}\label{sec:surrogate_estimation}

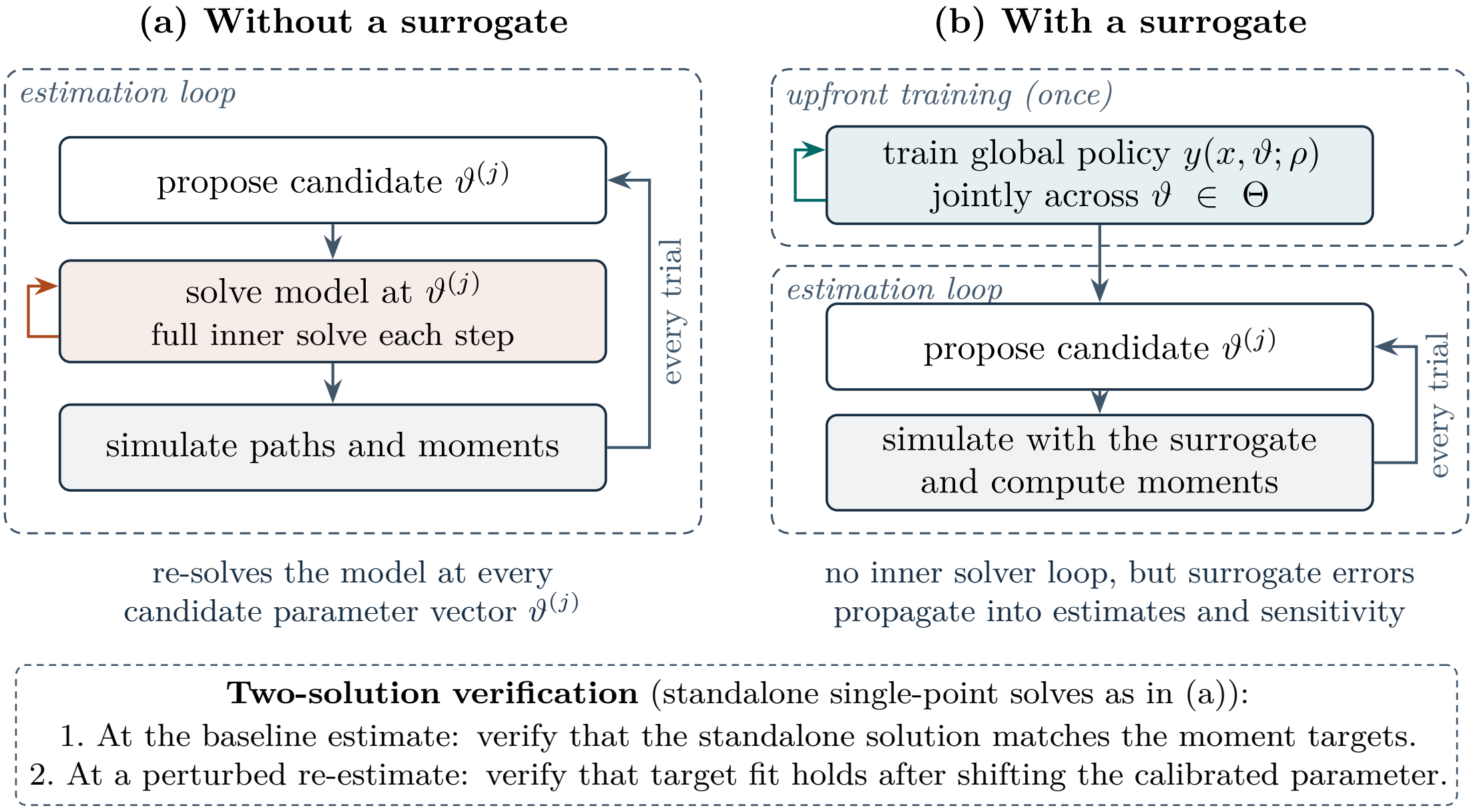
\begin{figure}[t!]\centering
\begin{tikzpicture}[
  font=\small,
  box/.style={draw=figink, rounded corners=3pt, line width=0.7pt, fill=#1,
              text width=5.2cm, minimum height=0.85cm, align=center, inner sep=3pt},
  frame/.style={draw=figslate, rounded corners=5pt, line width=0.6pt, dash pattern=on 3pt off 2pt},
  flab/.style={font=\footnotesize\itshape, text=figslate, inner sep=2pt},
  arr/.style={-{Stealth[length=2.4mm]}, line width=0.8pt, draw=figslate},
  loop/.style={-{Stealth[length=2.4mm]}, line width=0.8pt, draw=#1},
  times/.style={font=\footnotesize, text=figslate, inner sep=2pt},
  cost/.style={font=\footnotesize, text=figink, align=center}
]
  \node[font=\small\bfseries] at (3.45,0.6) {(a) Without a surrogate};
  \draw[frame] (0,0.15) rectangle (6.9,-4.45);
  \node[flab, anchor=north west] at (0.05,0.12) {estimation loop};
  \node[box=white]      (a1) at (3.25,-0.95) {propose candidate $\vartheta^{(j)}$};
  \node[box=figclay!10] (a2) at (3.25,-2.25) {solve model at $\vartheta^{(j)}$\\{\footnotesize full inner solve each step}};
  \node[box=figink!6]   (a3) at (3.25,-3.6)  {simulate paths and moments};
  \draw[arr] (a1) -- (a2);
  \draw[arr] (a2) -- (a3);
  \draw[loop=figclay] ([yshift=-2.5mm]a2.west) -- ++(-0.3,0) |- ([yshift=2.5mm]a2.west);
  \draw[loop=figslate] (a3.east) -- ++(0.42,0) |- (a1.east);
  \node[times, rotate=90] at (6.62,-2.25) {every trial};
  \node[cost] at (3.45,-5.05) {re-solves the model at every\\ candidate parameter vector $\vartheta^{(j)}$};

  \begin{scope}[xshift=7.6cm]
    \node[font=\small\bfseries] at (3.45,0.6) {(b) With a surrogate};
    \draw[frame] (0,0.15) rectangle (6.9,-1.6);
    \node[flab, anchor=north west] at (0.05,0.12) {upfront training (once)};
    \node[box=figsea!10] (b1) at (3.25,-0.9) {train global policy $y(x,\vartheta;\rho)$\\ jointly across $\vartheta\in\Theta$};
    \draw[loop=figsea] ([yshift=-2.5mm]b1.west) -- ++(-0.3,0) |- ([yshift=2.5mm]b1.west);
    \draw[frame] (0,-1.8) rectangle (6.9,-4.45);
    \node[flab, anchor=north west] at (0.05,-1.83) {estimation loop};
    \node[box=white]    (b2) at (3.25,-2.6) {propose candidate $\vartheta^{(j)}$};
    \node[box=figink!6] (b3) at (3.25,-3.75) {simulate with the surrogate\\ and compute moments};
    \draw[arr] (b1.south) -- (b2.north);
    \draw[arr] (b2) -- (b3);
    \draw[loop=figslate] (b3.east) -- ++(0.42,0) |- (b2.east);
    \node[times, rotate=90] at (6.62,-3.18) {every trial};
    \node[cost] at (3.45,-5.05) {no inner solver loop, but surrogate errors\\ propagate into estimates and sensitivity};
  \end{scope}
  \node[draw=figslate, rounded corners=3pt, line width=0.5pt, dash pattern=on 2pt off 1.5pt, fill=white,
        text width=14.0cm, align=center, inner sep=4pt, font=\footnotesize] (chk) at (7.25,-6.45)
    {\textbf{Two-solution verification} (standalone single-point solves as in (a)):\\[1pt]
     1.~At the baseline estimate: verify that the standalone solution matches the moment targets.\\
     2.~At a perturbed re-estimate: verify that target fit holds after shifting the calibrated parameter.};
\end{tikzpicture}
\caption{Structural estimation without and with a parametric surrogate. In panel~(a), every candidate parameter vector $\vartheta^{(j)}$ requires solving the model anew inside the estimation loop. In panel~(b), one network is trained upfront across $\Theta$ and estimation evaluates only the surrogate, so any surrogate error carries into parameter estimates and sensitivity measures; two standalone single-point solves as in panel~(a) verify both baseline moment fit and parameter responses.}\label{fig:surrogate_loops}
\end{figure}

Figure~\ref{fig:surrogate_loops} contrasts structural estimation without and with a parametric surrogate. Without a surrogate, the model must be re-solved at every candidate parameter vector $\vartheta^{(j)}$ visited by the optimizer. With a surrogate, training occurs once upfront and the estimator evaluates only the trained network, so any level bias or attenuated parameter derivative in the surrogate enters every moment evaluation and propagates into the parameter estimate and its measured sensitivity.

\paragraph{Simulated method of moments setup.} We estimate the capital share $\alpha$ and productivity persistence $\rho_a$ via the simulated method of moments (SMM) to match two synthetic targets, a mean consumption-to-output ratio $\E[C/Y] = 0.60$ and log-output volatility $\mathrm{sd}(\log Y) = 1.8\,\%$, while holding $(\delta, \tau, \rho_d) = (0.025, 4, 0.85)$ fixed.\footnote{Targets are synthetic rather than estimated from empirical data, and $\E_s[C/Y]$ and $\mathrm{sd}_s(\log Y)$ denote sample moments evaluated over a common 50,000-period shock sequence (after a 2,000-period burn-in) so that discrepancies across policies reflect numerical approximation error rather than sampling variation.} For any candidate policy $s$ (a trained surrogate or a benchmark model solution), define the relative moment-gap vector
\begin{equation}
g_s(\alpha, \rho_a;\, \rho_d) = \left( \frac{\E_s[C/Y]}{0.60} - 1,\ \ \frac{\mathrm{sd}_s(\log Y)}{0.018} - 1 \right).
\label{eq:smm_gap}
\end{equation}
At the baseline calibration $\rho_{d,0} = 0.85$, the point estimate solves $g_s(\alpha, \rho_a;\, 0.85) = 0$ across the stored surrogates of Steps~1--3 (five seeds each, without retraining).\footnote{Table~\ref{tab:smm_np} locates the minimizer of $\|g_s\|_2^2$ on a fine $(\alpha, \rho_a)$ grid; in the sensitivity analysis below we solve $g_s = 0$ via single-precision Newton iteration to $\|g_s\| < 10^{-5}$. The two root-finding procedures agree to within $0.0014$ in $\rho_a$ across all $15$ surrogates, accounting for fourth-decimal differences such as $0.734$ in Table~\ref{tab:smm_np} versus $0.733$ in Tables~\ref{tab:robust_np}--\ref{tab:two_solutions}.}

\begin{figure}[ht]\centering
\IncludeFigIfExists{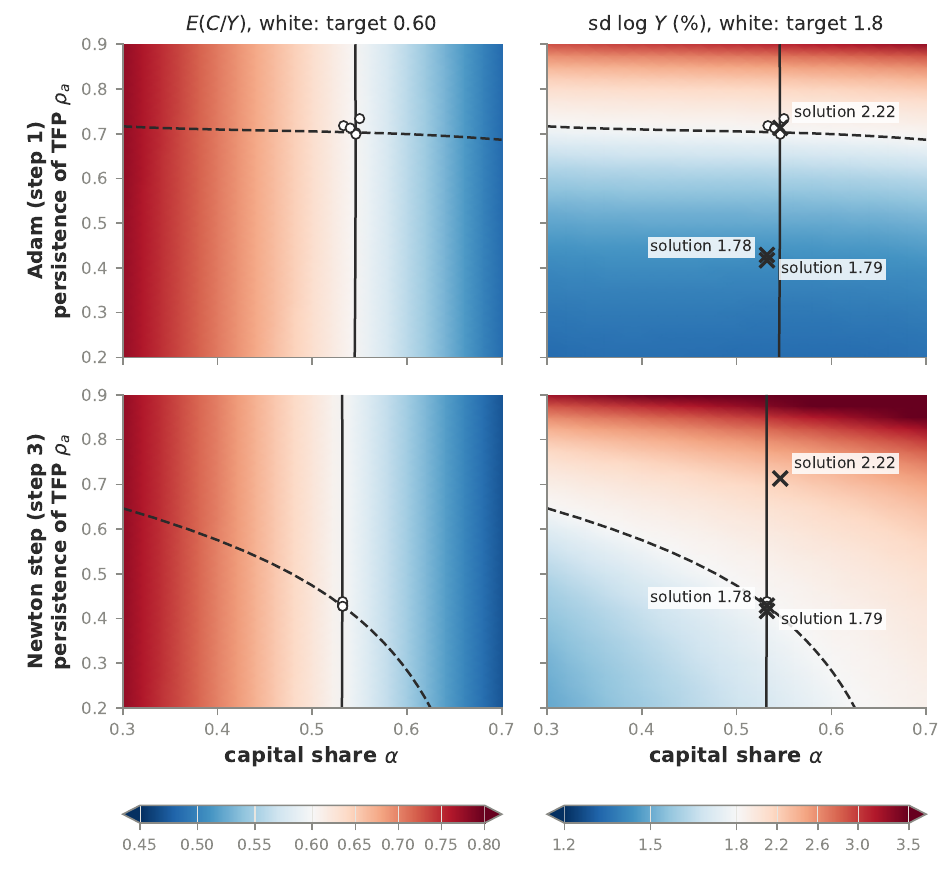}
\caption{Simulated moments of the surrogate (seed~0) across $(\alpha, \rho_a)$ at $(\delta, \tau, \rho_d) = (0.025, 4, 0.85)$ for Step~1 (Adam, top row) and Step~3 (after the policy-space Newton step, bottom row). Background shading shows the simulated consumption-to-output ratio $\E[C/Y]$ (left column) and log-output volatility $\mathrm{sd}(\log Y)$ in percent (right column), centered in white at the target values. Solid contours trace $\E[C/Y] = 0.60$ and dashed contours trace $\mathrm{sd}(\log Y) = 1.8\,\%$. Open circles mark the five seed estimates of the corresponding step, while crosses in the right panels mark the cross-seed median estimates of Steps~1--3, annotated with the benchmark solution's $\mathrm{sd}(\log Y)$ in percent at each point.}\label{fig:smm_np}
\end{figure}

\paragraph{Biased point estimates.} Table~\ref{tab:smm_np} and Figure~\ref{fig:smm_np} show that standard internal diagnostics fail to flag a large estimation bias under Step~1 (Adam). Each of the five Adam seeds matches both targets on its own simulated moments, and all five seeds cluster tightly at $\hat\rho_a \in [0.70, 0.73]$ (a narrower cross-seed spread than Step~2's $[0.40, 0.44]$); evaluated at Step~1's cross-seed median estimate $(0.546, 0.713)$, the five surrogates have mean path Euler errors of $0.02$--$0.05\,\%$ and predict $\E[C/Y] \in [0.591, 0.603]$ and $\mathrm{sd}(\log Y) \in [1.74, 1.83]\,\%$. Yet the benchmark estimate on this shock sequence is $\rho_a^* = 0.439$ (Steps~2 and~3 recover $0.40$--$0.44$ and $0.43$--$0.44$): Adam implies that roughly half of a productivity shock ($\rho_a^2 \approx 0.50$), rather than one-fifth ($\approx 0.19$), persists after two periods. Solving the model accurately at Adam's median estimate $(0.546, 0.713)$ reveals a benchmark volatility of $\mathrm{sd}(\log Y) = 2.22\,\%$ against the $1.80\,\%$ target, compared with $1.78\,\%$ and $1.79\,\%$ at the Step~2 and Step~3 median estimates (Table~\ref{tab:smm_np}). Because lazy learning along $\rho_d$ dampens preference-driven capital fluctuations near $\rho_d = 0.85$, the Adam surrogate underpredicts output volatility, and SMM compensates by choosing overly persistent productivity shocks.

\begin{table}[ht]\centering\small
\setlength{\tabcolsep}{4pt}
\resizebox{\textwidth}{!}{%
\begin{tabular}{llcccccc}\toprule
 & & \multicolumn{2}{c}{Estimate} & Euler error & \multicolumn{2}{c}{$E(C/Y)$} & $\mathrm{sd}(\log Y)$ (\%) \\
 & Step & $\alpha$ & $\rho_a$ & at the estimate (\%) & surrogate & solution & surrogate \quad solution \\ \midrule
1 & Adam & 0.533--0.550 & 0.699--0.734 & 0.02--0.05 & 0.591--0.603 & 0.589 & 1.74--1.83 \quad \textbf{2.22} \\
2 & + Levenberg--Marquardt & 0.531--0.533 & 0.396--0.443 & 0.0008--0.0028 & 0.599--0.601 & 0.600 & 1.78--1.81 \quad 1.78 \\
3 & + Newton step & 0.532 & 0.427--0.438 & 0.0003--0.0007 & 0.600 & 0.600 & 1.79--1.80 \quad 1.79 \\
\midrule
 & Target & & & & \multicolumn{2}{c}{0.60} & 1.8 \\
\bottomrule
\end{tabular}
}
\caption{Simulated method of moments estimates across surrogate refinement steps. \emph{Estimate} reports $(\alpha, \rho_a)$ matching $\E[C/Y] = 0.60$ and $\mathrm{sd}(\log Y) = 1.8\,\%$ at fixed $(\delta, \tau, \rho_d) = (0.025, 4, 0.85)$ over $\alpha \in [0.3, 0.7]$ and $\rho_a \in [0.2, 0.9]$ (five-seed min--max ranges). Remaining columns evaluate the five surrogates and a standalone single-point benchmark solution (mean Euler error $0.0001\,\%$) at each step's cross-seed median estimate: $(0.546, 0.713)$ for Step~1, $(0.532, 0.417)$ for Step~2, and $(0.532, 0.429)$ for Step~3, simulated over 50,000 common shock periods.}
\label{tab:smm_np}
\end{table}

\paragraph{Sensitivity to a calibrated parameter.} Structural estimation typically holds a subset of parameters fixed by calibration, raising the question of how sensitive the resulting estimates are to subjective baseline inputs such as $\rho_{d,0} = 0.85$, a central requirement for credible quantitative modeling under parameter ambiguity and misspecification \citep{hansen2022Central}. Following \citet{hansen2008Robustness}, we bound perturbations around $\rho_{d,0} = 0.85$ in unit-free statistical terms by admitting all AR(1) preference-shock processes \eqref{eq:proc_d} whose relative-entropy rate (per-period Kullback--Leibler divergence evaluated under the candidate stationary law) with respect to the baseline process does not exceed $h$:\footnote{Appendix~\ref{app:robust} derives \eqref{eq:kl_budget}; $\sqrt{2h}$ equals the root-mean-square shift in the conditional mean of $\ln d_{t+1}$ in units of $\sigma_d$ ($1\,\%$ at $h = 5 \times 10^{-5}$). This perturbation is small by empirical standards (roughly one-seventh of the $0.037$ asymptotic standard error from $200$ quarterly observations of $\ln d_t$) and keeps the benchmark sensitivity locus inside the surrogate domain ($\rho_a \ge 0.2$).}
\begin{equation}
D(\rho_d \,\|\, 0.85) = \frac{(\rho_d - 0.85)^2}{2\,(1 - \rho_d^2)} \le h . \label{eq:kl_budget}
\end{equation}
Here relative entropy serves strictly as an external statistical discrepancy bound on the researcher's calibration of $\rho_d$, while the planner inside the economy retains rational expectations at each candidate value. At $h = 5 \times 10^{-5}$, the admitted interval is $\rho_d \in [0.8446, 0.8552]$. Re-solving $g_s(\alpha, \rho_a;\, \rho_d) = 0$ across all admitted values traces out an identified locus $\rho_a^s(\rho_d)$ whose sensitivity range and width are
\begin{equation}
I_s(h) = \bigl\{ \rho_a^s(\rho_d) : D(\rho_d \,\|\, 0.85) \le h \bigr\}, \qquad W_s(h) = \max I_s(h) - \min I_s(h) .
\label{eq:smm_range}
\end{equation}
The set $I_s(h)$ collects deterministic moment-matching roots across alternative calibrations of $\rho_d$ rather than forming a statistical confidence interval. Tracing the benchmark width $W_*(h)$ requires thousands of standalone model evaluations; because our test economy has $n_x = 3$ states and investment irreversibility rarely binds at $(\delta, \tau) = (0.025, 4)$, tensor-product projection is fast here, so we compute the benchmark locus using a degree-5 Chebyshev polynomial projection solved by Newton's method (mean Euler error below $6 \times 10^{-9}\,\%$, validated against standalone single-point neural-network solutions in Appendix~\ref{app:robust}).

\begin{figure}[t!]\centering
\IncludeFigIfExists{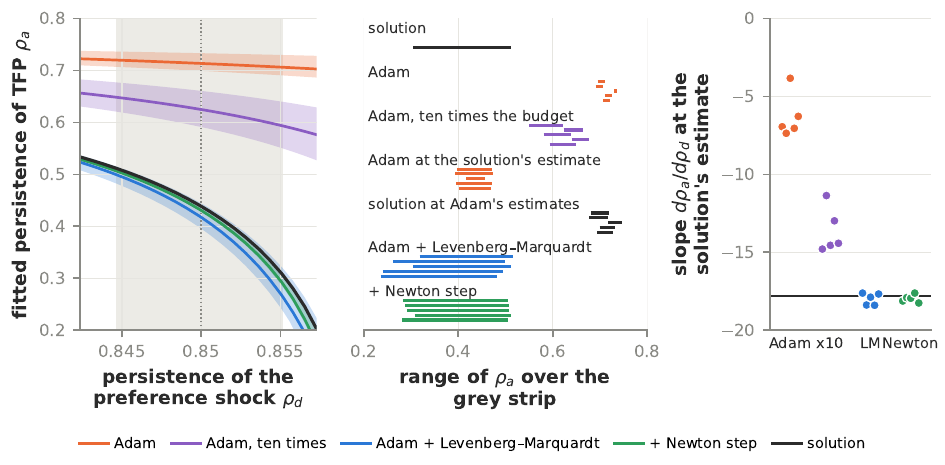}
\caption{Sensitivity of estimated productivity persistence $\hat\rho_a$ to calibrated preference persistence $\rho_d$. The left panel plots the exact-fit locus $\rho_a^s(\rho_d)$ across $\rho_d$, where the gray strip marks the relative-entropy interval $[0.8446, 0.8552]$ around $\rho_{d,0} = 0.85$ (dotted vertical line), shaded bands show five-seed min--max ranges truncated at the domain bound $\rho_a = 0.2$, and solid curves trace the median-estimate seed of each specification. The middle panel plots the resulting sensitivity range $I_s(h)$ of $\hat\rho_a$ over the gray strip for each seed alongside the recentered counterfactuals of Table~\ref{tab:robust_np}. The right panel plots the local sensitivity slope $S = d\rho_a / d\rho_d$ in \eqref{eq:smm_slope} evaluated at the benchmark estimate. Curves and markers denote Step~1 (Adam, orange), Step~1 with ten times the Adam budget (purple), Step~2 (Adam and Levenberg--Marquardt, blue), Step~3 (after one policy-space Newton step, green), and the Chebyshev polynomial benchmark (black).}\label{fig:robust_np}
\end{figure}

\paragraph{Spurious robustness.} Even across this narrow $\pm 0.005$ perturbation in $\rho_d$, the benchmark estimate varies sharply: $\rho_a^*$ shifts from $0.512$ at $\rho_d = 0.8446$ to $0.305$ at $\rho_d = 0.8552$, spanning $W_* = 0.207$ while $\alpha^*$ remains within $[0.530, 0.534]$ (Table~\ref{tab:robust_np}; Figure~\ref{fig:robust_np}, left panel). Because $\mathrm{sd}(\log Y)$ responds $18$ times more strongly to $\rho_d$ than to $\rho_a$ near the benchmark estimate $(0.532, 0.439)$ once $\alpha$ adjusts to hold $\E[C/Y]$ on target, a slight shift in preference persistence requires a large offsetting shift in productivity persistence.

Under Step~1 (Adam), however, the reported width drops to $0.007$--$0.017$ across seeds ($3$--$8\,\%$ of $W_*$). That compression hides rather than exposes the effect of the calibrated input \citep{hansen2022Central} and makes $\hat\rho_a$ look insensitive to $\rho_d$. Lazy learning along $\rho_d$ narrows the reported sensitivity range through two channels. We separate them by adding a constant vector to simulated moments, which moves a policy's baseline fit without changing its moment derivatives (Table~\ref{tab:robust_np}; Figure~\ref{fig:robust_np}, middle panel):
\begin{enumerate}\setlength{\itemsep}{0pt}
\item[(a)] \emph{Displaced evaluation point.} Recentering the benchmark solution to fit at Adam's inflated estimates ($\hat\rho_a \in [0.70, 0.73]$), where $\mathrm{sd}(\log Y)$ is four to five times more responsive to $\rho_a$, already shrinks the benchmark width to $0.028$--$0.038$ ($14$--$19\,\%$ of $W_*$).
\item[(b)] \emph{Attenuated moment derivative.} Recentering the Adam surrogate to fit at the benchmark estimate $(0.532, 0.439)$ gives a width of only $0.041$--$0.079$ ($20$--$38\,\%$ of $W_*$): there, Adam reproduces $98$--$107\,\%$ of the benchmark $\alpha$-adjusted volatility response to $\rho_a$ but only $23$--$41\,\%$ of the response to the calibrated parameter $\rho_d$ (Table~\ref{tab:robust_np}).
\end{enumerate}
The same two channels shape local derivative-based sensitivity measures. For estimated parameters $\theta = (\alpha, \rho_a)^\top$ with moment Jacobian $G_\theta = \partial g / \partial \theta^\top$, \citet{andrews2017Measuring} define the local sensitivity of $\hat\theta$ to estimation moments, which reduces under exact just-identified moment matching to $\Lambda = -G_\theta^{-1}$. Mapping moment shifts $G_{\rho_d} = \partial g / \partial \rho_d$ induced by a calibrated parameter through $\Lambda$ gives the local calibrated-parameter sensitivity matrix $\Lambda G_{\rho_d}$ of \citet{jorgensen2023Sensitivity}, whose $\rho_a$ row simplifies after eliminating $\alpha$ to the implicit-function slope $S = d\rho_a / d\rho_d = -B_{\rho_d} / B_{\rho_a}$ in \eqref{eq:smm_slope} (Appendix~\ref{app:robust}). Displaced evaluation shrinks $|\Lambda|$ (via larger $B_{\rho_a}$ near $\hat\rho_a \approx 0.7$), while lazy learning dampens $G_{\rho_d}$ (via smaller $B_{\rho_d}$): $S = -17.8$ in the benchmark solution, compared with $-7.4$ to $-3.8$ for Adam at the benchmark estimate (Figure~\ref{fig:robust_np}, right panel) and $-1.6$ to $-0.6$ at Adam's own displaced estimates. Tenfold Adam training still estimates $\hat\rho_a \in [0.59, 0.66]$ and recovers only $18$--$34\,\%$ of $W_*$. By contrast, Steps~2 and~3 match $100$--$104\,\%$ and $100$--$102\,\%$ of the benchmark $\rho_d$ response and recover $95$--$123\,\%$ and $99$--$108\,\%$ of $W_*$ ($97$--$104\,\%$ and $99$--$103\,\%$ when recentered at the benchmark estimate, with remaining cross-seed differences reflecting curvature of $\rho_a^*(\rho_d)$ across point estimates). These results hold at half and twice the entropy budget $h$ and across independent 50,000- and 500,000-period shock sequences (Appendix~\ref{app:robust}, Tables~\ref{tab:robust_budgets}--\ref{tab:robust_paths}).

\begin{table}[t!]\centering\small
\setlength{\tabcolsep}{4pt}
\resizebox{\textwidth}{!}{%
\begin{tabular}{@{}llccccc@{}}\toprule
 & & Estimate & \multicolumn{2}{c}{Width of the range of $\rho_a$ (\% of $W_*$)} & \multicolumn{2}{c}{Response (\%)} \\
 \cmidrule(lr){4-5}\cmidrule(l){6-7}
 & Policy & of $\rho_a$ & own fits & fit moved & to $\rho_a$ & to $\rho_d$ \\ \midrule
 & Solution & 0.439 & 0.207 & & 100 & 100 \\
1 & Adam & 0.699--0.733 & 0.007--0.017\ (3--8) & 0.041--0.079\ (20--38) & 98--107 & \textbf{23--41} \\
 & Adam, ten times the budget & 0.591--0.661 & 0.038--0.071\ (18--34) & 0.126--0.167\ (61--81) & 96--107 & \textbf{68--83} \\
2 & + Levenberg--Marquardt & 0.396--0.444 & 0.197--0.254\ (95--123) & 0.201--0.216\ (97--104) & 99--105 & 100--104 \\
3 & + Newton step & 0.429--0.439 & 0.204--0.224\ (99--108) & 0.204--0.212\ (99--103) & 98--101 & 100--102 \\
\midrule
 & Solution, fit moved & 0.699--0.733 & & 0.028--0.038\ (14--19) & & \\
\bottomrule
\end{tabular}
}
\caption{Sensitivity range of $\hat\rho_a$ over $\rho_d \in [0.8446, 0.8552]$ ($h = 5 \times 10^{-5}$ in \eqref{eq:kl_budget}), matching both targets of Table~\ref{tab:smm_np} at every $\rho_d$. \emph{Width of the range of $\rho_a$} denotes $W_s(h)$ in \eqref{eq:smm_range} (with percentage of $W_* = 0.207$ in parentheses) at each policy's baseline fit (\emph{own fits}) and after adding a constant vector to simulated moments to move the baseline fit while preserving all derivatives (\emph{fit moved}): surrogate rows recenter to the benchmark estimate $(0.532, 0.439)$, and \emph{Solution, fit moved} recenters the benchmark solution to each of the five Step~1 Adam estimates. \emph{Response} reports the $\alpha$-adjusted derivative of relative output volatility $g_2$ in \eqref{eq:smm_slope} at $(0.532, 0.439)$ as a percentage of the benchmark response ($0.374$ for $\rho_a$; $6.66$ for $\rho_d$). Surrogate entries report five-seed min--max ranges over 50,000 common shock periods.}
\label{tab:robust_np}
\end{table}

\paragraph{Checking estimation and sensitivity with two standalone solutions.} Tracing $W_*$ across thousands of parameter points is feasible only in a low-dimensional test economy, whereas in high-dimensional applications a researcher can afford only a handful of standalone single-point solves. As summarized in Figure~\ref{fig:surrogate_loops}, two standalone solutions suffice to check both estimation fit and parameter sensitivity (Table~\ref{tab:two_solutions}):
\begin{enumerate}\setlength{\itemsep}{0pt}
\item \emph{Baseline solve at $(\hat\alpha, \hat\rho_a, \rho_{d,0})$.} Checks whether an accurate standalone solution of the model, rather than only the surrogate, matches the moment targets at the reported estimate. Step~1 Adam and $10\times$ Adam fail this check: benchmark output volatility at their estimates is $2.18$--$2.29\,\%$ and $1.94$--$2.07\,\%$ against the $1.80\,\%$ target, whereas Steps~2 and~3 match both targets ($1.77$--$1.80\,\%$ and $|\E[C/Y] - 0.60| \le 0.001$).
\item \emph{Perturbed solve at $(\hat\alpha(\rho_{d,+}), \hat\rho_a(\rho_{d,+}), \rho_{d,+})$.} Solving the model a second time at a perturbed re-estimate (here $\rho_{d,+} = 0.8552$) checks parameter derivatives. Whenever a surrogate is accurate, or empirically recentered, at $\rho_{d,0}$ (Table~\ref{tab:robust_np}) yet understates derivatives with respect to $\rho_d$, the first solve passes while target discrepancies at the second solve expose the missing response (quantified across both interval endpoints in Appendix~\ref{app:robust}, Table~\ref{tab:two_solutions_ends}).
\end{enumerate}
Passing both standalone checks confirms that Steps~2 and~3 isolate genuine structural sensitivity ($\hat\rho_a$ declining from $0.40$--$0.44$ to $0.24$--$0.32$ in Step~2 and from $0.43$--$0.44$ to $0.28$--$0.31$ in Step~3, closely tracking $0.439 \to 0.305$ in the benchmark solution) rather than numerical approximation error.

\begin{table}[ht]\centering\small
\setlength{\tabcolsep}{4pt}
\resizebox{\textwidth}{!}{%
\begin{tabular}{@{}llcccccc@{}}\toprule
 & & \multicolumn{3}{c}{At the estimate ($\rho_d = 0.85$)} & \multicolumn{3}{c}{At the re-estimate ($\rho_d = 0.8552$)} \\
 \cmidrule(lr){3-5}\cmidrule(l){6-8}
 & Step & $\rho_a$ & $E(C/Y)$ & $\mathrm{sd}(\log Y)$ (\%) & $\rho_a$ & $E(C/Y)$ & $\mathrm{sd}(\log Y)$ (\%) \\ \midrule
1 & Adam & 0.699--0.733 & 0.587--0.599 & 2.18--2.29 & 0.691--0.730 & 0.585--0.598 & 2.21--2.34 \\
 & Adam, ten times the budget & 0.591--0.661 & 0.597--0.604 & 1.94--2.07 & 0.550--0.640 & 0.597--0.604 & 1.95--2.09 \\
2 & + Levenberg--Marquardt & 0.396--0.444 & 0.599--0.601 & 1.77--1.80 & 0.236--0.318 & 0.600--0.601 & 1.78--1.80 \\
3 & + Newton step & 0.429--0.439 & 0.600 & 1.79--1.80 & 0.282--0.308 & 0.600 & 1.79--1.80 \\
\midrule
 & Target & & 0.60 & 1.8 & & 0.60 & 1.8 \\
\bottomrule
\end{tabular}
}
\caption{Two-solution check for surrogate estimation and sensitivity. Standalone model solutions are evaluated \emph{At the estimate} ($\rho_d = 0.85$) and \emph{At the re-estimate} ($\rho_d = 0.8552$), reporting each surrogate's $\hat\rho_a$ together with the benchmark solution's simulated $\E[C/Y]$ and $\mathrm{sd}(\log Y)$ on the common 50,000-period shock sequence (five-seed min--max ranges; polynomial benchmark, Appendix~\ref{app:robust}).}
\label{tab:two_solutions}
\end{table}
\FloatBarrier

\section{Conclusion}\label{sec:conclusion}\label{sec:open}

Unlike full Cartesian grids, which suffer from the curse of dimensionality, or sparse grids, which
remain confined to a pre-specified hypercube, unsupervised, simulation-based deep learning solvers
compute global solutions and fast parametric surrogates for dynamic stochastic models with many
state variables, strong nonlinearities, occasionally binding constraints, and irregular ergodic
sets. Turning these solvers into a dependable off-the-shelf tool, comparable to Dynare for local
perturbation analysis, requires systematic verification, validation, and uncertainty quantification
(VVUQ) when decision rules are defined only implicitly by equilibrium conditions and no reference
solution exists. In current practice, accuracy is judged almost solely by whether
consumption-equivalent Euler errors are small along paths simulated by the candidate policy itself.
We show that how small those errors must be depends on the economic question asked. Even in concave
dynamic problems where exact first-order conditions on the states reachable under simulation
guarantee optimality, an approximate decision rule with tiny Euler errors can settle in wasteful
allocations, miss binding constraints when penalty terms turn Lagrange-multiplier errors into
wedges, and shift log steady-state capital by up to relative risk aversion times its
discount-factor elasticity. No summary statistic of unsigned Euler errors can tighten that
first-order bound. When a single network solves a model across structural parameters, standard
gradient-based training also mutes comparative statics: structural estimates are biased, and their
measured sensitivity to calibrated parameters shrinks so much that numerical error looks like
robustness to model uncertainty.

The framework developed here resolves and checks these failures without grids, steady-state guesses,
or benchmark solutions. Building inequality constraints and complementary slackness directly into
the network architecture eliminates penalty parameters, Euler-equation wedges, and collapsed
Lagrange multipliers. Following initial gradient updates with Levenberg--Marquardt nonlinear least
squares on the network weights, or starting Levenberg--Marquardt around a perturbation solution,
lowers equilibrium residuals by one to two orders of magnitude. One Newton step on the equilibrium
conditions linearized around the trained decision rule then drives Euler errors at a fixed
calibration to single-precision machine accuracy and restores comparative statics across the
parameter space. Together, these elements provide simple post-training checks for VVUQ: a
one-period consumption increase tests for wasteful accumulation along a simulated path, the change
in steady-state capital from the Newton step estimates and bounds long-run level errors, and two
standalone model solutions, at the reported estimate and at a perturbed calibration, separate
numerical approximation error from model uncertainty. Routine second-order refinement and
reference-free verification move unsupervised deep learning solvers closer to a Dynare-like
workflow, opening complex dynamic models to reliable quantitative analysis, structural estimation,
and policy evaluation.

\newpage

\appendix

\section{Transversality and Equilibrium Selection: Proofs}\label{app:selection}

This appendix establishes the equilibrium-selection and dominance results of Section~\ref{sec:transversality} for the dynamic optimization problem \eqref{eq:gen_problem} under Assumption~\ref{ass:short}. Throughout, $k \in \mathbb{R}^n$ denotes the endogenous state vector, $z$ the exogenous Markov state, $x = (k, z)$ the joint state, and $\E$ the exact conditional expectation operator.

\begin{definition}[First-order conditions]\label{def:fo_policy}
For multipliers $\lambda \ge 0$, define the one-period Lagrangian $\mathscr{L}(k, k', z, \lambda) = F(k, k', z) + \lambda \cdot g(k, k', z)$. A policy
$k'(x)$ with multipliers $\lambda(x)$ satisfies the first-order conditions on a set of states $D$ if at every
$x = (k, z) \in D$, with $k' = k'(x)$, $\lambda = \lambda(x)$, and $x' = (k', z')$,
\begin{enumerate}
\item[(a)] $g(k, k', z) \ge 0$, $\lambda \ge 0$, and $\lambda \cdot g(k, k', z) = 0$;
\item[(b)] $q(x) = \beta\, \E_{z'|z}\big[d(z')\, m(x')\big]$, where
  $q(x) = -\partial_{k'} \mathscr{L}(k, k', z, \lambda)$ and
  $m(x) = \partial_k \mathscr{L}(k, k', z, \lambda)$ denote the shadow values of the endogenous state carried into the next period and at the start of the current period, respectively.
\end{enumerate}
\end{definition}
In the benchmark economy of Section~\ref{sec:planner}, $q = C^{-\tau} - \lambda$, $m = C^{-\tau}(\alpha A K^{\alpha-1} + 1 - \delta) - \lambda (1 - \delta)$, and
condition~(b) reduces to the Euler equation \eqref{eq:euler_rec}.

\paragraph{Regularity conditions.} (R1)~For each $z$, $F(\cdot, \cdot, z)$ and $g(\cdot, \cdot, z)$ are concave on a convex domain containing all feasible pairs $(k, k')$ (and hence $(k, k'(x))$ for every $x = (k, z) \in D$), and are differentiable at $(k, k'(x))$ for every $x = (k, z) \in D$. (R2)~From every initial state $x_0 \in D$, the candidate plan $(k_t)$ generated by $k'(\cdot)$ yields a finite objective value; every feasible competitor plan $(\hat k_t)$ from $x_0$ has a well-defined objective in $[-\infty, \infty)$, meaning that $\sum_{t=0}^{\infty} \E_0\big[\beta^t b_t \max\{F(\hat k_t, \hat k_{t+1}, z_t), 0\}\big] < \infty$; and $\E_0\big[\beta^t b_t\, |q_t \cdot \hat k_{t+1}|\big]$ and $\E_0\big[\beta^t b_t\, |m_t \cdot \hat k_t|\big]$ are finite for every $t \ge 0$, where $q_t = q(x_t)$ and $m_t = m(x_t)$. A feasible plan from $x_0$ is optimal if its objective value is finite and at least as large as that of every feasible plan from $x_0$.

\begin{theorem}[Selection]\label{thm:selection_general}
Let Assumption~\ref{ass:short}, (R1), and (R2) hold. Suppose a policy satisfies Definition~\ref{def:fo_policy} and $q(x) \ge 0$ on a
set $D$ that is invariant under its simulated trajectories. For any $x_0 \in D$, let $(k_t)$ denote the plan generated by the policy from $x_0$. If
\begin{equation}\label{eq:tvc}
  \lim_{T \to \infty} \E_0\big[\beta^T b_T\, q_T \cdot (k_{T+1} - \underline{k})\big] = 0 ,
\end{equation}
then $(k_t)$ is the unique optimal plan from $x_0$.
\end{theorem}
\begin{proof}
Let $(\hat k_t)$ be a feasible plan from the same initial state $x_0 = (k_0, z_0)$, and set $\Delta_t = \hat k_t - k_t$, so that $\Delta_0 = 0$.

\emph{Concavity.} By Assumption~\ref{ass:short}(A1) and (R1), $\mathscr{L}(\cdot, \cdot, z_t, \lambda_t)$ is concave on a convex domain containing $(k_t, k_{t+1})$ and $(\hat k_t, \hat k_{t+1})$ and is differentiable at $(k_t, k_{t+1})$ with partial derivatives $m_t$ and $-q_t$. Because the competitor plan is feasible and $\lambda_t \ge 0$, we have $\lambda_t \cdot g(\hat k_t, \hat k_{t+1}, z_t) \ge 0$, whereas $\lambda_t \cdot g(k_t, k_{t+1}, z_t) = 0$ by Definition~\ref{def:fo_policy}(a). Hence
\begin{equation}\label{eq:one_period}
  F(\hat k_t, \hat k_{t+1}, z_t) - F(k_t, k_{t+1}, z_t) \le m_t \cdot \Delta_t - q_t \cdot \Delta_{t+1}.
\end{equation}
\emph{Euler equation.} Because $\Delta_{t+1}$ and $b_t$ are measurable at date $t$ and $b_{t+1} = b_t\, d(z_{t+1})$, Definition~\ref{def:fo_policy}(b) and (R2) yield
$\E_0[\beta^t b_t\, q_t \cdot \Delta_{t+1}] = \E_0[\beta^{t+1} b_{t+1}\, m_{t+1} \cdot \Delta_{t+1}]$. Summing the discounted expectations of \eqref{eq:one_period} over $t = 0, \dots, T$, every $m_{t+1}$ term cancels against the preceding period's $q_t$ term, so
\[
  \sum_{t=0}^{T} \E_0\big[\beta^t b_t \big(F(\hat k_t, \hat k_{t+1}, z_t) - F(k_t, k_{t+1}, z_t)\big)\big]
  \le -\E_0\big[\beta^T b_T\, q_T \cdot \Delta_{T+1}\big]
  \le \E_0\big[\beta^T b_T\, q_T \cdot (k_{T+1} - \underline{k})\big] .
\]
The second inequality uses $q_T \ge 0$ and $\hat k_{T+1} \ge \underline{k}$ from Assumption~\ref{ass:short}(A3).

\emph{Transversality.} Letting $T \to \infty$, \eqref{eq:tvc} sends the right-hand side to zero, establishing that no feasible plan attains a higher objective value than $(k_t)$. If two distinct optimal plans existed from $x_0$, their midpoint average would be feasible by concavity of $g$ and would achieve a strictly higher objective value by concavity of $F$ in $(k_t, k_{t+1})$ and strict concavity of $F$ in $k_{t+1}$ at the first date at which the two plans differ. Hence $(k_t)$ is uniquely optimal.
\end{proof}

\begin{proof}[Proof of Proposition~\ref{prop:short}]
Because every successor of a reachable state is itself reachable, simulated trajectories starting from any $x \in D$ remain in $D$. By hypotheses~(ii) and~(iii), there exist constants $\kappa, \bar q < \infty$ such that $0 \le k - \underline{k} \le \kappa$ and $0 \le q \le \bar q$ componentwise on $D$. Consequently,
\[
  0 \le \E_0\big[\beta^T b_T\, q_T \cdot (k_{T+1} - \underline{k})\big] \le n\, \bar q\, \kappa\, \beta^T\, \E_0[b_T] ,
\]
which converges to zero as $T \to \infty$ by Assumption~\ref{ass:short}(A2). Thus \eqref{eq:tvc} holds and Theorem~\ref{thm:selection_general} implies unique optimality on $D$.
\end{proof}
When shocks follow an unbounded continuous distribution such as a normal law, the reachable domain $D$ is unbounded even when capital stays bounded along individual trajectories, so uniform bounds on $D$ are replaced directly by the expected transversality condition \eqref{eq:tvc} of Theorem~\ref{thm:selection_general}.

\begin{proposition}[Market economy]\label{prop:equilibrium}
Let every agent solve a problem of the form \eqref{eq:gen_problem} that satisfies Assumption~\ref{ass:short}, (R1), and
(R2), where $z_t$ contains the shocks together with the prices and aggregate states that the agent takes as given. Let $D$ denote the
set of joint states reachable from $x_0$ under the candidate allocation and pricing rules. Suppose that on $D$ every agent's first-order
conditions hold, every agent's endogenous state is bounded above and its shadow value is nonnegative and bounded above, markets clear, and
prices and aggregate states are consistent with individual choices. Then the candidate is a competitive equilibrium from $x_0$: every
agent's plan is optimal at the given prices, and markets clear in every period.
\end{proposition}
\begin{proof}
Simulated trajectories from $x_0$ remain in $D$, so each agent's visited states satisfy the hypotheses of
Proposition~\ref{prop:short} for that agent's optimization problem, so each agent's plan is optimal. Market clearing and aggregate consistency hold at
every visited state by assumption.
\end{proof}
Proposition~\ref{prop:equilibrium} guarantees individual optimality at the candidate price system and hence a competitive equilibrium, although it does not imply uniqueness of the equilibrium across alternative price processes.

\begin{proposition}[Dominating plan]\label{prop:better}
Let $(k_t)$ and $(\hat k_t)$ be feasible plans from $x_0$, the latter with a well-defined objective. If $F(\hat k_t, \hat
k_{t+1}, z_t) \ge F(k_t, k_{t+1}, z_t)$ in every period, with strict inequality in period $0$, then $(k_t)$ is not optimal.
\end{proposition}
\begin{proof}
If $(k_t)$ does not yield a finite objective value, it is not optimal by definition; if its objective value is finite, term-by-term dominance implies that $(\hat k_t)$ achieves a strictly higher objective value.
\end{proof}
In our benchmark economy $F$ is period utility of consumption, so Proposition~\ref{prop:better} applies from initial state $x_s$ to the perturbed plan \eqref{eq:one_period_plan} whenever $c > 0$ preserves nonnegativity of investment in all subsequent periods, without invoking concavity or the Euler equation.

\paragraph{Machine verification in Lean~4.} All abstract selection and dominating-plan proofs in this appendix are machine-verified in Lean~4 (project \texttt{ABCProofs}) under finite-support shock distributions with positive probabilities, where ``in every period'' holds across every node of the event tree. The same holds for their application to the economy of Section~\ref{sec:model}: a policy that satisfies its first-order conditions with bounded capital and consumption bounded away from zero generates the unique optimal plan, and any plan from which the perturbed plan \eqref{eq:one_period_plan} is feasible is suboptimal. Because the quadrature weights $\omega_q > 0$ in \eqref{eq:quadrature} sum to unity, this finite-support economy coincides with the discretized model whose residuals are minimized during training (Section~\ref{sec:three_objects}), while the analytical proofs above establish the general continuous-shock results.

\FloatBarrier
\section{Occasionally Binding Constraints: Extended Adam Training}\label{app:kkt_adam}

\begin{figure}[ht]\centering
\IncludeFigIfExists{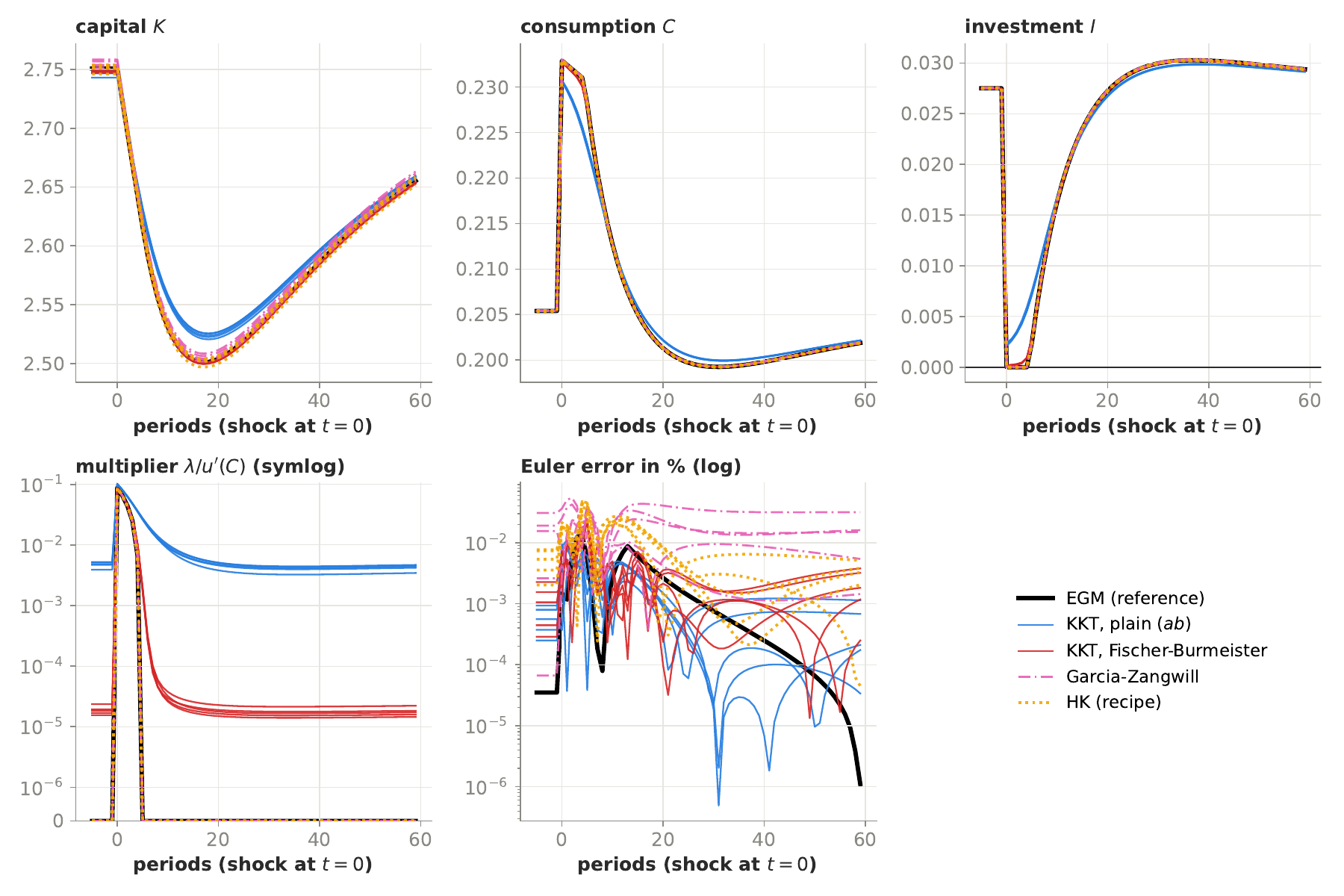}
\caption{Impulse responses after 800 episodes of Adam without Levenberg--Marquardt (second block of Table~\ref{tab:kkt_adam}), under the shock and plotting conventions of Figure~\ref{fig:irf_kkt_adam16}.}\label{fig:irf_kkt_adam72}
\end{figure}

This appendix evaluates the four constraint representations of Section~\ref{sec:kkt} under extended first-order optimization alone: $800$ episodes of Adam without Levenberg--Marquardt, executing at least as many gradient or Jacobian passes over simulated states as our two-stage schedule of $160$ Adam and $300$ Levenberg--Marquardt episodes (second block of Table~\ref{tab:kkt_adam} and Figure~\ref{fig:irf_kkt_adam72}).

Across all five seeds, the Fischer--Burmeister penalty specification approaches the benchmark allocation (consumption distance $0.067$--$0.075\,\%$ and risky steady-state capital $K_{ss}$ $0.07$--$0.14\,\%$ below the benchmark), yet visible constraint errors persist: $a = I/K'$ falls below $\varepsilon = 10^{-4}$ in only $12.7$--$15.2\,\%$ of simulated periods (benchmark: $21.7\,\%$), and complementary slackness is violated at $\varepsilon$ in $14.0$--$17.5\,\%$ of periods. Plain KKT retains large allocation distortions despite achieving the smallest mean Euler error among all four specifications ($0.0023$--$0.0036\,\%$), never reducing $a$ below $\varepsilon$ ($0.0\,\%$ zero-investment share), violating complementary slackness at $\varepsilon$ in every period, with a consumption distance of $0.65$--$0.69\,\%$. By contrast, both single-output architectures enforce complementary slackness by construction, matching the benchmark near-zero investment share ($21.7$--$21.8\,\%$) with an exact zero multiplier whenever investment is positive and achieving consumption distances of $0.015$--$0.111\,\%$.

\FloatBarrier
\section{Long-Run Stock Levels: Proofs and Policy-Space Newton Refinement}\label{app:level}

This appendix contains the proofs for Section~\ref{sec:level} (Appendix~\ref{app:level_proofs}), the recipe for the Newton step and the error band including what to check (Appendix~\ref{app:newton}), and tail Euler-error results (Appendix~\ref{app:newton_precision}). A reader who only wants to apply the method can go directly to Appendix~\ref{app:newton}.

\subsection{Proofs}\label{app:level_proofs}

\paragraph{Notation.} A policy of the HK form \eqref{eq:wish} is parameterized by $g = \log\tilde C$. Its desired-consumption Euler residual is
\begin{equation}\label{eq:wish_error}
  \mathcal S(g)(x) = \frac{T_\beta(x)^{-1/\tau}}{\tilde C(x)} - 1, \qquad
  T_\beta(x) = \beta \sum_{q=1}^{Q} \omega_q\, d'_q \Big[C(x'_q)^{-\tau}\big(\alpha A'_q K'(x)^{\alpha-1} + 1 - \delta\big)
  - \lambda(x'_q)(1-\delta)\Big],
\end{equation}
with $C$, $\lambda$, and $K'$ determined by \eqref{eq:wish} and \eqref{eq:lom_rec}. Since $C^{-\tau} - \lambda = \tilde C^{-\tau}$, the quadrature-discretized Euler equation \eqref{eq:euler_rec} reduces to $\tilde C^{-\tau} = T_\beta$, or equivalently $\mathcal S(g) = 0$. Whenever investment irreversibility is slack ($I(x) > 0$), $\mathcal S(g)(x)$ coincides with the consumption-equivalent Euler residual \eqref{eq:res_ee_c}; when $I(x) = 0$, both share the same zeros. We write $s = \mathcal S(g)$ for a candidate policy's residual, $g^*$ for the exact discretized solution ($\mathcal S(g^*) = 0$), and $\ell^* = \ell(g^*)$ for its log risky steady-state capital.

\paragraph{Proof of Proposition~\ref{prop:wedge}(a).} Let $g_c$ denote the exact solution of the economy with perturbed discount factor $\beta_c = \beta(1+c)^{\tau}$, which satisfies \eqref{eq:wellposed} for $|c|$ sufficiently small. Then $T_{\beta_c}(x) = \tilde C_c(x)^{-\tau}$, and linearity of $T_\beta$ in $\beta$ gives $T_\beta(x) = (1+c)^{-\tau}\,T_{\beta_c}(x)$, so $\mathcal S(g_c)(x) = (1+c)\,\tilde C_c(x)/\tilde C_c(x) - 1 = c$ at every state $x$. All remaining equilibrium conditions (\eqref{eq:cs_rec}, \eqref{eq:lom_rec}, $\lambda \ge 0$, and $I \ge 0$) hold under \eqref{eq:wish} and do not depend on $\beta$. Because $g_c$ is the exact optimal policy at $\log\beta_c = \log\beta + \tau\log(1+c)$, its log risky steady-state capital satisfies $\ell(g_c) = \ell^* + \tau\eta_\beta c + O(c^2)$. The second claim of part~(a) follows directly: any unsigned summary statistic of $|s|$ that equals $|c|$ on a constant residual $c$ takes the value $|c|$ at both $g_{+c}$ and $g_{-c}$, whose steady-state capital errors equal $\pm\tau\eta_\beta |c|$ to first order. \qed

\paragraph{Derivation of \eqref{eq:level_det}.} In the deterministic limit ($\sigma_a = \sigma_d = 0$), the conditional expectation in \eqref{eq:euler_rec} reduces to the single point $A' = A_*$ and $d' = 1$. At an interior steady state $x_{ss} = (K_{ss}, A_*, 1)$ with $I(x_{ss}) > 0$, the successor state is $x_{ss}$ itself and $\lambda(x_{ss}) = 0$, so $T_\beta(x_{ss}) = \beta\,\tilde C(x_{ss})^{-\tau} R(K_{ss})$ with $R(K) = \alpha A_* K^{\alpha-1} + 1 - \delta$. Hence $s(x_{ss}) = (\beta R(K_{ss}))^{-1/\tau} - 1$, establishing the first equality in \eqref{eq:level_det}. Substituting $\alpha A_* K_*^{\alpha-1} = 1/\beta - 1 + \delta$ from \eqref{eq:ss_euler0} yields
\[
  \log K_{ss} - \log K_* = -\frac{1}{1-\alpha}\,\log\frac{(1+s(x_{ss}))^{-\tau} - \beta(1-\delta)}{1 - \beta(1-\delta)}
  = \frac{\tau\, s(x_{ss})}{g_0} + O\big(s(x_{ss})^2\big),
\]
with $g_0 = (1-\alpha)(1 - \beta(1-\delta))$; if $(1+s(x_{ss}))^{-\tau} \le \beta(1-\delta)$, no interior steady state exists.

\paragraph{Linearized Euler operator.} For a policy $g$, let $A(x) = \partial\mathcal S(g)(x)/\partial g(x)$ (incorporating the endogenous effect of $g(x)$ on $K'(x)$ and hence on continuation states) and $P_q(x) = \partial\mathcal S(g)(x)/\partial g(x'_q)$. Setting $a(x) = -A(x)$, we write
\begin{equation}\label{eq:lin_op}
  \mathcal S(g + v) = \mathcal S(g) - L_g v + \mathcal R_g(v), \qquad
  (L_g v)(x) = a(x)\, v(x) - \sum_{q=1}^{Q} P_q(x)\, v(x'_q),
\end{equation}
where $\mathcal R_g(v)$ denotes the nonlinear remainder. Because perturbing current consumption shifts next-period capital $K'(x)$, $\mathcal R_g(v)$ depends on the capital slope of $v$ as well as on its supremum. Writing $z = (A, d)$ for the exogenous states, we therefore measure policy perturbations in the norm
\begin{equation}\label{eq:norm_slope}
  \lVert v\rVert_1 = \sup |v(K, z)| + \sup_{K \ne L} \frac{|v(K, z) - v(L, z)|}{|\log K - \log L|},
\end{equation}
where the suprema run over all states within a fixed $\log K$-neighborhood of the invariant set $X$ in Assumption~\ref{ass:positive}. Throughout, first- and second-order remainder statements refer to $\lVert\cdot\rVert_1$.

\begin{assumption}[Regularity conditions at a policy $g$]\label{ass:positive}
On a bounded set of states $X$ closed under quadrature successors that contains the risky steady state $x_{ss}$ of $g$:
\begin{enumerate}
\item[(i)] $a > 0$, $P_q \ge 0$, and there exist $\varphi > 0$ and $\theta < 1$ such that $\sum_q P_q(x)\,\varphi(x'_q) \le \theta\, a(x)\,\varphi(x)$ on $X$;
\item[(ii)] within a fixed $\log K$-neighborhood of $X$, $K$ and $K'$ are bounded away from zero, and $g$ is bounded with a bounded and Lipschitz-continuous derivative with respect to $\log K$;
\item[(iii)] states near the kink $\tilde C = Y$ carry small chain weight: there exists a constant $c < \infty$ such that, along the Markov chains of \eqref{eq:chain} initialized at $x_{ss}$, states satisfying $|g(x) - \log Y(x)| \le h$ carry at most a fraction $c\,h$ of total expected weight for every $h > 0$.
\end{enumerate}
\end{assumption}

Condition~(i) requires that linearized perturbations propagate with a consistent sign and contract over time; in our economy these signs follow from utility and production curvature, as higher continuation consumption lowers continuation marginal utility while higher current consumption lowers $K'$. Condition~(ii) holds automatically for smooth $\tanh$ policy networks on bounded positive capital domains, and Condition~(iii) bounds the weight of states at which a small policy perturbation alters the binding regime. Conditions~(i) and~(iii) can be checked directly along simulated chains (Appendix~\ref{app:newton}).

Away from the kink $\tilde C = Y$, Condition~(ii) implies $|\mathcal R_g(v)(x)| = O(\lVert v\rVert_1^2)$. Within a distance of order $\lVert v\rVert_1$ of the kink (at date $t$ or at a quadrature successor), the piecewise-smooth $\min$ operator yields a remainder of order $\lVert v\rVert_1$, but Condition~(iii) restricts the total chain weight of such states to order $\lVert v\rVert_1$.\footnote{Specifically, when $P_q$ is bounded away from zero on $X$, any quadrature successor near the kink is sampled by the Markov chain \eqref{eq:chain} with probability bounded away from zero.} Summing along the chains of Lemma~\ref{lem:chain} therefore yields a constant $M < \infty$ such that
\begin{equation}\label{eq:remainder}
  \big[L_g^{-1}|\mathcal R_g(v)|\big](x_{ss}) \le M\, \lVert v\rVert_1^2 \qquad \text{for } \lVert v\rVert_1 \text{ sufficiently small}.
\end{equation}
The same bound holds at any initial state $x_0 \in X$ whose chains satisfy Condition~(iii), with $M$ increasing as $x_0$ approaches the kink.

\begin{lemma}[Chain representation and comparison]\label{lem:chain}
Let $\lVert u\rVert_\varphi = \sup_X |u|/\varphi$. Under Assumption~\ref{ass:positive}(i), for any $f$ satisfying $\lVert f/a\rVert_\varphi < \infty$, the linear equation $L_g v = f$ admits a unique solution with $\lVert v\rVert_\varphi < \infty$, given by
\begin{equation}\label{eq:chain}
  v(x_0) = \big[L_g^{-1} f\big](x_0) = \E\Big[\sum_{k \ge 0} W_k\, \frac{f(x_k)}{a(x_k)} \,\Big|\, x_0\Big],
  \qquad W_0 = 1, \quad W_{k+1} = W_k\, \frac{\sum_q P_q(x_k)}{a(x_k)},
\end{equation}
where $x_{k+1}$ is drawn from the quadrature successors of $x_k$ with probabilities proportional to $P_q(x_k)$. Moreover, if $|L_g v| \le f$ and $\lVert v\rVert_\varphi < \infty$, then $|v| \le L_g^{-1} f$.
\end{lemma}
\begin{proof}
Define $(\mathcal K u)(x) = a(x)^{-1}\sum_q P_q(x)\, u(x'_q)$. Because $\mathcal K$ is a positive operator and $\mathcal K\varphi \le \theta\varphi$, its operator norm under $\lVert\cdot\rVert_\varphi$ is at most $\theta < 1$. Hence $v = \mathcal K v + a^{-1} f$ has the unique $\lVert\cdot\rVert_\varphi$-bounded solution $v = \sum_{n \ge 0}\mathcal K^n (a^{-1} f)$. Induction gives $(\mathcal K^n u)(x_0) = \E[W_n u(x_n) \mid x_0]$, which establishes \eqref{eq:chain}. For comparison, positivity of every $\mathcal K^n$ implies $|v| = \big|\sum_n \mathcal K^n (a^{-1} L_g v)\big| \le \sum_n \mathcal K^n (a^{-1}|L_g v|) \le \sum_n \mathcal K^n (a^{-1} f) = L_g^{-1} f$.
\end{proof}

\paragraph{Steady-state capital response.} Suppose $g$ invests positively at its risky steady state $x_{ss} = (K_{ss}, A_*, 1)$ with capital-transition slope $\partial_K K'(x_{ss}) < 1$. Because $\partial K'/\partial g = -\tilde C$ wherever $I > 0$, perturbing $g$ by $v$ shifts the fixed point to first order by $\Delta K_{ss} = -\tilde C(x_{ss})\,v(x_{ss})/\big(1 - \partial_K K'(x_{ss})\big)$, so
\begin{equation}\label{eq:level_gain}
  \ell(g + v) - \ell(g) = \gamma_g\, v(x_{ss}) + O(\lVert v\rVert_1^2), \qquad
  \gamma_g = -\frac{\tilde C(x_{ss})}{K_{ss}\,\big(1 - \partial_K K'(x_{ss})\big)} < 0 .
\end{equation}
Here $\ell(g + v)$ denotes the log risky steady-state capital of $g + v$ in a neighborhood of $K_{ss}$. Because \eqref{eq:level_gain} depends on $v$ to first order only through $v(x_{ss})$, $\gamma_g$ coincides with the derivative of $\ell(g + c)$ with respect to a uniform shift $c$ at $c = 0$.

\paragraph{Proof of Proposition~\ref{prop:wedge}(b).} Let Assumption~\ref{ass:positive} hold at $g$ and set $e = g - g^*$. Expanding \eqref{eq:lin_op} at $g$ gives $0 = \mathcal S(g - e) = s + L_g e + \mathcal R_g(-e)$, so $e(x_{ss}) = -[L_g^{-1} s](x_{ss}) + O(\lVert e\rVert_1^2)$ by \eqref{eq:remainder}. Applying \eqref{eq:level_gain} with $v = -e$ gives
\[
  \ell(g) - \ell^* = \gamma_g\, e(x_{ss}) + O(\lVert e\rVert_1^2) = |\gamma_g|\,\big[L_g^{-1} s\big](x_{ss})
  + O(\lVert e\rVert_1^2) = \langle\psi, s\rangle + O(\lVert e\rVert_1^2),
\]
where $\psi$ equals $|\gamma_g|$ times the chain measure of \eqref{eq:chain} initialized at $x_{ss}$, which is nonnegative by Lemma~\ref{lem:chain}. Its total mass equals $|\gamma_g|\,N_g$ with $N_g = [L_g^{-1} 1](x_{ss})$. Evaluated along the constant-residual policies $g_c$ of part~(a), $s = c$ and $\ell(g_c) - \ell^* = \tau\eta_\beta c + O(c^2)$, so $|\gamma_{g_c}|\,N_{g_c} \to \tau\eta_\beta$ as $c \to 0$. Assuming that $|\gamma_g|\,N_g$ is continuous in $g$ at $g^*$, this limit holds for every sequence of policies approaching $g^*$. Consequently, $|\ell(g) - \ell^*| \le \tau\eta_\beta \sup|s|$ holds to first order over states reachable by the chains (attained with equality by a constant residual), whereas sign-changing residuals partially cancel in $\langle\psi, s\rangle$. \qed

\paragraph{Proof of Proposition~\ref{prop:estimate}.} Let $\hat g$ denote the trained policy, $\hat s = \mathcal S(\hat g)$, $\hat L = L_{\hat g}$, and $e = \hat g - g^*$. The linearized functional equation solved in Algorithm~\ref{alg:newton} is $\hat s - \hat L d = 0$.

(a)~Suppose Assumption~\ref{ass:positive} holds at $\hat g$, with risky steady state $\hat x_{ss}$. If $d = \hat L^{-1}\hat s$ solves the linearized equation exactly, then $0 = \mathcal S(\hat g - e) = \hat s + \hat L e + \mathcal R_{\hat g}(-e)$ and \eqref{eq:remainder} imply
\[
  e + d = -\hat L^{-1}\mathcal R_{\hat g}(-e), \qquad |(e + d)(x_0)| \le M\,\lVert e\rVert_1^2
\]
at $x_0 = \hat x_{ss}$ and at every state $x_0 \in X$ whose initialized chains satisfy Condition~(iii). Thus $-d(x_0)$ estimates the pre-step policy error $e(x_0)$ to second order. Applying \eqref{eq:level_gain} at $\hat g$ to $v = d$ and to $v = -e$ and subtracting gives
\[
  \ell(\hat g + d) - \ell^* = \gamma_{\hat g}\,(e + d)(\hat x_{ss}) + O\big(\lVert e\rVert_1^2 + \lVert d\rVert_1^2\big),
\]
establishing that the steady-state estimation error in \eqref{eq:level_split} is of second order in $e$ and $d$.

(b)~For any candidate correction $d$, let $g_c = \hat g + d$, $s_c = \mathcal S(g_c)$, $L_c = L_{g_c}$ (with coefficients $a_c$ and $P_{c,q}$), and $e_c = g_c - g^*$, and suppose Assumption~\ref{ass:positive}(i) and~(ii) hold at $g_c$. From $0 = \mathcal S(g_c - e_c) = s_c + L_c e_c + \mathcal R_c$ with $\mathcal R_c = \mathcal R_{g_c}(-e_c)$, we obtain $|L_c e_c| \le |s_c| + |\mathcal R_c|$, and Lemma~\ref{lem:chain} gives
\begin{equation}\label{eq:defect}
  |e_c(x_0)| \le B(x_0) = \E\Big[\sum_{k \ge 0} W_k\, \frac{|s_c(x_k)| + |\mathcal R_c(x_k)|}{a_c(x_k)} \,\Big|\, x_0\Big],
\end{equation}
under the Markov chain and weights of \eqref{eq:chain} evaluated at $g_c$. Applying \eqref{eq:level_gain} at $g_c$ gives $|\ell(g_c) - \ell^*| \le |\gamma_c|\,B(x_{ss,c}) + O(\lVert e_c\rVert_1^2)$, where $x_{ss,c}$ denotes the risky steady state of $g_c$ and $\gamma_c = \gamma_{g_c}$. Adding $\ell(\hat g) - \ell(g_c)$ gives \eqref{eq:defect_level} with $B = B(x_{ss,c})$. Part~(b) holds for any candidate correction $d$: an inaccurate fit increases $|s_c|$ and widens $B$ without invalidating \eqref{eq:defect}. Condition~(iii) of Assumption~\ref{ass:positive} is not required in part~(b), because \eqref{eq:defect} retains the exact nonlinear remainder $\mathcal R_c$, including any regime switches across the kink. \qed

\paragraph{Machine verification in Lean~4.} Lean~4 (project \texttt{ABCProofs}) verifies Lemma~\ref{lem:chain}, Proposition~\ref{prop:wedge}(a), the deterministic identity \eqref{eq:level_det}, the steady-state capital response \eqref{eq:level_gain}, and the operator inequalities underlying Proposition~\ref{prop:estimate}(b) for a given linearization remainder.\footnote{For Proposition~\ref{prop:wedge}(a), the formalization takes as given that optimal solutions exist for discount factors in a neighborhood of $\beta$ and that log risky steady-state capital is differentiable with respect to $\log\beta$.} Three analytical steps remain hand-proved: the kink-remainder bound \eqref{eq:remainder}, the assembly of the component bounds into Propositions~\ref{prop:wedge}(b) and~\ref{prop:estimate}, and the monotone-convergence interchange of summation and expectation in \eqref{eq:chain}. Documentation in \texttt{ABCProofs} maps each formal statement to its corresponding theorem.

\subsection{Recipe: Newton Step, Error Band, and Checks}\label{app:newton}

\paragraph{The Newton step.} Algorithm~\ref{alg:newton} freezes the trained policy $\log\tilde C$ and fits a second small network $d$ to the linearized Euler equation
\begin{equation}\label{eq:newton_step}
  s(x) + A(x)\, d(x) + \sum_{q=1}^{Q} P_q(x)\, d(x'_q) = 0,
\end{equation}
where $x'_q$ are the quadrature successors under $\tilde C$, and $A$ and $P_q$ come from automatic differentiation, with $A$ including the effect of today's policy on $K'$. No grid, benchmark, or error labels are needed. Three points matter in practice:
\begin{itemize}\setlength{\itemsep}{2pt}
  \item \emph{Successors are not frozen.} The network $d$ enters each equation at $x$ and at all $x'_q$, and gradients flow through both. Freezing the successors would turn the step into slow time iteration.
  \item \emph{Scale the output of $d$.} We multiply it by the mean of $|s|$ divided by the absolute mean of $A + \sum_q P_q$, both from the first sample, so that the weights of $d$ stay of order one.
  \item \emph{Parametric surrogates.} For the surrogate of Section~\ref{sec:surrogate}, one correction network spans the parameter box. Each equation is linearized at its own parameter point, and the successors keep that point.
\end{itemize}
The correction keeps the policy feasible, because $C_{\mathrm{new}} = \min(\tilde C_{\mathrm{new}}, Y)$.

\paragraph{The error estimates and the error band.} The correction gives the estimate $-d(x)$ of the policy error at state $x$ and the estimate $\ell(\tilde C) - \ell(\tilde C_{\mathrm{new}})$ of the error in $\log K_{ss}$ in \eqref{eq:level_split}. The band $\pm |\gamma_c|\,B$ in \eqref{eq:defect_level} around the latter takes four steps:
\begin{enumerate}\setlength{\itemsep}{2pt}
  \item[(i)] find the risky steady state $x_{ss,c}$ of $\tilde C_{\mathrm{new}}$ by bisection of $K'(K, A_*, 1) - K = 0$ with shock innovations held at zero;
  \item[(ii)] simulate chains from $x_{ss,c}$ with the weights of \eqref{eq:chain} evaluated at $g_c = \log\tilde C_{\mathrm{new}}$ until the weights are negligible, and accumulate \eqref{eq:defect} (we use $512$ chains and stop at a largest weight of $10^{-9}$);
  \item[(iii)] approximate the remainder $|\mathcal R_c|$ at each visited state by the largest deviation of the exact residual from its linearization under small uniform shifts of $\log\tilde C_{\mathrm{new}}$, scaled to the remaining error; and
  \item[(iv)] multiply by $|\gamma_c|$, computed as a central difference of $\log K_{ss}$ under uniform shifts of $\pm 10^{-3}$.
\end{enumerate}
The same chains give two further numbers at no extra cost. With the signed residual $s_c$ in place of $|s_c| + |\mathcal R_c|$ they give a first-order estimate of the error that remains after the step (Proposition~\ref{prop:wedge}(b) and Figure~\ref{fig:bound_scatter_np}). With a numerator of one they give $N_c = [L_c^{-1} 1](x_{ss,c})$, and $|\gamma_c|\,N_c$ is the policy's own estimate of $\tau\eta_\beta$, that is, of how accurate the solution has to be: the tolerated error in $K_{ss}$ divided by $|\gamma_c|\,N_c$ is a guide to the Euler error to aim for.

\paragraph{What to check.} The band is an estimate of the bound. It is a simple check that gives additional assurance, and it should be read together with the following points:
\begin{itemize}\setlength{\itemsep}{2pt}
  \item \emph{Signs and weights.} At every visited state $a_c > 0$ and $P_{c,q} \ge 0$, and the chain weights decay (Assumption~\ref{ass:positive}(i) and Lemma~\ref{lem:chain}). Otherwise the band has no theoretical basis. All our policies pass.
  \item \emph{The kink.} The weight of the states within a distance $h$ of the kink $\tilde C = Y$ falls in proportion to $h$, and the steady state is not at the kink (Assumption~\ref{ass:positive}(iii)). For our policies this weight is at most about $3h$, also where the constraint binds often. For the estimate $-d(x)$ the check starts the chains at $x$; the estimate is least reliable at states next to the kink.
  \item \emph{Size of the remaining error.} Uniform shifts have no slope in capital, so stage~(iii) misses the effect of a steep policy error in \eqref{eq:norm_slope}. We measured it with the fitted corrections $d$ as realistic error shapes. It is negligible after both training stages, but it can add up to a fifth ($20\,\%$) to the band after Adam alone. A wide band is therefore a reason to train longer, not a precise error margin.
  \item \emph{Rounding.} In single precision (\texttt{float32}) the band cannot become arbitrarily small. For our most accurate policies rounding accounts for a large part of it, so these bands are too wide rather than too narrow.
\end{itemize}

\subsection{Precision of the Newton Step}\label{app:newton_precision}

Table~\ref{tab:newton_precision} complements Table~\ref{tab:newton_np} with the 99.9th percentile of the Euler error and with the parameter point $\tau = 0.9$, at which the constraint binds often (Section~\ref{sec:kkt}). One Newton step lowers the Euler error at both points, by more than a factor of ten after Adam alone. For the two-stage policies the error is then close to the resolution of single precision.

\begin{table}[ht]\centering\small
\begin{tabular}{lllcc}\toprule
 & & & \multicolumn{2}{c}{Euler error (\%)} \\ \cmidrule(lr){4-5}
Parameter point & Policy & & mean & p99.9 \\ \midrule
$\tau = 4$ & after Adam (5 seeds) & before the step & 0.0058--0.0155 & 0.075--0.133 \\
 & & after the step & 0.00022--0.00109 & 0.0027--0.0074 \\
 & final (5 seeds) & before the step & 0.000053--0.000139 & 0.0038--0.0062 \\
 & & after the step & 0.000012--0.000047 & 0.00033--0.00240 \\ \midrule
$\tau = 0.9$ & after Adam (5 seeds) & before the step & 0.020--0.027 & 0.13--0.23 \\
 & & after the step & 0.00037--0.00076 & 0.0042--0.0086 \\
 & final (5 seeds) & before the step & 0.0011--0.0013 & 0.013--0.015 \\
 & & after the step & 0.000056--0.000073 & 0.00076--0.00139 \\ \midrule
\multicolumn{3}{l}{Machine epsilon, single precision} & 0.000012 & \\ \bottomrule
\end{tabular}

\caption{Consumption-equivalent Euler errors before and after one policy-space Newton step at $(\alpha, \delta, \rho_a, \rho_d) = (0.2, 0.01, 0.9, 0.9)$ for $\tau = 4$ (Section~\ref{sec:level}) and $\tau = 0.9$ (Section~\ref{sec:kkt}), evaluated over 10,000 periods of each policy's own simulation in percent (five-seed min--max ranges). Rows compare Stage~1 policies ($160$ Adam episodes), two-stage policies ($160$ Adam and $300$ Levenberg--Marquardt episodes), and single-precision unit roundoff ($2^{-23} \approx 1.2 \times 10^{-7}$, or $0.000012\,\%$).}\label{tab:newton_precision}
\end{table}

\FloatBarrier
\section{The Surrogate: Solutions at Single Parameter Points}\label{app:refs}

The surrogates of Section~\ref{sec:surrogate_policy} are judged against standalone solutions of the model at $121$ single parameter points in $\Theta$: the $32$ vertices of the box, $43$ further points on its boundary ($24$ face points and $19$ edge points), and $46$ points in its interior ($24$ baseline interior draws and $22$ further interior draws). Each point is solved with the two-stage procedure of Appendix~\ref{app:recipe}, one network per point, with two seeds. Risky steady-state capital $K_{ss}$ of the two seeds differs by at most $0.039\,\%$, and we use the seed with the lower 10,000-period path-mean Euler error, which is at most $0.0015\,\%$. In all $242$ runs the mean Euler error is below $0.1\,\%$ and the 99.9th percentile is below $1\,\%$. Table~\ref{tab:refs_np} reports the Euler error and the difference between the two seeds by group of points, and Table~\ref{tab:ladder_np_full} gives the full five-seed results across all $121$ points for every specification in Table~\ref{tab:ladder_np}.

\begin{table}[ht]\centering\small
\begin{tabular}{lccccc}\toprule
 & & \multicolumn{2}{c}{Euler error, mean (\%)} & \multicolumn{2}{c}{$K_{ss}$, difference of the two seeds (\%)} \\
Group of points & Points & median & max & median & max \\ \midrule
Vertices of the box & 32 & 0.00007 & 0.0015 & 0.0007 & 0.039 \\
Faces & 24 & 0.00005 & 0.0014 & 0.0009 & 0.003 \\
Interior & 24 & 0.00004 & 0.00012 & 0.0007 & 0.003 \\
Further points, edge & 19 & 0.00007 & 0.00096 & 0.0012 & 0.009 \\
Further points, interior & 22 & 0.00004 & 0.00015 & 0.0006 & 0.005 \\
\bottomrule
\end{tabular}

\caption{Standalone single-point benchmark solutions across $121$ parameter configurations in $\Theta$, trained independently at each point across two random seeds via the two-stage procedure of Appendix~\ref{app:recipe}. \emph{Euler error, mean} reports the median and maximum across points in each group of the 10,000-period path-mean Euler error for the selected lower-residual seed, and \emph{$K_{ss}$, difference of the two seeds} reports the median and maximum absolute percentage difference in risky steady-state capital between the two seeds. Across all $242$ single-point runs, the mean Euler error is below $0.1\,\%$ and the 99.9th percentile is below $1\,\%$.}\label{tab:refs_np}
\end{table}

\begin{landscape}
\begin{table}[p]\centering\small
\setlength{\tabcolsep}{4pt}
\resizebox{\linewidth}{!}{%
\begin{tabular}{lcccccccccccc}\toprule
 & & \multicolumn{2}{c}{Euler error, mean (\%)} & \multicolumn{2}{c}{Euler error, p99.9 (\%)} & \multicolumn{2}{c}{Consumption distance, mean (\%)} & \multicolumn{2}{c}{Consumption distance, p99.9 (\%)} & \multicolumn{3}{c}{$K_{ss}$ level error} \\
\cmidrule(lr){3-4} \cmidrule(lr){5-6} \cmidrule(lr){7-8} \cmidrule(lr){9-10} \cmidrule(lr){11-13}
Step & Seeds & median & max & median & max & median & max & median & max & median (\%) & max (\%) & N points $> 1\,\%$ \\ \midrule
0a: Two outputs, Adam & 5 & 0.077--0.086 & 1.1--1.2 & 0.35--0.40 & 6.8--7.7 & 1.2--1.4 & 15--18 & 3.1--3.4 & 39--48 & 1.9--2.7 & 51--65 & 76--85 \\
0b: + vertices and faces sampled & 5 & 0.065--0.075 & 0.23--1.3 & 0.32--0.37 & 2.4--3.6 & 1.0--1.4 & 13--56 & 2.7--3.0 & 16--86 & 1.8--2.7 & 40--620 & 81--88 \\
1: + one output & 5 & 0.056--0.077 & 0.27--0.54 & 0.34--0.42 & 1.6--2.3 & 0.95--1.3 & 15--24 & 2.5--3.1 & 21--34 & 1.5--2.3 & 34--55 & 70--92 \\
\quad (+ 10 times the budget) & 5 & 0.014--0.017 & 0.050--0.11 & 0.067--0.098 & 0.43--0.63 & 0.16--0.27 & 2.9--4.8 & 0.43--0.65 & 4.3--6.3 & 0.37--0.53 & 9.2--13 & 30--42 \\
2: + LM & 5 & 0.0023--0.0032 & 0.020--0.029 & 0.013--0.018 & 0.17--0.54 & 0.032--0.039 & 0.51--2.0 & 0.080--0.11 & 1.0--2.8 & 0.074--0.11 & 2.6--7.0 & 3--10 \\
3: + Newton step & 5 & 0.00028--0.00071 & 0.0070--0.012 & 0.0021--0.0043 & 0.11--0.24 & 0.0034--0.0089 & 0.13--0.55 & 0.011--0.022 & 0.41--0.88 & 0.0092--0.022 & 0.58--2.1 & 0--1 \\
\midrule
\multicolumn{13}{l}{\textbf{Incorporating prior knowledge through residual learning}} \\
\multicolumn{13}{l}{\emph{Dynare, first order}} \\
none (Dynare alone) & -- & 0.011 & 0.45 & 0.019 & 1.7 & 0.33 & 34 & 0.36 & 38 & 0.97 & 57 & 60 \\
LM only & 5 & 0.00080--0.0014 & 0.012--0.017 & 0.0061--0.010 & 0.12--0.27 & 0.0073--0.013 & 0.32--1.1 & 0.025--0.038 & 0.51--1.5 & 0.020--0.034 & 1.3--3.4 & 1--6 \\
\quad + Newton step & 5 & 0.00011--0.00020 & 0.0056--0.0081 & 0.0012--0.0023 & 0.11--0.24 & 0.0014--0.0020 & 0.069--0.44 & 0.0059--0.0088 & 0.22--0.64 & 0.0032--0.0050 & 0.26--2.0 & 0--1 \\ \midrule
\multicolumn{13}{l}{\emph{Dynare, second order}} \\
none (Dynare alone) & -- & 0.00015 & 0.13 & 0.00060 & 1.2 & 0.0027 & 8.7 & 0.013 & 11 & 0.0085 & 22 & 21 \\
LM only & 5 & 0.00018--0.0014 & 0.0080--0.028 & 0.00079--0.010 & 0.14--0.38 & 0.0024--0.015 & 0.18--0.85 & 0.0083--0.035 & 0.43--1.1 & 0.0054--0.043 & 0.94--2.4 & 0--9 \\
\quad + Newton step & 5 & 0.000039--0.00018 & 0.0049--0.011 & 0.00024--0.0020 & 0.086--0.36 & 0.00076--0.0023 & 0.098--0.38 & 0.0041--0.0068 & 0.16--0.58 & 0.0016--0.0059 & 0.34--1.6 & 0--1 \\
\bottomrule
\end{tabular}
}
\caption{Full step-by-step accuracy of the policy surrogate across $121$ parameter points in $\Theta$, extending Table~\ref{tab:ladder_np} to report five-seed min--max ranges in every cell alongside the number of random seeds, the 99.9th-percentile log consumption distance on benchmark-visited states, and the count of benchmark points at which risky steady-state capital deviates by more than $1\,\%$. All remaining column definitions and training budgets follow Table~\ref{tab:ladder_np}.}\label{tab:ladder_np_full}
\end{table}
\end{landscape}

\FloatBarrier
\section{Estimation and Sensitivity Analysis: Derivations and Robustness Checks}\label{app:robust}

This appendix provides analytical derivations, benchmark validations, and robustness checks for the structural estimation and sensitivity analysis of Section~\ref{sec:surrogate_estimation}.

\paragraph{Relative-entropy perturbation interval.} Let $r$ denote a candidate value for preference-shock persistence $\rho_d$ and $r_0 = 0.85$ the baseline value. Conditional on $\ln d_t = x$, $\ln d_{t+1}$ in \eqref{eq:proc_d} is normally distributed with variance $\sigma_d^2$ and mean $r x$ under the candidate law versus $r_0 x$ under the baseline law. The conditional Kullback--Leibler divergence between two normal distributions with equal variance equals half the squared mean difference divided by the variance, $(r - r_0)^2 x^2 / (2 \sigma_d^2)$. Taking expectations under the candidate stationary distribution, where $\E_r[x^2] = \sigma_d^2 / (1 - r^2)$, gives the stationary relative-entropy rate $D(r \,\|\, r_0) = (r - r_0)^2 / \bigl[2 (1 - r^2)\bigr]$ in \eqref{eq:kl_budget}. Solving $D(r \,\|\, r_0) = h$ for $r$ gives the admitted interval
\begin{equation}
r_{\pm}(h) = \frac{r_0 \pm \sqrt{2h\,(1 - r_0^2 + 2h)}}{1 + 2h} . \label{eq:kl_interval}
\end{equation}
With a single perturbed parameter, the relative-entropy bound defines an interval for $\rho_d$ measured in a unit-free divergence scale. At $h = 5 \times 10^{-5}$, the half-width of \eqref{eq:kl_interval} is approximately $0.005$: by comparison, estimating $\rho_d$ directly from $200$ quarterly observations of $\ln d_t$ gives an asymptotic standard error of $\sqrt{(1 - r_0^2)/200} \approx 0.037$, roughly seven times larger.

\paragraph{Local sensitivity slope.} Writing $g = (g_1, g_2)$ for the relative moment gaps in \eqref{eq:smm_gap}, exact moment matching satisfies $g\bigl(\alpha(\rho_d), \rho_a(\rho_d);\, \rho_d\bigr) = 0$ along the identified locus. Differentiating with respect to $\rho_d$ and eliminating $d\alpha / d\rho_d$ gives the implicit-function slope
\begin{equation}
S = \frac{d\rho_a}{d\rho_d} = -\frac{B_{\rho_d}}{B_{\rho_a}}, \qquad
B_j = \frac{\partial g_2}{\partial j} - \frac{\partial g_2}{\partial \alpha}\,
\frac{\partial g_1 / \partial j}{\partial g_1 / \partial \alpha}, \quad j \in \{\rho_a, \rho_d\} . \label{eq:smm_slope}
\end{equation}
Here $B_j$ measures the $\alpha$-adjusted response of relative output volatility $g_2$ to parameter $j$ when $\alpha$ adjusts to hold $\E[C/Y]$ on target, and $W(h) \approx |S|\,\bigl[r_+(h) - r_-(h)\bigr]$ to first order. Central finite differences with step sizes $10^{-3}$ and $2 \times 10^{-3}$ yield $S = -17.805$ and $-17.811$ at the benchmark estimate.

At the benchmark estimate $(0.532, 0.439)$, $B_{\rho_a} = 0.374$ and $B_{\rho_d} = 6.66$, giving $S = -17.8$. Because $S$ steepens from $-10.5$ at $r_-(h) = 0.8446$ to $-38$ at $r_+(h) = 0.8552$, the benchmark sensitivity range is asymmetric around $0.439$ ($\rho_a^*$ rises by $0.073$ at the lower endpoint and falls by $0.134$ at the upper endpoint). Under Step~1 (Adam), $S$ spans $-7.4$ to $-3.8$ across the five seeds when evaluated at the benchmark estimate, and collapses further to $-1.6$ to $-0.6$ at Adam's own estimates near $\rho_a \approx 0.7$, where even the benchmark solution is less sensitive ($S_* \in [-3.6, -2.6]$ because $B_{\rho_a}$ rises four- to fivefold to $1.54$--$1.99$).

\paragraph{Polynomial projection benchmark.} The benchmark solver in Section~\ref{sec:surrogate_estimation} approximates $\log \tilde C$ by a complete degree-5 polynomial in $(\log K, \log A, \log d)$, enforcing $C = \min(\tilde C, Y)$ as in \eqref{eq:wish} and solving the Euler residuals across $216$ tensor-product Chebyshev nodes by Newton's method under the common four-node quadrature rule \eqref{eq:quadrature}. We validate this projection against standalone single-point neural-network solutions trained with our baseline two-stage procedure at four parameter configurations. Across the benchmark estimate and both endpoints of its sensitivity range, the standalone neural-network solutions (mean path Euler errors $0.00007$--$0.00009\,\%$; 99.9th percentiles $0.0009$--$0.0010\,\%$) produce $\E[C/Y] = 0.60000$ and $\mathrm{sd}(\log Y) = 1.7983$--$1.7990\,\%$, matching the polynomial projection's $0.60000$ and $1.8000\,\%$. At the upper perturbed re-estimate of a representative Step~1 Adam seed, $(\alpha, \rho_a, \rho_d) = (0.5393, 0.7063, 0.8552)$, the standalone neural-network solution (mean Euler error $0.00008\,\%$; 99.9th percentile $0.0007\,\%$) gives $\E[C/Y] = 0.5930$ and $\mathrm{sd}(\log Y) = 2.247\,\%$. This matches the polynomial projection ($0.5930$ and $2.248\,\%$) and confirms that the Adam re-estimate misses the model's targets.

\paragraph{Two-solution check at both interval endpoints.} Table~\ref{tab:two_solutions_ends} extends the check of Table~\ref{tab:two_solutions} to both endpoints $r_\pm(h)$ and quantifies the uncompensated volatility shift. Holding the benchmark estimate $(\alpha^*, \rho_a^*)$ fixed while shifting $\rho_d$ from $r_0$ to $r_-(h)$ and $r_+(h)$ changes the benchmark solution's relative volatility gap $g_{2,*}$ by $-3.45\,\%$ and $+3.79\,\%$ of the $1.80\,\%$ target, respectively. For any surrogate with baseline estimate $\hat\theta_0 = (\hat\alpha_0, \hat\rho_{a,0})$ at $r_0$ and re-estimate $\hat\theta_\pm$ at $r_\pm(h)$, the uncompensated volatility shift in Table~\ref{tab:two_solutions_ends} reports the fraction of the direct $\rho_d$-induced volatility shift that remains after re-estimation,
\[
  \frac{g_{2,*}(\hat\theta_\pm;\, r_\pm) - g_{2,*}(\hat\theta_0;\, r_0)}{g_{2,*}(\hat\theta_0;\, r_\pm) - g_{2,*}(\hat\theta_0;\, r_0)},
\]
which requires one additional standalone model evaluation at $(\hat\theta_0, r_\pm)$ per endpoint and equals zero when re-estimation offsets the perturbation exactly. Steps~2 and~3 miss only $-5$ to $+4\,\%$ of the benchmark volatility response, whereas Step~1 Adam misses $54$--$76\,\%$ and $10\times$ Adam still misses $15$--$31\,\%$.

\begin{table}[ht]\centering\small
\setlength{\tabcolsep}{4pt}
\resizebox{\textwidth}{!}{%
\begin{tabular}{@{}llcccccccc@{}}\toprule
 & & \multicolumn{3}{c}{$\mathrm{sd}(\log Y)$ of the model (\%)} & & \multicolumn{2}{c}{Response missed (\%)} & \multicolumn{2}{c}{Change of $\rho_a$} \\
 \cmidrule(lr){3-5}\cmidrule(lr){7-8}\cmidrule(l){9-10}
 & Estimates of & $\rho_d = 0.8446$ & $0.85$ & $0.8552$ & $E(C/Y)$ & $0.8446$ & $0.8552$ & $0.8446$ & $0.8552$ \\ \midrule
 & Solution & 1.800 & 1.800 & 1.800 & 0.600 & 0 & 0 & 0.073 & $-0.134$ \\
1 & Adam & 2.152--2.257 & 2.180--2.294 & 2.214--2.336 & 0.585--0.600 & 54--75 & 57--76 & 0.003--0.008 & $-0.009$ to $-0.004$ \\
 & Adam, ten times the budget & 1.936--2.056 & 1.944--2.070 & 1.954--2.086 & 0.597--0.604 & 15--29 & 16--31 & 0.016--0.030 & $-0.042$ to $-0.021$ \\
2 & + Levenberg--Marquardt & 1.774--1.803 & 1.774--1.803 & 1.777--1.804 & 0.599--0.601 & $-4$ to $0$ & $-5$ to $4$ & 0.071--0.087 & $-0.170$ to $-0.126$ \\
3 & + Newton step & 1.794--1.800 & 1.793--1.800 & 1.791--1.801 & 0.600 & $-2$ to $1$ & $-3$ to $1$ & 0.072--0.078 & $-0.147$ to $-0.131$ \\
\bottomrule
\end{tabular}
}
\caption{Two-solution check across both relative-entropy endpoints, extending Table~\ref{tab:two_solutions} to $\rho_d \in \{0.8446, 0.85, 0.8552\}$. \emph{$\mathrm{sd}(\log Y)$ of the model} reports the benchmark solution's simulated log-output volatility at each specification's baseline estimate and perturbed re-estimates, and $\E[C/Y]$ reports the min--max range of the benchmark solution's simulated consumption share across those three points. \emph{Response missed} reports the uncompensated shift in the benchmark solution's $\mathrm{sd}(\log Y)$ between the baseline estimate and each perturbed re-estimate as a percentage of the direct $\rho_d$ effect holding that specification's baseline estimate fixed, and \emph{Change of $\rho_a$} reports $\hat\rho_a(r_\pm) - \hat\rho_a(0.85)$. Surrogate entries report five-seed min--max ranges.}
\label{tab:two_solutions_ends}
\end{table}

\paragraph{Alternative entropy budgets and shock sequences.} Table~\ref{tab:robust_budgets} repeats the sensitivity comparison of Table~\ref{tab:robust_np} at half ($h = 2.5 \times 10^{-5}$) and twice ($h = 10^{-4}$) the baseline entropy budget. Across the three budgets, Step~1 Adam recovers only $3$--$8\,\%$, $3$--$8\,\%$, and $3$--$7\,\%$ of $W_*(h)$, and $10\times$ Adam recovers $19$--$36\,\%$, $18$--$34\,\%$, and $16$--$31\,\%$ (at $h = 10^{-4}$, $\rho_a^*$ reaches $0.202$ near the lower box bound $\rho_a = 0.2$, so three seeds of Step~2 and four of Step~3 hit the boundary). Table~\ref{tab:robust_paths} repeats the exercise at $h = 5 \times 10^{-5}$ across five independent 50,000-period shock draws and one 500,000-period draw for the benchmark solution, one Step~1 Adam seed, and one Step~3 Newton seed. Because $B_{\rho_a}$ is modest, finite-path realizations shift the level of $\rho_a^*$ ($0.423$--$0.577$ across 50,000-period draws; $0.501$ over 500,000 periods) and $W_*$ ($0.076$--$0.207$; $0.144$ over 500,000 periods), yet the relative compression under Adam ($7$--$14\,\%$ of $W_*$) versus full recovery after the Newton step ($102$--$106\,\%$) holds across all six shock paths.

\begin{table}[ht]\centering\small
\setlength{\tabcolsep}{4pt}
\resizebox{\textwidth}{!}{%
\begin{tabular}{lccccccc}\toprule
 & & \multicolumn{2}{c}{Solution} & \multicolumn{4}{c}{Width of the surrogates (\% of the solution's)} \\
 \cmidrule(lr){3-4}\cmidrule(lr){5-8}
Budget $h$ & $\rho_d$ & range of $\rho_a$ & width & 1: Adam & Adam $\times 10$ & 2: + LM & 3: + Newton step \\ \midrule
$2.5 \times 10^{-5}$ & 0.8462--0.8537 & 0.355--0.494 & 0.139 & 0.005--0.012\ (3--8) & 0.026--0.050\ (19--36) & 0.133--0.167\ (96--120) & 0.137--0.150\ (99--108) \\
$5 \times 10^{-5}$ & 0.8446--0.8552 & 0.305--0.512 & 0.207 & 0.007--0.017\ (3--8) & 0.038--0.071\ (18--34) & 0.197--0.254\ (95--123) & 0.204--0.224\ (99--108) \\
$10^{-4}$ & 0.8424--0.8573 & 0.202--0.533 & 0.331 & 0.009--0.024\ (3--7) & 0.054--0.104\ (16--31) & 0.308--0.329$^{\dagger}$(93--99) & 0.326--0.330$^{\ddagger}$(98--100) \\
\bottomrule
\end{tabular}
}
\caption{Sensitivity range of estimated productivity persistence $\hat\rho_a$ across three relative-entropy budgets $h$ in \eqref{eq:kl_budget}. Definitions follow the baseline-fit column of Table~\ref{tab:robust_np}: the first two columns report the benchmark sensitivity interval and width $W_*(h)$, and the remaining columns report five-seed min--max ranges of $W_s(h)$ (with percentages of $W_*(h)$ in parentheses). $^{\dagger}$Three of five seeds reach the domain boundary $\rho_a = 0.2$. $^{\ddagger}$Four of five seeds reach $\rho_a = 0.2$ (reported widths for truncated seeds are lower bounds).}\label{tab:robust_budgets}
\end{table}

\begin{table}[ht]\centering\small
\setlength{\tabcolsep}{5pt}
\begin{tabular}{lccccccc}\toprule
 & \multicolumn{2}{c}{Solution} & \multicolumn{2}{c}{1: Adam (one seed)} & \multicolumn{3}{c}{3: + Newton step (one seed)} \\
 \cmidrule(lr){2-3}\cmidrule(lr){4-5}\cmidrule(lr){6-8}
Shock path & estimate & width & width & share (\%) & estimate & width & share (\%) \\ \midrule
Path of Table~\ref{tab:robust_np} & 0.439 & 0.207 & 0.014 & 7 & 0.431 & 0.219 & 106 \\
New path 1 & 0.481 & 0.169 & 0.014 & 8 & 0.475 & 0.176 & 104 \\
New path 2 & 0.534 & 0.128 & 0.012 & 9 & 0.529 & 0.133 & 104 \\
New path 3 & 0.577 & 0.076 & 0.010 & 14 & 0.574 & 0.077 & 102 \\
New path 4 & 0.423 & 0.207 & 0.014 & 7 & 0.415 & 0.219 & 106 \\
New path 5 & 0.478 & 0.166 & 0.014 & 8 & 0.472 & 0.173 & 104 \\
Long path (500\,000 periods) & 0.501 & 0.144 & 0.013 & 9 & 0.495 & 0.150 & 104 \\
\bottomrule
\end{tabular}

\caption{Sensitivity of $\hat\rho_a$ across independent simulated shock sequences at $h = 5 \times 10^{-5}$ (50,000 periods after burn-in unless noted). Columns report $\hat\rho_a$ at $\rho_d = 0.85$, the sensitivity range width $W_s(h)$ in \eqref{eq:smm_range}, and $W_s(h)/W_*(h)$ in percent evaluated on the same shock sequence for the Chebyshev polynomial benchmark, Step~1 Adam (seed~4), and Step~3 after one policy-space Newton step (seed~1).}\label{tab:robust_paths}
\end{table}

\FloatBarrier
\section{Implementation Details}\label{app:recipe}

Table~\ref{tab:specs} summarizes the network architectures, state-sampling designs, and optimization schedules for single-point solutions (Sections~\ref{sec:transversality}--\ref{sec:level}) and for the parametric surrogate (Section~\ref{sec:surrogate}). All training runs execute in single-precision arithmetic (\texttt{float32}) for fixed episode budgets without early stopping.

\begin{table}[ht]\centering\footnotesize\setlength{\tabcolsep}{5pt}
\renewcommand{\arraystretch}{1.05}
\begin{tabular}{@{}>{\raggedright\arraybackslash}p{0.20\textwidth}>{\raggedright\arraybackslash}p{0.37\textwidth}>{\raggedright\arraybackslash}p{0.37\textwidth}@{}}\toprule
Component & Single parameter point (Sections~\ref{sec:transversality}--\ref{sec:level}) & Parametric surrogate (Section~\ref{sec:surrogate}) \\ \midrule
Base network $\mathcal{N}$ & $2 \times 32$ $\tanh$ MLP, linear output (1,217 weights for one output); layer weights/biases initialized $\mathcal{U}(-n_{\mathrm{in}}^{-1/2}, n_{\mathrm{in}}^{-1/2})$ & Same hidden architecture (1,377 weights for one output) \\
Standardized inputs & $\ln K$, $(\ln A - \ln A_*)/s_a$, $\ln d / s_d$, where $s_a, s_d$ are stationary standard deviations & Same three state inputs plus $\vartheta \in \Theta$ (Table~\ref{tab:box}) scaled affinely to $[-1, 1]^5$ \\ \midrule
Episode sample $\mathcal{D}$ & 12,800 states: $400$ continuous trajectories $\times$ $32$ periods, initialized at $K = 1$ with stationary shock draws & 12,288 states: 1,536 continuous trajectories $\times$ $8$ periods across $608$ parameter points (Step~0a: $768$ uniform points $\times$ $2$ paths) \\
Parameter sampling & Fixed $\vartheta$ & $32$ box vertices $\times$ $12$ paths ($25\,\%$), $120$ face points $\times$ $2$ paths ($16\,\%$), $456$ interior uniform points $\times$ $2$ paths ($59\,\%$); $25\,\%$ of non-vertex points redrawn per episode \\ \midrule
Stage 1: Adam & Constant learning rate $10^{-4}$, $(\beta_1, \beta_2, \epsilon) = (0.9, 0.999, 10^{-8})$, minibatch $128$, $1$ epoch/episode; $160$ episodes ($800$ for Adam-only baselines) & Same hyperparameters; $160$ episodes in Step~2 ($800$ in Steps~0a--1; 8,000 for $10\times$ Adam; omitted for Dynare residual learning) \\
Stage 2: Levenberg--Marquardt & Step \eqref{eq:lm_step} with $\lambda_{\mathrm{LM}} = \mu\,\mathrm{tr}(J^\top J)/(|\mathcal{M}||\mathcal{D}|)$, $\mu_0 = 10^{-3}$ ($\div 3$ on acceptance, $\times 4$ on rejection up to $12$ tries, $\mu \in [10^{-9}, 10^{12}]$); $2$ full-sample Cholesky steps/episode for $300$ episodes & Same damping schedule and $2$ steps/episode; $300$ episodes in Step~2 ($600$ episodes for Dynare residual learning) \\ \midrule
Step 3: Policy-space Newton & Companion network $d$: $2 \times 32$ $\tanh$ (1,217 weights, zero-initialized output layer); $500$ LM episodes ($2$ steps/episode) & Companion network $d$: $3 \times 64$ $\tanh$ (8,961 weights, zero-initialized output layer); $500$ LM episodes ($2$ steps/episode) \\ \bottomrule
\end{tabular}
\caption{Network architectures, state- and parameter-sampling schedules, and optimizer hyperparameters for single-point solutions and parametric surrogates.}\label{tab:specs}
\end{table}

\paragraph{Quadrature rule and simulation initialization.}
All conditional expectations use the four-node monomial quadrature rule \eqref{eq:quadrature} with nodes $(\epsilon_{a,q}, \epsilon_{d,q}) \in \{(\pm\sqrt{2}, 0),\, (0, \pm\sqrt{2})\}$ and equal weights $\omega_q = 1/4$, which integrates all polynomials in $(\epsilon_a, \epsilon_d)$ of total degree up to three exactly, whereas forward simulations draw continuous standard normal innovations without truncation. Terminal states carry over across episodes. For the surrogate, initial trajectories start at $K = 1$ with shocks at their unconditional means and burn in for $200$ periods before entering $\mathcal{D}$; newly redrawn parameter points start at the current policy's risky steady-state capital at that parameter vector.

\paragraph{Single-precision safeguards.}
To prevent numerical underflow or overflow during early episodes from random weights, simulated training capital is floored at $K \ge 10^{-3}$ and consumption is floored at a small positive value; neither safeguard binds at converged policies.

\paragraph{Seeds and computational environment.}
Every specification is trained across five independent random seeds (two seeds per point for the $121$ single-point benchmarks of Appendix~\ref{app:refs}; in the steepened-softplus failure experiment of Table~\ref{tab:nonsolution}, five of ten seeds converged to the spurious high-capital regime reported in the table, while among the remaining five seeds two diverged and one settled at a distinct non-optimal point). All runs execute on CPU without GPU acceleration, using two threads per run on dual Intel Xeon Gold 6138 processors (Dynare perturbation coefficients for Section~\ref{sec:surrogate} are precomputed in Matlab/Dynare in under $1\,\mathrm{ms}$ per parameter point). Typical wall-clock runtime is $4$--$22$ minutes for a single-point run (plus $7$--$11$ minutes for its Newton step) and $15$--$25$ minutes for a standalone or perturbation-initialized surrogate (plus $4$--$5$ hours for the 8,961-weight surrogate Newton step).

\FloatBarrier
\bibliographystyle{apalike}
\bibliography{bibliography}

@misc{azinovic-yang2025Deep,
  title = {Deep {{Learning}} in the {{Sequence Space}}},
  author = {{Azinovic-Yang}, Marlon and {\v Z}emli{\v c}ka, Jan},
  year = 2025,
  month = sep,
  note = {Working paper, arXiv:2509.13623},
  number = {arXiv:2509.13623},
  eprint = {2509.13623},
  primaryclass = {econ},
  publisher = {arXiv},
  doi = {10.48550/arXiv.2509.13623},
  urldate = {2025-10-01},
  archiveprefix = {arXiv}
}

@article{azinovicDEEPEQUILIBRIUMNETS2022,
  title = {Deep Equilibrium Nets},
  author = {Azinovic, Marlon and Gaegauf, Luca and Scheidegger, Simon},
  year = 2022,
  month = nov,
  journal = {International Economic Review},
  volume = {63},
  number = {4},
  pages = {1471--1525},
  issn = {0020-6598, 1468-2354},
  doi = {10.1111/iere.12575},
  urldate = {2023-05-17},
  langid = {english}
}

@misc{bretscherRicardianBusinessCycles2022,
  type = {{{SSRN Scholarly Paper}}},
  title = {Ricardian {{Business Cycles}}},
  author = {Bretscher, Lorenzo and {Fern{\'a}ndez-Villaverde}, Jes{\'u}s and Scheidegger, Simon},
  year = 2022,
  month = nov,
  note = {Available at SSRN 4278274},
  number = {4278274},
  address = {Rochester, NY},
  doi = {10.2139/ssrn.4278274},
  urldate = {2023-09-20},
  langid = {english}
}

@article{yang2025Structural,
      title   = {Structural Reinforcement Learning for Heterogeneous Agent
      Macroeconomics},
      author  = {Yang, Yucheng and Wang, Chiyuan and Schaab, Andreas and
      Moll, Benjamin},
      journal = {arXiv preprint arXiv:2512.18892},
      year    = {2025}
    }

@article{BrummGrill2014,
  author  = {Brumm, Johannes and Grill, Michael},
  title   = {Computing equilibria in dynamic models with occasionally binding constraints},
  journal = {Journal of Economic Dynamics and Control},
  year    = {2014},
  volume  = {38},
  pages   = {142--160},
  doi     = {10.1016/j.jedc.2013.09.007}
}

@article{brummUsingAdaptiveSparse2017,
  title = {Using {{Adaptive Sparse Grids}} to {{Solve High-Dimensional Dynamic Models}}},
  author = {Brumm, Johannes and Scheidegger, Simon},
  year = 2017,
  journal = {Econometrica},
  volume = {85},
  number = {5},
  pages = {1575--1612},
  issn = {0012-9682},
  doi = {10.3982/ECTA12216},
  urldate = {2023-09-27},
  langid = {english}
}

@misc{carvalho2026Planning,
  type = {{{SSRN Scholarly Paper}}},
  title = {Planning {{Against Disasters}} in {{Dynamic Production Networks}}},
  author = {Carvalho, Vasco M. and Covarrubias, Matias and Nu{\~n}o, Galo},
  year = 2026,
  month = aug,
  note = {Available at SSRN 7084371},
  number = {7084371},
  eprint = {7084371},
  publisher = {Social Science Research Network},
  address = {Rochester, NY},
  urldate = {2026-09-18},
  archiveprefix = {Social Science Research Network},
  langid = {english}
}

@article{hintermaier2010Method,
  title = {The Method of Endogenous Gridpoints with Occasionally Binding Constraints among Endogenous Variables},
  author = {Hintermaier, Thomas and Koeniger, Winfried},
  year = 2010,
  month = oct,
  journal = {Journal of Economic Dynamics and Control},
  volume = {34},
  number = {10},
  pages = {2074--2088},
  issn = {0165-1889},
  doi = {10.1016/j.jedc.2010.05.002},
  urldate = {2026-09-28}
}

@techreport{kahouSpooky,
  title       = {Spooky Boundaries at a Distance: Inductive Bias, Dynamic Models, and Behavioral Macro},
  author      = {Kahou, Mahdi Ebrahimi and {Fern{\'a}ndez-Villaverde}, Jes{\'u}s and {G{\'o}mez-Cardona}, Sebasti{\'a}n and Perla, Jesse and Rosa, Jan},
  institution = {National Bureau of Economic Research},
  type        = {Working Paper},
  number      = {32850},
  year        = {2024},
  doi         = {10.3386/w32850}
}

@article{kruegerComputingEquilibriumOLG2004,
  title = {Computing Equilibrium in {{OLG}} Models with Stochastic Production},
  author = {Krueger, Dirk and Kubler, Felix},
  year = 2004,
  month = apr,
  journal = {Journal of Economic Dynamics and Control},
  volume = {28},
  number = {7},
  pages = {1411--1436},
  issn = {01651889},
  doi = {10.1016/S0165-1889(03)00111-8},
  urldate = {2024-05-03},
  copyright = {https://www.elsevier.com/tdm/userlicense/1.0/},
  langid = {english}
}

@article{kubler2005Approximate,
  title = {Approximate versus {{Exact Equilibria}} in {{Dynamic Economies}}},
  author = {Kubler, Felix and Schmedders, Karl},
  year = 2005,
  month = jul,
  journal = {Econometrica},
  volume = {73},
  number = {4},
  pages = {1205--1235},
  issn = {0012-9682, 1468-0262},
  doi = {10.1111/j.1468-0262.2005.00614.x},
  urldate = {2026-10-31},
  copyright = {http://doi.wiley.com/10.1002/tdm\_license\_1.1},
  langid = {english}
}

@article{kubler2011Verifying,
  title = {Verifying {{Competitive Equilibria}} in {{Dynamic Economies}}},
  author = {Kubler, Felix},
  year = 2011,
  month = oct,
  journal = {The Review of Economic Studies},
  volume = {78},
  number = {4},
  pages = {1379--1399},
  issn = {0034-6527},
  doi = {10.1093/restud/rdr005},
  urldate = {2026-09-09}
}

@article{maliarDeepLearningSolving2021,
  title = {Deep Learning for Solving Dynamic Economic Models.},
  author = {Maliar, Lilia and Maliar, Serguei and Winant, Pablo},
  year = 2021,
  month = sep,
  journal = {Journal of Monetary Economics},
  volume = {122},
  pages = {76--101},
  issn = {03043932},
  doi = {10.1016/j.jmoneco.2021.07.004},
  urldate = {2024-03-07},
  langid = {english}
}

@book{rasmussenGaussianProcessesMachine2008,
  title = {Gaussian Processes for Machine Learning},
  author = {Rasmussen, Carl Edward and Williams, Christopher K. I.},
  year = 2008,
  series = {Adaptive Computation and Machine Learning},
  edition = {3. print},
  publisher = {MIT Press},
  address = {Cambridge, Mass.},
  isbn = {978-0-262-18253-9},
  langid = {english}
}

@article{reiterSolvingHeterogeneousagentModels2009,
  title = {Solving Heterogeneous-Agent Models by Projection and Perturbation},
  author = {Reiter, Michael},
  year = 2009,
  month = mar,
  journal = {Journal of Economic Dynamics and Control},
  volume = {33},
  number = {3},
  pages = {649--665},
  issn = {01651889},
  doi = {10.1016/j.jedc.2008.08.010},
  urldate = {2024-08-07},
  copyright = {https://www.elsevier.com/tdm/userlicense/1.0/},
  langid = {english}
}

@article{renner2026Machine,
  title = {Machine {{Learning}} for {{Dynamic Incentive Problems}}},
  author = {Renner, Philipp and Scheidegger, Simon},
  year = 2026,
  month = sep,
  journal = {The Review of Economic Studies},
  pages = {rdag105},
  issn = {0034-6527},
  doi = {10.1093/restud/rdag105},
  urldate = {2026-10-12}
}

@article{santos2000Accuracy,
  title = {Accuracy of {{Numerical Solutions Using}} the {{Euler Equation Residuals}}},
  author = {Santos, Manuel S.},
  year = 2000,
  month = nov,
  journal = {Econometrica},
  volume = {68},
  number = {6},
  pages = {1377--1402},
  issn = {0012-9682, 1468-0262},
  doi = {10.1111/1468-0262.00165},
  urldate = {2026-10-20},
  copyright = {http://doi.wiley.com/10.1002/tdm\_license\_1.1},
  langid = {english}
}

@misc{schaab2026Equilibrium,
  type = {{{SSRN Scholarly Paper}}},
  title = {Equilibrium {{World Models}}},
  author = {Schaab, Andreas and Scheidegger, Simon},
  year = 2026,
  month = jun,
  note = {Available at SSRN 6977559},
  number = {6977559},
  eprint = {6977559},
  publisher = {Social Science Research Network},
  address = {Rochester, NY},
  doi = {10.2139/ssrn.6977559},
  urldate = {2026-09-03},
  archiveprefix = {Social Science Research Network},
  langid = {english}
}

@article{scheideggerMachineLearningHighdimensional2019,
  title = {Machine Learning for High-Dimensional Dynamic Stochastic Economies},
  author = {Scheidegger, Simon and Bilionis, Ilias},
  year = 2019,
  month = apr,
  journal = {Journal of Computational Science},
  volume = {33},
  pages = {68--82},
  issn = {1877-7503},
  doi = {10.1016/j.jocs.2019.03.004},
  urldate = {2024-05-22}
}

@book{stokeyRecursiveMethods1989,
  title = {Recursive Methods in Economic Dynamics},
  author = {Stokey, Nancy L. and Lucas, Robert E. and Prescott, Edward C.},
  year = {1989},
  publisher = {Harvard University Press},
  address = {Cambridge, MA}
}

@book{garcia1981Pathways,
  title = {Pathways to Solutions, Fixed Points, and Equilibria},
  author = {Garcia, C. B. and Zangwill, Willard I.},
  year = {1981},
  publisher = {Prentice-Hall},
  address = {Englewood Cliffs, NJ}
}

@article{judd1992Projection,
  title = {Projection Methods for Solving Aggregate Growth Models},
  author = {Judd, Kenneth L.},
  year = {1992},
  journal = {Journal of Economic Theory},
  volume = {58},
  number = {2},
  pages = {410--452},
  doi = {10.1016/0022-0531(92)90061-L}
}

@article{achdou2026Mastering,
  title   = {Mastering Stochastic {OLG} Models in Continuous Time},
  author  = {Achdou, Yves and Brumm, Johannes and Frank, Lukas},
  journal = {arXiv preprint arXiv:2608.11134},
  year    = {2026}
}

@techreport{adjemian2024Dynare,
  title       = {Dynare: Reference Manual, Version 6},
  author      = {Adjemian, St{\'e}phane and Juillard, Michel and Karam{\'e}, Fr{\'e}d{\'e}ric and Mutschler, Willi and Pfeifer, Johannes and Ratto, Marco and Rion, Normann and Villemot, S{\'e}bastien},
  institution = {CEPREMAP},
  type        = {Dynare Working Papers},
  number      = {80},
  year        = {2024}
}

@article{andrews2017Measuring,
  title   = {Measuring the Sensitivity of Parameter Estimates to Estimation Moments},
  author  = {Andrews, Isaiah and Gentzkow, Matthew and Shapiro, Jesse M.},
  journal = {The Quarterly Journal of Economics},
  volume  = {132},
  number  = {4},
  pages   = {1553--1592},
  year    = {2017},
  doi     = {10.1093/qje/qjx023}
}

@article{armstrong2021Sensitivity,
  title   = {Sensitivity Analysis Using Approximate Moment Condition Models},
  author  = {Armstrong, Timothy B. and Koles{\'a}r, Michal},
  journal = {Quantitative Economics},
  volume  = {12},
  number  = {1},
  pages   = {77--108},
  year    = {2021},
  doi     = {10.3982/QE1609}
}

@article{auclert2021Using,
  title   = {Using the Sequence-Space {Jacobian} to Solve and Estimate Heterogeneous-Agent Models},
  author  = {Auclert, Adrien and Bard{\'o}czy, Bence and Rognlie, Matthew and Straub, Ludwig},
  journal = {Econometrica},
  volume  = {89},
  number  = {5},
  pages   = {2375--2408},
  year    = {2021},
  doi     = {10.3982/ECTA17434}
}

@unpublished{auclert2026Higher,
  title  = {Higher-Order Perturbation in Sequence Space: The Certainty Correspondence},
  author = {Auclert, Adrien and Rigato, Rodolfo and Rognlie, Matthew and Straub, Ludwig},
  note   = {Working paper},
  year   = {2026}
}

@article{azinovic2023Economics,
  title   = {Economics-Inspired Neural Networks with Stabilizing Homotopies},
  author  = {Azinovic, Marlon and {\v Z}emli{\v c}ka, Jan},
  journal = {arXiv preprint arXiv:2303.14802},
  year    = {2023}
}

@article{boppart2018Exploiting,
  title   = {Exploiting {MIT} Shocks in Heterogeneous-Agent Economies: The Impulse Response as a Numerical Derivative},
  author  = {Boppart, Timo and Krusell, Per and Mitman, Kurt},
  journal = {Journal of Economic Dynamics and Control},
  volume  = {89},
  pages   = {68--92},
  year    = {2018},
  doi     = {10.1016/j.jedc.2018.01.002}
}

@unpublished{brumm2025Tensor,
  title  = {Tensor-Train Approximation for High-Dimensional Economic Models},
  author = {Brumm, Johannes and Hu{\ss}mann, Jakob},
  note   = {Available at SSRN 5989855},
  year   = {2025}
}

@article{carroll2006Method,
  title   = {The Method of Endogenous Gridpoints for Solving Dynamic Stochastic Optimization Problems},
  author  = {Carroll, Christopher D.},
  journal = {Economics Letters},
  volume  = {91},
  number  = {3},
  pages   = {312--320},
  year    = {2006}
}

@techreport{catherine2022Robustness,
  title       = {Robustness Checks in Structural Analysis},
  author      = {Catherine, Sylvain and Ebrahimian, Mehran and Fereydounian, Mohammad and Sraer, David and Thesmar, David},
  institution = {National Bureau of Economic Research},
  type        = {Working Paper},
  number      = {30443},
  year        = {2022},
  doi         = {10.3386/w30443}
}

@article{chen2026Deep,
  title   = {Deep Surrogates for Finance: With an Application to Option Pricing},
  author  = {Chen, Hui and Didisheim, Antoine and Scheidegger, Simon},
  journal = {Journal of Financial Economics},
  volume  = {177},
  pages   = {104222},
  year    = {2026},
  doi     = {10.1016/j.jfineco.2025.104222}
}

@inproceedings{chizat2019Lazy,
  title     = {On Lazy Training in Differentiable Programming},
  author    = {Chizat, L{\'e}na{\"i}c and Oyallon, Edouard and Bach, Francis},
  booktitle = {Advances in Neural Information Processing Systems},
  volume    = {32},
  year      = {2019}
}

@article{christensen2023Counterfactual,
  title   = {Counterfactual Sensitivity and Robustness},
  author  = {Christensen, Timothy and Connault, Benjamin},
  journal = {Econometrica},
  volume  = {91},
  number  = {1},
  pages   = {263--298},
  year    = {2023},
  doi     = {10.3982/ECTA17232}
}

@article{christiano2000Algorithms,
  title   = {Algorithms for Solving Dynamic Models with Occasionally Binding Constraints},
  author  = {Christiano, Lawrence J. and Fisher, Jonas D. M.},
  journal = {Journal of Economic Dynamics and Control},
  volume  = {24},
  number  = {8},
  pages   = {1179--1232},
  year    = {2000},
  doi     = {10.1016/S0165-1889(99)00016-0}
}

@article{denhaan1990Solving,
  title   = {Solving the Stochastic Growth Model by Parameterizing Expectations},
  author  = {Den Haan, Wouter J. and Marcet, Albert},
  journal = {Journal of Business \& Economic Statistics},
  volume  = {8},
  number  = {1},
  pages   = {31--34},
  year    = {1990}
}

@article{denhaan1994Accuracy,
  title   = {Accuracy in Simulations},
  author  = {Den Haan, Wouter J. and Marcet, Albert},
  journal = {The Review of Economic Studies},
  volume  = {61},
  number  = {1},
  pages   = {3--17},
  year    = {1994},
  doi     = {10.2307/2297873}
}

@article{denhaan2010Comparison,
  title   = {Comparison of Solutions to the Incomplete Markets Model with Aggregate Uncertainty},
  author  = {Den Haan, Wouter J.},
  journal = {Journal of Economic Dynamics and Control},
  volume  = {34},
  number  = {1},
  pages   = {4--27},
  year    = {2010},
  doi     = {10.1016/j.jedc.2008.12.010}
}

@unpublished{druedahl2026Deep,
  title  = {Deep Learning Solutions of Large Non-Convex Life-Cycle Models},
  author = {Druedahl, Jeppe and Huleux, Rapha{\"e}l and R{\o}pke, Jacob},
  note   = {Working paper, University of Copenhagen},
  year   = {2026}
}

@unpublished{druedahl2026Fiscal,
  title  = {Fiscal Multipliers in a Globally Solved {HANK} Model with Aggregate Risk},
  author = {Druedahl, Jeppe and Huleux, Rapha{\"e}l and R{\o}pke, Jacob},
  note   = {Working paper, University of Copenhagen},
  year   = {2026}
}

@article{duffy2001Approximating,
  title   = {Approximating and Simulating the Stochastic Growth Model: Parameterized Expectations, Neural Networks, and the Genetic Algorithm},
  author  = {Duffy, John and McNelis, Paul D.},
  journal = {Journal of Economic Dynamics and Control},
  volume  = {25},
  number  = {9},
  pages   = {1273--1303},
  year    = {2001}
}

@article{fernandez-villaverde2006Convergence,
  title   = {Convergence Properties of the Likelihood of Computed Dynamic Models},
  author  = {Fern{\'a}ndez-Villaverde, Jes{\'u}s and Rubio-Ram{\'i}rez, Juan F. and Santos, Manuel S.},
  journal = {Econometrica},
  volume  = {74},
  number  = {1},
  pages   = {93--119},
  year    = {2006},
  doi     = {10.1111/j.1468-0262.2006.00650.x}
}

@article{fernandez-villaverde2023Financial,
  title   = {Financial Frictions and the Wealth Distribution},
  author  = {{Fern{\'a}ndez-Villaverde}, Jes{\'u}s and Hurtado, Samuel and Nu{\~n}o, Galo},
  journal = {Econometrica},
  volume  = {91},
  number  = {3},
  pages   = {869--901},
  year    = {2023}
}

@article{fernandez-villaverde2026Taming,
  title   = {Taming the Curse of Dimensionality: Quantitative Economics with Deep Learning},
  author  = {{Fern{\'a}ndez-Villaverde}, Jes{\'u}s and Nu{\~n}o, Galo and Perla, Jesse},
  journal = {Quantitative Economics},
  note    = {Forthcoming},
  year    = {2026}
}

@article{fischer1992Special,
  title   = {A Special {Newton}-Type Optimization Method},
  author  = {Fischer, Andreas},
  journal = {Optimization},
  volume  = {24},
  number  = {3--4},
  pages   = {269--284},
  year    = {1992},
  doi     = {10.1080/02331939208843795}
}

@article{folini2025Climate,
  title   = {The Climate in Climate Economics},
  author  = {Folini, Doris and Friedl, Aleksandra and K{\"u}bler, Felix and Scheidegger, Simon},
  journal = {The Review of Economic Studies},
  volume  = {92},
  number  = {1},
  pages   = {299--338},
  year    = {2025},
  doi     = {10.1093/restud/rdae011}
}

@unpublished{friedl2023Deep,
  title  = {Deep Uncertainty Quantification: With an Application to Integrated Assessment Models},
  author = {Friedl, Aleksandra and K{\"u}bler, Felix and Scheidegger, Simon and Usui, Takafumi},
  note   = {Working paper},
  year   = {2023}
}

@article{gu2024Global,
  title   = {Global Solutions to Master Equations for Continuous Time Heterogeneous Agent Macroeconomic Models},
  author  = {Gu, Zhouzhou and Lauri{\`e}re, Mathieu and Merkel, Sebastian and Payne, Jonathan},
  journal = {arXiv preprint arXiv:2406.13726},
  year    = {2024}
}

@article{han2026DeepHAM,
  title   = {{DeepHAM}: A Global Solution Method for Heterogeneous Agent Models with Aggregate Shocks},
  author  = {Han, Jiequn and Yang, Yucheng and E, Weinan},
  journal = {Quantitative Economics},
  volume  = {17},
  number  = {2},
  pages   = {297--341},
  year    = {2026},
  doi     = {10.3982/QE2190}
}

@book{hansen2008Robustness,
  title     = {Robustness},
  author    = {Hansen, Lars Peter and Sargent, Thomas J.},
  publisher = {Princeton University Press},
  address   = {Princeton, NJ},
  year      = {2008}
}

@article{hansen2022Central,
  title   = {Central Banking Challenges Posed by Uncertain Climate Change and Natural Disasters},
  author  = {Hansen, Lars Peter},
  journal = {Journal of Monetary Economics},
  volume  = {125},
  pages   = {1--15},
  year    = {2022},
  doi     = {10.1016/j.jmoneco.2021.09.010}
}

@article{jorgensen2023Sensitivity,
  title   = {Sensitivity to Calibrated Parameters},
  author  = {J{\o}rgensen, Thomas H.},
  journal = {The Review of Economics and Statistics},
  volume  = {105},
  number  = {2},
  pages   = {474--481},
  year    = {2023},
  doi     = {10.1162/rest_a_01054}
}

@article{judd2011Numerically,
  title   = {Numerically Stable and Accurate Stochastic Simulation Approaches for Solving Dynamic Economic Models},
  author  = {Judd, Kenneth L. and Maliar, Lilia and Maliar, Serguei},
  journal = {Quantitative Economics},
  volume  = {2},
  number  = {2},
  pages   = {173--210},
  year    = {2011},
  doi     = {10.3982/QE14}
}

@article{judd2014Smolyak,
  title   = {Smolyak Method for Solving Dynamic Economic Models: {Lagrange} Interpolation, Anisotropic Grid and Adaptive Domain},
  author  = {Judd, Kenneth L. and Maliar, Lilia and Maliar, Serguei and Valero, Rafael},
  journal = {Journal of Economic Dynamics and Control},
  volume  = {44},
  pages   = {92--123},
  year    = {2014},
  doi     = {10.1016/j.jedc.2014.03.003}
}

@article{judd2017Lower,
  title   = {Lower Bounds on Approximation Errors to Numerical Solutions of Dynamic Economic Models},
  author  = {Judd, Kenneth L. and Maliar, Lilia and Maliar, Serguei},
  journal = {Econometrica},
  volume  = {85},
  number  = {3},
  pages   = {991--1012},
  year    = {2017},
  doi     = {10.3982/ECTA12791}
}

@techreport{kahou2021Exploiting,
  title       = {Exploiting Symmetry in High-Dimensional Dynamic Programming},
  author      = {Kahou, Mahdi Ebrahimi and {Fern{\'a}ndez-Villaverde}, Jes{\'u}s and Perla, Jesse and Sood, Arnav},
  institution = {National Bureau of Economic Research},
  type        = {Working Paper},
  number      = {28981},
  year        = {2021}
}

@book{kant1787Critique,
  title     = {Critique of Pure Reason},
  author    = {Kant, Immanuel},
  publisher = {Macmillan},
  address   = {London},
  note      = {Translated by Norman Kemp Smith, 1929. First edition (A) 1781, second edition (B) 1787},
  year      = {1787}
}

@techreport{kase2025Generative,
  title       = {Generative Economic Modeling},
  author      = {Kase, Hanno and Rottner, Matthias and Stohler, Fabio},
  institution = {Bank for International Settlements},
  type        = {BIS Working Paper},
  number      = {1312},
  year        = {2025}
}

@article{kase2026Estimating,
  title   = {Estimating Nonlinear Heterogeneous Agent Models with Neural Networks},
  author  = {Kase, Hanno and Melosi, Leonardo and Rottner, Matthias},
  journal = {Econometrica},
  note    = {Forthcoming},
  year    = {2026}
}

@techreport{kim2026When,
  title       = {When Does Numerical Approximation Matter? {E}quilibrium Feedback and Bias Correction},
  author      = {Kim, Hyunchul and Kim, In Kyung and Kim, Kyoo il},
  institution = {SSRN},
  type        = {Working Paper},
  number      = {7606859},
  year        = {2026},
  doi         = {10.2139/ssrn.7606859}
}

@inproceedings{kingma2015Adam,
  title     = {Adam: A Method for Stochastic Optimization},
  author    = {Kingma, Diederik P. and Ba, Jimmy},
  booktitle = {Proceedings of the 3rd International Conference on Learning Representations},
  year      = {2015}
}

@article{kogan2025Near,
  title   = {Near-Rational Equilibria in Heterogeneous-Agent Models: A Verification Method},
  author  = {Kogan, Leonid and Mitra, Indrajit},
  journal = {The Review of Financial Studies},
  volume  = {38},
  number  = {8},
  pages   = {2227--2274},
  year    = {2025},
  doi     = {10.1093/rfs/hhaf030}
}

@article{kristensen2017Higher,
  title   = {Higher-Order Properties of Approximate Estimators},
  author  = {Kristensen, Dennis and Salani{\'e}, Bernard},
  journal = {Journal of Econometrics},
  volume  = {198},
  number  = {2},
  pages   = {189--208},
  year    = {2017},
  doi     = {10.1016/j.jeconom.2017.02.004}
}

@article{kubler2026Using,
  title   = {Using Machine Learning to Compute Constrained Optimal Carbon Tax Rules},
  author  = {K{\"u}bler, Felix and Scheidegger, Simon and Surbek, Oliver},
  journal = {Journal of Political Economy Macroeconomics},
  note    = {Forthcoming},
  year    = {2026},
  doi     = {10.1086/744917}
}

@article{levenberg1944Method,
  title   = {A Method for the Solution of Certain Non-Linear Problems in Least Squares},
  author  = {Levenberg, Kenneth},
  journal = {Quarterly of Applied Mathematics},
  volume  = {2},
  number  = {2},
  pages   = {164--168},
  year    = {1944},
  doi     = {10.1090/qam/10666}
}

@article{maliar2022Classification,
  title   = {Deep Learning Classification: Modeling Discrete Labor Choice},
  author  = {Maliar, Lilia and Maliar, Serguei},
  journal = {Journal of Economic Dynamics and Control},
  volume  = {135},
  pages   = {104295},
  year    = {2022}
}

@techreport{marcet1988Solution,
  title       = {Solution of Nonlinear Models by Parameterizing Expectations},
  author      = {Marcet, Albert},
  institution = {Carnegie Mellon University},
  year        = {1988}
}

@article{marquardt1963Algorithm,
  title   = {An Algorithm for Least-Squares Estimation of Nonlinear Parameters},
  author  = {Marquardt, Donald W.},
  journal = {Journal of the Society for Industrial and Applied Mathematics},
  volume  = {11},
  number  = {2},
  pages   = {431--441},
  year    = {1963},
  doi     = {10.1137/0111030}
}

@article{norets2012Estimation,
  title   = {Estimation of Dynamic Discrete Choice Models Using Artificial Neural Network Approximations},
  author  = {Norets, Andriy},
  journal = {Econometric Reviews},
  volume  = {31},
  number  = {1},
  pages   = {84--106},
  year    = {2012},
  doi     = {10.1080/07474938.2011.607089}
}

@techreport{nuno2025Monetary,
  title       = {Monetary Policy with Supply Regimes},
  author      = {Nu{\~n}o, Galo and Renner, Philipp and Scheidegger, Simon},
  institution = {Banco de Espa{\~n}a},
  type        = {Working Paper},
  number      = {2529},
  year        = {2025}
}

@unpublished{nuno2026Defense,
  title  = {Defense Dynamics: A Quantitative Model of War},
  author = {Nu{\~n}o, Galo and Renner, Philipp and Rohner, Dominic and Scheidegger, Simon},
  note   = {Working paper, arXiv:2612.00224},
  year   = {2026}
}

@book{oberkampf2010Verification,
  title     = {Verification and Validation in Scientific Computing},
  author    = {Oberkampf, William L. and Roy, Christopher J.},
  publisher = {Cambridge University Press},
  address   = {Cambridge},
  year      = {2010}
}

@techreport{payne2025Deep,
  title       = {Deep Learning for Search and Matching Models},
  author      = {Payne, Jonathan and Rebei, Adam and Yang, Yucheng},
  institution = {Swiss Finance Institute},
  type        = {Research Paper},
  number      = {25-05},
  year        = {2025}
}

@article{ranjan2008Sequential,
  title   = {Sequential Experiment Design for Contour Estimation from Complex Computer Codes},
  author  = {Ranjan, Pritam and Bingham, Derek and Michailidis, George},
  journal = {Technometrics},
  volume  = {50},
  number  = {4},
  pages   = {527--541},
  year    = {2008},
  doi     = {10.1198/004017008000000541}
}

@unpublished{reiter2025Neural,
  title  = {Neural Networks vs.\ Traditional Methods: A Hybrid Nonlinear Approach for Solving Large {OLG} Models},
  author = {Reiter, Michael},
  note   = {Available at SSRN 5203929},
  year   = {2025}
}

@article{scheidegger2026Deep,
  title   = {Deep Learning for Solving and Estimating Dynamic Models in Economics and Finance},
  author  = {Scheidegger, Simon},
  journal = {arXiv preprint arXiv:2605.14493},
  year    = {2026}
}

@unpublished{scheidegger2026Solving,
  title  = {Solving and Analyzing Integrated Assessment Models with Deep Learning: A Practical Guide},
  author = {Scheidegger, Simon},
  note   = {Manuscript, CEMRACS 2026},
  year   = {2026}
}

@unpublished{stankovic2026Export,
  title  = {Export Sophistication, Financial Frictions, and Currency Risk Premium},
  author = {Stankovi{\'c}, Ognjen and {\v Z}emli{\v c}ka, Jan},
  note   = {Working paper},
  year   = {2026}
}

@unpublished{sun2025Distributional,
  title  = {The Distributional Consequences of Climate Change: The Role of Housing Wealth, Expectations, and Uncertainty},
  author = {Sun, Jeffrey E.},
  note   = {Working paper},
  year   = {2025}
}

@unpublished{sun2026Continuation,
  title  = {Continuation Value Is All You Need: A Deep Learning Method for Solving Heterogeneous-Agent Models with Aggregate Uncertainty},
  author = {Sun, Jeffrey E.},
  note   = {Working paper},
  year   = {2026}
}

@article{valaitis2024Machine,
  title   = {A Machine Learning Projection Method for Macro-Finance Models},
  author  = {Valaitis, Vytautas and Villa, Alessandro T.},
  journal = {Quantitative Economics},
  volume  = {15},
  number  = {1},
  pages   = {145--173},
  year    = {2024},
  doi     = {10.3982/QE1403}
}

@article{hagan1994Training,
  title   = {Training Feedforward Networks with the {M}arquardt Algorithm},
  author  = {Hagan, Martin T. and Menhaj, Mohammad B.},
  year    = {1994},
  journal = {IEEE Transactions on Neural Networks},
  volume  = {5},
  number  = {6},
  pages   = {989--993},
  doi     = {10.1109/72.329697}
}

@misc{taylor2022Optimizing,
  title     = {Optimizing the Optimizer for Data Driven Deep Neural Networks and Physics Informed Neural Networks},
  author    = {Taylor, John and Wang, Wenyi and Bala, Biswajit and Bednarz, Tomasz},
  year      = {2022},
  note      = {arXiv preprint arXiv:2205.07430},
  number    = {arXiv:2205.07430},
  publisher = {arXiv},
  doi       = {10.48550/arXiv.2205.07430}
}

@misc{pooladzandi2022Improving,
  title     = {Improving {L}evenberg--{M}arquardt Algorithm for Neural Networks},
  author    = {Pooladzandi, Omead and Zhou, Yiming},
  year      = {2022},
  note      = {arXiv preprint arXiv:2212.08769},
  number    = {arXiv:2212.08769},
  publisher = {arXiv},
  doi       = {10.48550/arXiv.2212.08769}
}

@inproceedings{bonfanti2024Challenges,
  title     = {The Challenges of the Nonlinear Regime for Physics-Informed Neural Networks},
  booktitle = {Advances in Neural Information Processing Systems},
  author    = {Bonfanti, Andrea and Bruno, Giuseppe and Cipriani, Cristina},
  year      = {2024},
  volume    = {37}
}

@misc{shahab2026Shallow,
  title     = {Do Physics-Informed Neural Networks ({PINNs}) Need to Be Deep? {S}hallow {PINNs} Using the {L}evenberg--{M}arquardt Algorithm},
  author    = {Shahab, Muhammad Luthfi and Mukhlash, Imam and Susanto, Hadi},
  year      = {2026},
  note      = {arXiv preprint arXiv:2602.08515},
  number    = {arXiv:2602.08515},
  publisher = {arXiv},
  doi       = {10.48550/arXiv.2602.08515}
}

@inproceedings{muller2023Achieving,
  title     = {Achieving High Accuracy with {PINNs} via Energy Natural Gradient Descent},
  booktitle = {Proceedings of the 40th International Conference on Machine Learning},
  author    = {M{\"u}ller, Johannes and Zeinhofer, Marius},
  year      = {2023},
  series    = {Proceedings of Machine Learning Research},
  volume    = {202},
  pages     = {25471--25485}
}

@unpublished{mlikota2026Sequential,
  title  = {Sequential {ABCs} to Estimate Nonlinear {DSGEs}},
  author = {Mlikota, Marko and Scheidegger, Simon and Schorfheide, Frank},
  note   = {Working paper},
  year   = {2026}
}

@techreport{juillard1996Dynare,
  title       = {Dynare: A Program for the Resolution and Simulation of Dynamic Models with Forward Variables through the Use of a Relaxation Algorithm},
  author      = {Juillard, Michel},
  institution = {CEPREMAP},
  type        = {CEPREMAP Working Papers (Couverture Orange)},
  number      = {9602},
  year        = {1996}
}

@techreport{duarte2026AI,
  title       = {{AI} for Structural Estimation},
  author      = {Duarte, Victor and Fonseca, Julia},
  institution = {National Bureau of Economic Research},
  type        = {Working Paper},
  number      = {35283},
  year        = {2026},
  doi         = {10.3386/w35283}
}

@techreport{judd2026Deep,
  title       = {Deep Learning as a Projection Method for Solving Economic Models},
  author      = {Judd, Kenneth L. and Schmedders, Karl},
  institution = {National Bureau of Economic Research},
  type        = {Working Paper},
  number      = {35806},
  year        = {2026},
  doi         = {10.3386/w35806}
}

@article{coeurdacier2011Risky,
  title   = {The Risky Steady State},
  author  = {Coeurdacier, Nicolas and Rey, H{\'e}l{\`e}ne and Winant, Pablo},
  journal = {American Economic Review},
  volume  = {101},
  number  = {3},
  pages   = {398--401},
  year    = {2011}
}

@book{bellman1961Adaptive,
  title     = {Adaptive Control Processes: A Guided Tour},
  author    = {Bellman, Richard E.},
  publisher = {Princeton University Press},
  address   = {Princeton, NJ},
  year      = {1961}
}

@book{bishop2006Pattern,
  title     = {Pattern Recognition and Machine Learning},
  author    = {Bishop, Christopher M.},
  publisher = {Springer},
  address   = {New York},
  year      = {2006}
}

@book{goodfellow2016Deep,
  title     = {Deep Learning},
  author    = {Goodfellow, Ian and Bengio, Yoshua and Courville, Aaron},
  publisher = {MIT Press},
  address   = {Cambridge, MA},
  year      = {2016}
}

@book{judd1998Numerical,
  title     = {Numerical Methods in Economics},
  author    = {Judd, Kenneth L.},
  publisher = {MIT Press},
  address   = {Cambridge, MA},
  year      = {1998}
}

@article{kaplan2014Model,
  title   = {A Model of the Consumption Response to Fiscal Stimulus Payments},
  author  = {Kaplan, Greg and Violante, Giovanni L.},
  journal = {Econometrica},
  volume  = {82},
  number  = {4},
  pages   = {1199--1239},
  year    = {2014}
}

@book{ljungqvist2018Recursive,
  title     = {Recursive Macroeconomic Theory},
  author    = {Ljungqvist, Lars and Sargent, Thomas J.},
  edition   = {4th},
  publisher = {MIT Press},
  address   = {Cambridge, MA},
  year      = {2018}
}

@article{hornik1989Multilayer,
  title   = {Multilayer Feedforward Networks Are Universal Approximators},
  author  = {Hornik, Kurt and Stinchcombe, Maxwell and White, Halbert},
  journal = {Neural Networks},
  volume  = {2},
  number  = {5},
  pages   = {359--366},
  year    = {1989}
}

@article{barron1993Universal,
  title   = {Universal Approximation Bounds for Superpositions of a Sigmoidal Function},
  author  = {Barron, Andrew R.},
  journal = {IEEE Transactions on Information Theory},
  volume  = {39},
  number  = {3},
  pages   = {930--945},
  year    = {1993}
}

@unpublished{lecun2022Path,
  title  = {A Path Towards Autonomous Machine Intelligence},
  author = {LeCun, Yann},
  note   = {OpenReview preprint},
  year   = {2022}
}

@article{maes2026LeWorldModel,
  title   = {{LeWorldModel}: Stable End-to-End Joint-Embedding Predictive Architecture from Pixels},
  author  = {Maes, Lucas and Le Lidec, Quentin and Scieur, Damien and LeCun, Yann and Balestriero, Randall},
  journal = {arXiv preprint arXiv:2603.19312},
  year    = {2026}
}

@article{silver2018Residual,
  title   = {Residual Policy Learning},
  author  = {Silver, Tom and Allen, Kelsey and Tenenbaum, Josh and Kaelbling, Leslie},
  journal = {arXiv preprint arXiv:1812.06298},
  year    = {2018}
}

@article{wang2024Multi,
  title   = {Multi-Stage Neural Networks: Function Approximator of Machine Precision},
  author  = {Wang, Yongji and Lai, Ching-Yao},
  journal = {Journal of Computational Physics},
  volume  = {504},
  pages   = {112865},
  year    = {2024},
  doi     = {10.1016/j.jcp.2024.112865}
}

@article{aldirany2024Multi,
  title   = {Multi-Level Neural Networks for Accurate Solutions of Boundary-Value Problems},
  author  = {Aldirany, Ziad and Cottereau, R{\'e}gis and Laforest, Marc and Prudhomme, Serge},
  journal = {Computer Methods in Applied Mechanics and Engineering},
  volume  = {419},
  pages   = {116666},
  year    = {2024},
  doi     = {10.1016/j.cma.2023.116666}
}
\end{document}